\documentclass[conference,compsoc]{IEEEtran}
\usepackage{tikz}
\usetikzlibrary{positioning}
\usetikzlibrary{calc}
\usepackage{amsmath}
\usepackage{mathtools}
\usepackage{amsthm}
\newtheorem{theorem}{Theorem}
\newtheorem{lemma}{Lemma}
\newtheorem{prop}{Proposition}
\usepackage{xspace}
\usepackage{xparse}
\usepackage{expl3}
\usepackage{threeparttable}
\usepackage{color}
\usepackage[hyphens,spaces,obeyspaces]{url}
\usepackage{hyperref}
\usepackage{caption}
\usepackage{paralist}
\usepackage{wrapfig}
\usepackage{mfirstuc}
\usepackage{multirow}
\usepackage{listings}
\usepackage{booktabs}
\usepackage{makecell}
\usepackage{boxedminipage}
\usepackage{graphicx}
\usepackage{minibox}
\usepackage{fontawesome5}
\usepackage{helvet}
\usepackage{pgfplots}
\DeclareUnicodeCharacter{2212}{−}
\usepgfplotslibrary{groupplots,dateplot}
\usetikzlibrary{patterns,shapes.arrows}
\usetikzlibrary{positioning, fit, arrows.meta, calc, backgrounds}
\pgfplotsset{compat=newest}

\usepackage{etoolbox}
\usepackage[linesnumbered,ruled,noend]{algorithm2e}
\SetAlFnt{\small}
\SetAlgoSkip{0pt}
\SetAlCapSkip{0pt}
\SetArgSty{textnormal}
\SetKwProg{Fn}{Procedure}{:}{}
\SetKw{Continue}{continue}
\SetKw{Break}{break}
\SetInd{0.29em}{0.29em}
\let\oldnl\nl
\newcommand{\nonl}{\renewcommand{\nl}{\let\nl\oldnl}}
\makeatletter

\patchcmd{\algocf@Vline}{\algocf@push{\skiptext}}%
  {\advance\skiptotal by 0.4pt\algocf@push{\skiptext}}{}%
  {\PackageWarning{main}{Could not patch algocf@Vline}}
\patchcmd{\algocf@Vsline}{\algocf@push{\skiptext}}%
  {\advance\skiptotal by 0.4pt\algocf@push{\skiptext}}{}%
  {\PackageWarning{main}{Could not patch algocf@Vsline}}
\makeatother

\usepackage{multicol}
\usepackage{pifont}
\usepackage{amssymb}
\usepackage{color}
\usepackage{xcolor}
\usepackage{subfiles}
\usepackage[utf8]{inputenc}
\usepackage[english]{babel}
\usepackage[normalem]{ulem}
\usepackage{adjustbox}
\usepackage{diagbox}
\usepackage{colortbl}
\usepackage{subfig}
\usepackage{enumitem}

\usepackage{hyperref}
\hypersetup{
    colorlinks,
    linkcolor={blue!80!black},
    citecolor={blue!80!black},
    urlcolor={blue!65!black}
}
\usepackage{cleveref}
\crefname{enumi}{}{}
\crefname{section}{Section}{Sections}
\crefname{figure}{Figure}{Figures}
\crefname{table}{Table}{Tables}
\crefname{equation}{Eqn.}{Eqns.}
\crefname{lemma}{Lemma}{Lemmas}
\crefname{prop}{Proposition}{Propositions}
\crefname{theorem}{Theorem}{Theorems}
\crefname{algorithm}{Alg.}{Algs.}
\AddToHook{cmd/appendices/before}{%
  \crefalias{section}{appendix}
  \crefalias{subsection}{subappendix}
  \crefalias{subsubsection}{subsubappendix}
}
\crefname{appendix}{Appendix}{Appendices}

\newcommand{\codeSty}[1]{\texttt{#1}}
\newcounter{note}[section]

\newcommand{\ie}{i.e.\xspace}
\newcommand{\eg}{e.g.\xspace}

\newcommand{\gbytes}{\ensuremath{\mathrm{GB}}\xspace}
\newcommand{\bytes}{\ensuremath{\mathrm{B}}\xspace}
\newcommand{\msecs}{\ensuremath{\mathrm{ms}}\xspace}
\newcommand{\bits}{\ensuremath{\mathrm{bits}}\xspace}

\newcommand{\propertyRef}[1]{\ref{#1}}
\newcommand{\propertyEqnRef}[1]{\ref{#1}}

\newcommand{\sysName}{\textsc{HideOut}\xspace}
\newcommand{\dmmAlgo}{\codeSty{DAG-MM}\xspace}
\newcommand{\onProduceAlgo}{\codeSty{onProduce}\xspace}
\newcommand{\onReceiveAlgo}{\codeSty{onReceive}\xspace}
\newcommand{\onTimerAlgo}{\codeSty{onTimer}\xspace}

\newcommand{\coverGenAlgo}{cover generation algorithm\xspace}
\newcommand{\CoverGenAlgo}{Cover generation algorithm\xspace}
\newcommand{\preDags}{pre-DAGs\xspace}
\newcommand{\preDag}{pre-DAG\xspace}
\newcommand{\PreDag}{Pre-DAG\xspace}
\newcommand{\dsBench}{DeathStarBench\xspace}
\newcommand{\protoActor}{Proto.Actor\xspace}

\NewDocumentCommand{\nats}{o o}%
  {\IfNoValueTF{#1}%
    {\ensuremath{\mathbb{N}}\xspace}%
    {\IfNoValueTF{#2}%
       {\ensuremath{[{#1}]}\xspace}%
       {\ensuremath{[{#1},{#2}]}\xspace}%
    }%
  }

\NewDocumentCommand{\genericSet}{}{\ensuremath{\setNotation{S}}\xspace}
\NewDocumentCommand{\genericItem}{}{\ensuremath{\valNotation{s}}\xspace}
\NewDocumentCommand{\genericItemAlt}{}{\ensuremath{\valNotation{s}'}\xspace}
\NewDocumentCommand{\genericExpr}{o}{\ensuremath{\valNotation{expr}\IfNoValueF{#1}{\mathopen{(}{#1}\mathclose{)}}}\xspace}

\NewDocumentCommand{\setSize}{g}{\ensuremath{\left|{#1}\right|}\xspace}
\NewDocumentCommand{\domain}{g}{\ensuremath{\textsf{Dom}\mathopen{(}{#1}\mathclose{)}}\xspace}
\NewDocumentCommand{\cset}{g g g}{\ensuremath{#1\{}{#2}\ensuremath{\;#1|} \ifmmode{\;}\fi {#3}\ensuremath{#1\}}\xspace}
\NewDocumentCommand{\csetAuto}{m m}{
  \ensuremath{\left\{ #1 \;\middle|\; #2 \right\}}\xspace
}
\NewDocumentCommand{\getsr}{}{\ensuremath{\overset{\scriptscriptstyle\$}{\leftarrow}}\xspace}
\NewDocumentCommand{\prob}{g}{\ensuremath{\mathbf{Pr}\left({#1}\right)}\xspace}
\NewDocumentCommand{\boolTrue}{}{\textrm{true}\xspace}
\NewDocumentCommand{\anonFn}{g g}{\ensuremath{\lambda{#1}.{#2}}\xspace}
\NewDocumentCommand{\getRand}{}{\ensuremath{\mathit{rand}()}\xspace}

\NewDocumentCommand{\setNotation}{g}{\ensuremath{\MakeUppercase{#1}}\xspace}
\NewDocumentCommand{\valNotation}{g}{\ensuremath{\MakeLowercase{#1}}\xspace}

\NewDocumentCommand{\actor}{o}{\ensuremath{a\IfNoValueF{#1}{_{#1}}}\xspace}
\NewDocumentCommand{\actorAlt}{}{\ensuremath{\actor'}\xspace}
\NewDocumentCommand{\happensBefore}{}{\ensuremath{\prec}\xspace}
\NewDocumentCommand{\happensBeforeEvent}{}{\ensuremath{v}\xspace}
\NewDocumentCommand{\happensBeforeEventAlt}{}{\ensuremath{v'}\xspace}

\NewDocumentCommand{\vertex}{o}{\ensuremath{x\IfNoValueF{#1}{_{#1}}}\xspace}
\NewDocumentCommand{\vertexAlt}{o}{\ensuremath{x\IfNoValueF{#1}{_{#1}}'}\xspace}
\NewDocumentCommand{\edge}{o}{\ensuremath{e\IfNoValueF{#1}{_{#1}}}\xspace}
\NewDocumentCommand{\edgeAlt}{o}{\ensuremath{e'\IfNoValueF{#1}{_{#1}}}\xspace}
\NewDocumentCommand{\genericChar}{}{\ensuremath{\valNotation{\sigma}}\xspace}
\NewDocumentCommand{\genericFn}{}{\ensuremath{f}\xspace}
\NewDocumentCommand{\pluralityChar}{}{\ensuremath{\hat{\valNotation{\sigma}}}\xspace}
\NewDocumentCommand{\characterSet}{}{\ensuremath{\setNotation{\Sigma}}\xspace}
\NewDocumentCommand{\dagr}{o}{\ensuremath{g\IfNoValueF{#1}{_{#1}}}\xspace}
\NewDocumentCommand{\dagrAlt}{}{\ensuremath{\dagr'}\xspace}
\NewDocumentCommand{\dagrIdx}{o}{\ensuremath{i\IfNoValueF{#1}{_{#1}}}\xspace}
\NewDocumentCommand{\dagrIdxAlt}{o}{\ensuremath{i\IfNoValueF{#1}{_{#1}}'}\xspace}
\NewDocumentCommand{\dagrSet}{o}{\ensuremath{\setNotation{G}\IfNoValueF{#1}{_{#1}}}\xspace}
\NewDocumentCommand{\dagrSetAlt}{}{\ensuremath{\dagrSet'}\xspace}
\NewDocumentCommand{\nmbrDagrs}{}{\ensuremath{\valNotation{k}}\xspace}
\NewDocumentCommand{\coverDagr}{o}{\ensuremath{\hat{g}\IfNoValueF{#1}{_{#1}}}\xspace}
\NewDocumentCommand{\coverDagrAlt}{}{\ensuremath{\coverDagr'}\xspace}
\NewDocumentCommand{\nmbrCoverDagrs}{}{\ensuremath{\hat{\nmbrDagrs}}\xspace}
\NewDocumentCommand{\coverDagrIdx}{o}{\ensuremath{\hat{\dagrIdx}\IfNoValueF{#1}{_{#1}}}\xspace}
\NewDocumentCommand{\coverDagrIdxAlt}{o}{\ensuremath{\hat{\dagrIdx}'\IfNoValueF{#1}{_{#1}}}\xspace}
\NewDocumentCommand{\coverDagrSet}{}{\ensuremath{\hat{\dagrSet}}\xspace}
\NewDocumentCommand{\coverDagrFn}{o}{\ensuremath{\mathsf{cov}\IfNoValueF{#1}{\mathopen{(}{#1}\mathclose{)}}}\xspace}
\NewDocumentCommand{\optCoverDagr}{}{\ensuremath{\bar{g}}\xspace}
\NewDocumentCommand{\coverVertex}{o}{\ensuremath{\hat{x}\IfNoValueF{#1}{_{#1}}}\xspace}
\NewDocumentCommand{\coverVertexAlt}{o}{\ensuremath{\hat{x}'\IfNoValueF{#1}{_{#1}}}\xspace}
\NewDocumentCommand{\coverVertexAltAlt}{o}{\ensuremath{\hat{x}^{\dag}\IfNoValueF{#1}{_{#1}}}\xspace}
\NewDocumentCommand{\coverVertexAltAltAlt}{o}{\ensuremath{\hat{x}^{\ddag}\IfNoValueF{#1}{_{#1}}}\xspace}
\NewDocumentCommand{\coverEdge}{}{\ensuremath{\hat{e}}\xspace}
\NewDocumentCommand{\coverEdgeAlt}{}{\ensuremath{\hat{e}'}\xspace}
\NewDocumentCommand{\vertices}{g}{\IfNoValueTF{#1}{\ensuremath{\mathsf{verts}}}{\ensuremath{{#1}.\mathsf{verts}}}\xspace}
\NewDocumentCommand{\afterDecVertices}{g}{\IfNoValueTF{#1}{\ensuremath{\mathsf{postDec}}}{\ensuremath{{#1}.\mathsf{postDec}}}\xspace}
\NewDocumentCommand{\beforeDecVertices}{g}{\IfNoValueTF{#1}{\ensuremath{\overline{\mathsf{postDec}}}}{\ensuremath{{#1}.\overline{\mathsf{postDec}}}}\xspace}
\NewDocumentCommand{\edges}{g}{\IfNoValueTF{#1}{\ensuremath{\mathsf{edges}}}{\ensuremath{{#1}.\mathsf{edges}}}\xspace}
\NewDocumentCommand{\inducedDagr}{g g}{\ensuremath{{#1}[{#2}]}\xspace}
\NewDocumentCommand{\vertexSet}{o}{\ensuremath{\setNotation{V}\IfNoValueF{#1}{_{#1}}}\xspace}
\NewDocumentCommand{\coverVertexSet}{o}{\ensuremath{\hat{\vertexSet}\IfNoValueF{#1}{_{#1}}}\xspace}
\NewDocumentCommand{\coverEdgeSet}{o o}{\ensuremath{\hat{\setNotation{E}}\IfNoValueF{#1}{_{{#1},{#2}}}}\xspace}
\NewDocumentCommand{\sources}{g}{\ensuremath{{#1}.\mathsf{srcs}}\xspace}
\NewDocumentCommand{\sinks}{g}{\ensuremath{{#1}.\mathsf{sinks}}\xspace}
\NewDocumentCommand{\source}{g}{\ensuremath{{#1}.\mathsf{src}}\xspace}
\NewDocumentCommand{\edgeTo}{g}{\ensuremath{\IfNoValueTF{#1}{\mathsf{to}}{{#1}.\mathsf{to}}}\xspace}
\NewDocumentCommand{\edgeFrom}{g}{\ensuremath{\IfNoValueTF{#1}{\mathsf{from}}{{#1}.\mathsf{from}}}\xspace}
\NewDocumentCommand{\edgeStun}{g}{\ensuremath{\IfNoValueTF{#1}{\mathsf{stun}}{{#1}.\mathsf{stun}}}\xspace}
\NewDocumentCommand{\vertexType}{g}{\ensuremath{\IfNoValueTF{#1}{\mathsf{type}}{{#1}.\mathsf{type}}}\xspace}
\NewDocumentCommand{\vertexSize}{g}{\ensuremath{\IfNoValueTF{#1}{\mathsf{size}}{{#1}.\mathsf{size}}}\xspace}
\NewDocumentCommand{\vertexSender}{g}{\ensuremath{\vertexType{#1}.\mathsf{sender}}\xspace}
\NewDocumentCommand{\vertexReceiver}{g}{\ensuremath{\vertexType{#1}.\mathsf{receiver}}\xspace}
\NewDocumentCommand{\vertexCoversFn}{g o}{\ensuremath{{#1}.\mathsf{covers}\IfNoValueF{#2}{\mathopen{(}{#2}\mathclose{)}}}\xspace}
\NewDocumentCommand{\vertexCoveredBy}{g}{\ensuremath{{#1}.\mathsf{covBy}}\xspace}
\NewDocumentCommand{\makeCover}{o}{\ensuremath{\mathsf{MakeCover}\IfNoValueF{#1}{\mathopen{(}{#1}\mathclose{)}}}\xspace}
\NewDocumentCommand{\newGraph}{g}{\ensuremath{\mathsf{newGraph}\left({#1}\right)}\xspace}
\NewDocumentCommand{\newVertex}{g}{\ensuremath{\mathsf{newVertex}\left({#1}\right)}\xspace}
\NewDocumentCommand{\newEdge}{g}{\ensuremath{\mathsf{newEdge}\left({#1}\right)}\xspace}
\NewDocumentCommand{\newEnvelope}{g}{\ensuremath{\mathsf{newEnvelope}\left({#1}\right)}\xspace}
\NewDocumentCommand{\maxStun}{o o}{\ensuremath{\valNotation{m}\IfNoValueF{#1}{\left({#1},{#2}\right)}}\xspace}
\NewDocumentCommand{\maxSendTime}{}{\ensuremath{\valNotation{t}_{\max}}\xspace}
\NewDocumentCommand{\getIsomVerts}{o o}{%
  \IfNoValueTF{#1}%
  {\ensuremath{\mathsf{img}}\xspace}%
  {\IfNoValueTF{#2}%
    {\ensuremath{\mathsf{img}{\mathopen{(}{#1}\mathclose{)}}}\xspace}%
    {\ensuremath{\mathsf{img}{\mathopen{(}{#1}\mathclose{)}}{\mathopen{(}{#2}\mathclose{)}}}\xspace}%
  }%
}
\NewDocumentCommand{\selectedVerts}{o}{%
  \IfNoValueTF{#1}%
  {\ensuremath{\mathsf{sel}}\xspace}%
  {\ensuremath{\mathsf{sel}{\mathopen{(}{#1}\mathclose{)}}}\xspace}%
}

\NewDocumentCommand{\msg}{o}{\ensuremath{m\IfNoValueF{#1}{_{#1}}}\xspace}
\NewDocumentCommand{\msgAlt}{o}{\ensuremath{m\IfNoValueF{#1}{_{#1}}'}\xspace}
\NewDocumentCommand{\msgSet}{}{\ensuremath{\setNotation{M}}\xspace}
\NewDocumentCommand{\envelope}{o}{\ensuremath{n\IfNoValueF{#1}{_{#1}}}\xspace}
\NewDocumentCommand{\envelopeAlt}{o}{\ensuremath{n\IfNoValueF{#1}{_{#1}}'}\xspace}
\NewDocumentCommand{\envelopeSet}{o}{\ensuremath{\setNotation{N}\IfNoValueF{#1}{_{#1}}}\xspace}
\NewDocumentCommand{\envelopeSetRecv}{}{\ensuremath{\setNotation{N}_{\mathsf{recv}}}\xspace}
\NewDocumentCommand{\envelopeSetRecvAlt}{}{\ensuremath{\setNotation{N}_{\mathsf{recv}}'}\xspace}
\NewDocumentCommand{\envelopeSetSent}{}{\ensuremath{\setNotation{N}_{\mathsf{sent}}}\xspace}
\NewDocumentCommand{\appDataEnvelopeSet}{}{\ensuremath{\setNotation{N}_{\mathsf{m}}}\xspace}
\NewDocumentCommand{\cflowEnvelopeSet}{}{\ensuremath{\setNotation{N}_{\mathsf{c}}}\xspace}
\NewDocumentCommand{\envInvID}{g}{\ensuremath{\IfNoValueTF{#1}{\mathsf{inv}}{{#1}.\mathsf{inv}}}\xspace}
\NewDocumentCommand{\invIDVal}{}{\ensuremath{z}\xspace}
\NewDocumentCommand{\envSrc}{g}{\ensuremath{\IfNoValueTF{#1}{\mathsf{src}}{{#1}.\mathsf{src}}}\xspace}
\NewDocumentCommand{\envDest}{g}{\ensuremath{\IfNoValueTF{#1}{\mathsf{dest}}{{#1}.\mathsf{dest}}}\xspace}
\NewDocumentCommand{\envAppData}{g}{\ensuremath{\IfNoValueTF{#1}{\mathsf{msg}}{{#1}.\mathsf{msg}}}\xspace}
\NewDocumentCommand{\envPadding}{g}{\ensuremath{\IfNoValueTF{#1}{\mathsf{msgPad}}{{#1}.\mathsf{msgPad}}}\xspace}
\NewDocumentCommand{\envDagrFn}{g o}{\ensuremath{\IfNoValueTF{#1}{\mathsf{oflow}}{{#1}.\mathsf{oflow}\IfNoValueF{#2}{\mathopen{(}{#2}\mathclose{)}}}}\xspace}
\NewDocumentCommand{\envDagrPred}{o o}{\ensuremath{\Pi_{\mathsf{oflow}}\IfNoValueF{#1}{\mathopen{(}{#1}, {#2}\mathclose{)}}}\xspace}
\NewDocumentCommand{\envCoverDagrFn}{g o}{\ensuremath{\IfNoValueTF{#1}{\mathsf{cflow}}{{#1}.\mathsf{cflow}\IfNoValueF{#2}{\mathopen{(}{#2}\mathclose{)}}}}\xspace}
\NewDocumentCommand{\envCoverDagrPred}{o}{\ensuremath{\Pi_{\mathsf{cflow}}\IfNoValueF{#1}{\mathopen{(}{#1}\mathclose{)}}}\xspace}
\NewDocumentCommand{\envExplFn}{o}{%
  \IfNoValueTF{#1}%
  {\ensuremath{\hat{f}}\xspace}%
  {\ensuremath{\hat{f}\mathopen{(}{#1}\mathclose{)}}\xspace}%
}
\NewDocumentCommand{\msgExplFn}{o}{%
  \IfNoValueTF{#1}%
  {\ensuremath{f}\xspace}%
  {\ensuremath{f\mathopen{(}{#1}\mathclose{)}}\xspace}%
}
\NewDocumentCommand{\getEdge}{o}{
  \IfNoValueTF{#1}
  {\ensuremath{\mathsf{getEdge}}\xspace}
  {\ensuremath{\mathsf{getEdge}{\mathopen{(}{#1}\mathclose{)}}}\xspace}
}
\NewDocumentCommand{\decidingPred}{g}{\ensuremath{\mathsf{deciding}\mathopen{(}{#1}\mathclose{)}}\xspace}
\NewDocumentCommand{\dagrPredecessors}{g}{\ensuremath{\setNotation{P}\mathopen{(}{#1}\mathclose{)}}\xspace}
\NewDocumentCommand{\dagrBefore}{g}{\ensuremath{\setNotation{B}\mathopen{(}{#1}\mathclose{)}}\xspace}
\NewDocumentCommand{\dagrAfter}{g}{\ensuremath{\setNotation{A}\mathopen{(}{#1}\mathclose{)}}\xspace}
\NewDocumentCommand{\dagrIsom}{o}{\ensuremath{\IfNoValueTF{#1}{\mathrel{\cong}}{\mathrel{\overset{#1}{\cong}}}}\xspace}
\NewDocumentCommand{\isomVertFn}{o}{%
  \IfNoValueTF{#1}%
  {\ensuremath{\varphi}\xspace}%
  {\ensuremath{\varphi\mathopen{(}{#1}\mathclose{)}}\xspace}%
}
\NewDocumentCommand{\isomVertFnRev}{o}{%
  \IfNoValueTF{#1}%
  {\ensuremath{\varphi^{-1}}\xspace}%
  {\ensuremath{\varphi^{-1}\mathopen{(}{#1}\mathclose{)}}\xspace}%
}

\newcommand{\pendingPool}{\codeSty{PendingPool}\xspace}
\newcommand{\readyPool}{\codeSty{ReadyPool}\xspace}

\NewDocumentCommand{\preDagr}{o}{\ensuremath{\tilde{g}\IfNoValueF{#1}{_{#1}}}\xspace}
\NewDocumentCommand{\preDagrAlt}{}{\ensuremath{\preDagr'}\xspace}
\NewDocumentCommand{\preDagVertex}{o}{\ensuremath{\tilde{x}\IfNoValueF{#1}{_{#1}}}\xspace}
\NewDocumentCommand{\preDagVertFn}{g o}{\ensuremath{{#1}.\mathsf{vert}\IfNoValueF{#2}{\mathopen{(}{#2}\mathclose{)}}}\xspace}

\NewDocumentCommand{\dagBandwidthOverhead}{o}{\ensuremath{o\IfNoValueF{#1}{_{#1}}}\xspace}
\newcommand{\bandwidthOverheadBound}{\ensuremath{c}\xspace}
\NewDocumentCommand{\dagrRandVar}{}{\ensuremath{\mathsf{G}}\xspace}
\NewDocumentCommand{\coverDagrRandVar}{}{\ensuremath{\hat{\mathsf{G}}}\xspace}
\NewDocumentCommand{\maxLeakBit}{o}{\ensuremath{\ell\IfNoValueF{#1}{_{#1}}}\xspace}
\NewDocumentCommand{\maxLeakBitAlt}{o}{\ensuremath{\ell'\IfNoValueF{#1}{_{#1}}}\xspace}
\NewDocumentCommand{\secretRandVar}{}{\ensuremath{\mathsf{U}}\xspace}
\NewDocumentCommand{\mutInfoInf}{g g}%
{%
	\IfNoValueTF{#1}%
	{\ensuremath{\mathbb{I}_{\infty}}\xspace}%
	{\ensuremath{\mathbb{I}_{\infty}\mathopen{}({#1};{#2})\mathclose{}}\xspace}%
}
\NewDocumentCommand{\bandwidthOverheadFn}{o}{
  \IfNoValueTF{#1}%
  {\ensuremath{\mathsf{overhead}}\xspace}
  {\ensuremath{\mathsf{overhead}{\mathopen{}({#1})\mathclose{}}}\xspace}
}
\NewDocumentCommand{\dmmFunc}{g}{
  {\dmmAlgo(#1)\xspace}
}
\NewDocumentCommand{\coverDagrFnTemp}{o}{\ensuremath{\mathsf{cover_{tmp}}\IfNoValueF{#1}{\mathopen{(}{#1}\mathclose{)}}}\xspace}
\NewDocumentCommand{\priorityQueue}{}{\ensuremath{Q}\xspace}
\NewDocumentCommand{\priorityQueueElement}{g g}{\ensuremath{\langle{#1}, {#2}\rangle}\xspace}
\NewDocumentCommand{\dagrSetProcessed}{}{\ensuremath{\dagrSet_{\mathsf{proc}}}\xspace}
\NewDocumentCommand{\enumeratePreDagsProcedure}{o}{\ensuremath{\mathsf{EnumPreDAGs}\IfNoValueF{#1}{\mathopen{(}{#1}\mathclose{)}}}\xspace}
\NewDocumentCommand{\allPreDagsVar}{o}{\ensuremath{\mathsf{allPreDAGs}\IfNoValueF{#1}{\mathopen{(}{#1}\mathclose{)}}}\xspace}
\NewDocumentCommand{\preDagsVar}{o}{\ensuremath{\mathsf{preDAGs}\IfNoValueF{#1}{\mathopen{(}{#1}\mathclose{)}}}\xspace}
\NewDocumentCommand{\nmbrSeparators}{}{\ensuremath{\valNotation{l}}\xspace}
\NewDocumentCommand{\nmbrSeparatorsInt}{}{\ensuremath{1000}\xspace}
\NewDocumentCommand{\enumerateSeparatorProcedure}{o o}{\ensuremath{\mathsf{EnumSeps}\IfNoValueF{#1}{\mathopen{(}{#1}, {#2}\mathclose{)}}}\xspace}
\NewDocumentCommand{\mergeEasyClustersProcedure}{o o o}{\ensuremath{\mathsf{MergeEasyClusters}\IfNoValueF{#1}{\mathopen{(}{#1}, {#2}, {#3}\mathclose{)}}}\xspace}
\NewDocumentCommand{\senderVar}{}{\ensuremath{\mathsf{sender}}\xspace}
\NewDocumentCommand{\easyClustersVar}{o}{\ensuremath{\mathsf{clusters}\IfNoValueF{#1}{\mathopen{(}{#1}\mathclose{)}}}\xspace}
\NewDocumentCommand{\loopIndexVar}{o}{\ensuremath{\mathsf{i}\IfNoValueF{#1}{_{#1}}}\xspace}
\NewDocumentCommand{\coveredOriginalWorkflows}{o}{
  \IfNoValueTF{#1}
  {\ensuremath{\mathsf{covered}}\xspace}
  {\ensuremath{\mathsf{covered}{\mathopen{(}{#1}\mathclose{)}}}\xspace}
}
\NewDocumentCommand{\unifyStunSizeProcedure}{o}{\ensuremath{\mathsf{UnifyStunAndSize}\IfNoValueF{#1}{\mathopen{(}{#1}\mathclose{)}}}\xspace}

\newcommand{\currentTimestamp}{\codeSty{currentTimestamp}\xspace}
\newcommand{\advanceLocalStateAlgo}{\codeSty{advanceLocalState}\xspace}
\newcommand{\setSendTimeAndPaddingAlgo}{\codeSty{setSendTimeAndPadding}\xspace}
\newcommand{\tryEnablePendingEnvelopesAlgo}{\codeSty{tryEnableEnv}\xspace}
\newcommand{\tryCreateDummyEnvelopesAlgo}{\codeSty{tryCreateDummyEnv}\xspace}
\NewDocumentCommand{\handlerFinished}{g}{\ensuremath{\mathsf{finished}\mathopen{(}{#1}\mathclose{)}}\xspace}
\NewDocumentCommand{\sendTimeOfEnvelope}{g}{\ensuremath{\mathsf{sendTime}\mathopen{(}{#1}\mathclose{)}}\xspace}
\NewDocumentCommand{\recvTimeOfEnvelope}{g}{\ensuremath{\mathsf{recvTime}\mathopen{(}{#1}\mathclose{)}}\xspace}
\NewDocumentCommand{\createdCoverVertex}{g g}{\ensuremath{\mathsf{created}\mathopen{(}{#1}, {#2}\mathclose{)}}\xspace}
\NewDocumentCommand{\triggerEnvelope}{g}{\ensuremath{\mathsf{trigger}\mathopen{(}{#1}\mathclose{)}}\xspace}
\NewDocumentCommand{\seenPredecessors}{m}{\ensuremath{\mathsf{seenPreds}\mathopen{(}{#1}\mathclose{)}}\xspace}
\NewDocumentCommand{\allCovers}{}{\ensuremath{\mathsf{allCovers}\mathopen{(}\mathclose{)}}\xspace}
\begin{document}
\title{\sysName: Hiding Workflow Outlines via Overhead-Constrained Padding}
\author{%
\IEEEauthorblockN{Weili Wang}
\IEEEauthorblockA{Duke University}
\and
\IEEEauthorblockN{Matthew Lentz}
\IEEEauthorblockA{Duke University}
\and
\IEEEauthorblockN{Michael K. Reiter}
\IEEEauthorblockA{Duke University}}
\maketitle

\begin{abstract}

Modern applications frequently embody the microservice architecture,
decomposing a single, monolithic application into many smaller,
individual services with application functionality expressed as
workflows over these services.
Unfortunately, while this decomposition enables better manageability and
scalability for many deployments, it enables traffic analysis
based on the topology of interactions among microservices:
workflows, initiated in response to user requests, may vary in their
execution depending on sensitive parameters in the request.
We propose a method to reduce leakage from workflows by adding cover
traffic while enabling developers to effectively explore the
performance-privacy tradeoff space.
Given a set of (original) workflows, we propose algorithms to generate a
set of cover workflows that seek to minimize information leakage while
meeting a message-overhead constraint.
Given these cover workflows, we design a runtime that integrates with
actor-model frameworks to provide this cover traffic while remaining
transparent to the application.
Our evaluation, which applies to traces from the \dsBench
microservices benchmark suite, shows that our approach achieves substantial
privacy gains under practical message-overhead constraints.

\end{abstract}

\section{Introduction}
\label{sec:intro}

Applications are often composed from smaller \textit{microservices}.
For example, Uber~\cite{gluck2020doma}, Airbnb~\cite{tai2021airbnb},
Robinhood~\cite{liu2026robinhood}, Stripe~\cite{tariq2024stripe},
Square~\cite{sultan2022square}, and Netflix~\cite{guo2024netflix} all
run microservice-based systems that handle sensitive data with strict
privacy and security requirements. Each client request leads to the
execution of a \emph{workflow}, which consists of interactions between
microservices to handle the request. These workflows typically differ
not only based on the type of request but also its particulars; e.g.,
in a financial application, moving funds beyond a certain amount might
trigger greater scrutiny and involve microservices that are not used for
smaller transfers. Even if communications are encrypted, these
communication patterns (\emph{outlines}) can thus leak sensitive
information about the requests being processed to a network observer.

The key problem is how to hide these outlines from a network observer,
thereby mitigating leakage, while meeting performance constraints for
practical deployment.
Naively issuing all possible workflows to hide one real workflow is
impractical: real-world applications exhibit numerous possible
workflows as a result of client-facing APIs and request-dependent
control flow in the application logic.
Approaches that focus on point-to-point messages (\eg,
unlinkability) are insufficient due to variations in the number of
messages and microservice processing times as a workflow executes.
Other approaches that address workflows typically restrict application
behavior (\eg, acyclic dataflow) and do not allow for tunable
privacy-performance tradeoffs.

In this paper, we propose a framework called \sysName (a portmanteau
of ``hiding'' and ``outlines''), for generating \textit{cover
workflows} from the original (native) workflows in the system.  That
is, when an original workflow occurs, \sysName enforces that its cover
workflow is observed on the network. Notably, the cover workflow
preserves the messages (and the causal order among those messages) of
the original workflow, but includes the messages of others, as well.
\sysName allows a developer to specify a message(-count) overhead constraint,
\ie, a bound on the amplification of the number of messages in cover
workflows, to provide
strong, practical privacy guarantees. The central challenges we
address in this work are the following:
\begin{itemize}[leftmargin=*]
  \item Naively generating a cover workflow that plays all original
    workflows independently is wasteful because it does not take
    advantage of opportunities to coalesce messages. We develop an
    algorithm to approximate the optimal cover workflow for a set of
    original workflows, as measured by the number of messages it sends
    to hide which of the original workflows is occurring.  We prove the
    approximation ratio of this cover workflow, and further adapt it
    to suppress timing signals resulting from different processing
    delays, as well as message-size signals,
    across original workflows.
  \item When an application invocation is first received, it might not
    be evident which original workflow will end up being executed, as
    this could be determined by decisions made several steps into its
    processing---even after some network messages have been sent.
    Consequently, we develop a runtime algorithm that ensures that
    even while this ambiguity persists, the network-visible behavior
    ensures that the original workflow is protected.
  \item While using a single cover workflow provides ideal privacy, it
    will often substantially degrade performance. Therefore, we
    develop an algorithm to partition the original workflows and
    generate a cover workflow for each block of the partition.  This
    algorithm enforces a bound on the geometric mean, across blocks,
    of the ratios of the messages sent in each cover workflow to the
    messages in any original workflow it covers.  Subject to this
    bound, the blocks are chosen to approximately maximize the
    privacy, as defined by max-leakage~\cite{alvim2012mincapacity,
    issa2020operational}, resulting from the partition and so the
    cover workflows.
\end{itemize}

We empirically evaluate \sysName using \dsBench, an open-source
benchmark suite for cloud microservices.  Our evaluation shows that
\sysName delivers substantial privacy gains at practical cost.  With
moderate message-overhead constraints of $3.1\times$--$3.7\times$, \sysName
reduces the upper bound on a network observer's multiplicative guessing
advantage of any sensitive property of the workflow over blind
guessing by $43\times$, $20.25\times$, and $56.25\times$ for the three
\dsBench applications, respectively. Incurred latency overheads in these cases
are $2.50\times$, $4.42\times$, and $4.79\times$, which are also acceptable.
Moreover, perfect security is achieved at message-overhead
bounds of at most $6.9\times$
for all three applications.
These findings indicate that substantial privacy gains are attainable without
prohibitive overhead.
\section{Related Work}
\label{sec:related}

\sysName is an instance of traffic-analysis defense.
\textit{Traffic analysis} is the study of network traffic
patterns---separate from message content---to infer sensitive
information that is reflected by those patterns.  Historically,
traffic analysis has been used extensively in circumstances where
communication content is encrypted, to support the cryptanalysis of
that traffic, to assist intercept operators, to counter deceptions
attempted by the monitored parties, and to produce intelligence of its
own accord~\cite{borrmann2013history}.  In the context of modern
internet communications research, traffic analysis is most commonly
applied to fingerprint webpages or websites
(\eg,~\cite{sun2002statistical, hintz2002fingerprinting,
  bissias2005privacy, liberatore2006inferring, miller2014clinic,
  gonzalez2016profiling, alan2019diversity}), often despite the use of
Tor (\eg,~\cite{herrmann2009website, panchenko2011website,
  cai2012touching, wang2013improved, juarez2014critical,
  hayes2016kfingerprinting, wang2017walkie}).

A common theme in traffic-analysis defense is to remove a visible
identifier for the sender or receiver from each message in transit.
Instead, the sender broadcasts the message, labeled with an implicit
address that only the intended recipient can recognize is for
it~\cite{pfitzmann1987observability}, or it sends the message in a way
that is tightly coupled with other, synchronous sends (as in
DC-nets~\cite{chaum1988dcnets}) to hide who actually sent it.  Or, it
routes the message through intermediaries (e.g., mix
servers~\cite{chaum1981mixes}, or Tor
relays~\cite{dingledine2004tor}), so that every network-visible
message is to or from an intermediary.  The costs of these techniques
are notorious: Broadcast consumes excessive bandwidth, and sends that
depend on other, synchronized sends can be fragile and
slow~\cite{chaum1988dcnets, golle2004revisited}.  Concentrating
traffic through intermediaries also imposes on latency and fragility,
as the intermediaries themselves can become congested
(e.g.,~\cite{wang2012congestion}).  Numerous efforts have attempted to
address these concerns (\eg,~\cite{wolinsky2012dissent,
  corrigan-gibbs2015riposte, vandenhooff2015vuvuzela, leblond2015herd,
  kwon2017atom}).

Regardless, mechanisms to protect metadata about point-to-point
messages will generally not suffice for our goals, no matter how
performant or reliable.  Consider, for example, two workflows, one for
which the arrival of a message to a microservice induces it to send
messages to two others, and one for which that arrival induces that
microservice to send messages to three.  Even if the destinations of
those messages are hidden (e.g., using receiver-anonymous sends), the
number of messages, if visible on the network, will enable the traffic
analyst to differentiate one workflow from the other.  Similarly, if
the microservice processes the message arrival for different amounts
of time in the two workflows, then this timing difference would
divulge which workflow is being executed, even if the number of
message sends is hidden.  Hiding these aspects of multi-stage
workflows is central to our concerns here, but is largely ignored in
techniques that focus only on individual point-to-point connections.

In contrast to \sysName, a significant body of work has been developed
to shape traffic at the packet or object level to provide privacy for
some aspect of point-to-point traffic (\eg,~\cite{wright2009morphing,
  zhang2022streaming, sabzi2024netshaper}).  These works address a
complementary set of concerns than \sysName does.  \sysName focuses on
preventing leakage about the workflow being executed, based only on
the number of messages sent, their sizes,
the endpoints between which they are
exchanged, and the timing
and causal order of their sending.  However,
\sysName pays no attention to further
shaping the transmission of any of these messages individually,
leaving this task to the complementary body of work focused on these
issues.

Prior work on limiting multi-stage workflow leakage to a network
observer has, to our knowledge, been limited to oblivious
dataflow/query systems (\eg,~\cite{schuster2015vc3,
  ohrimenko2015mapreduce, dinh2015m2r, zheng2017opaque}).  These
systems implement traffic-analysis-resistant dataflow among secure
nodes (often, implemented in trusted execution environments) that
constitute the vertices of a directed acyclic graph (DAG).  The
microservice scenario we consider here, in contrast, does not give
rise to only acyclic dataflows, and while our modeling of microservice
traffic does use DAGs, the vertices of these graphs are instead the
\textit{messages} among nodes, and the acyclic relation their causal
relationships~\cite{lamport1978time}.  As such, the dataflows we
consider can indeed be cyclic, which makes hiding them considerably
more difficult, since batching or mixing messages can stall entire
dataflow cycles.

\section{Problem Statement}
\label{sec:problem}

\subsubsection*{Applications, actors, and workflows}

\begin{figure*}[t]
    \centering
    \includegraphics[width=\linewidth]{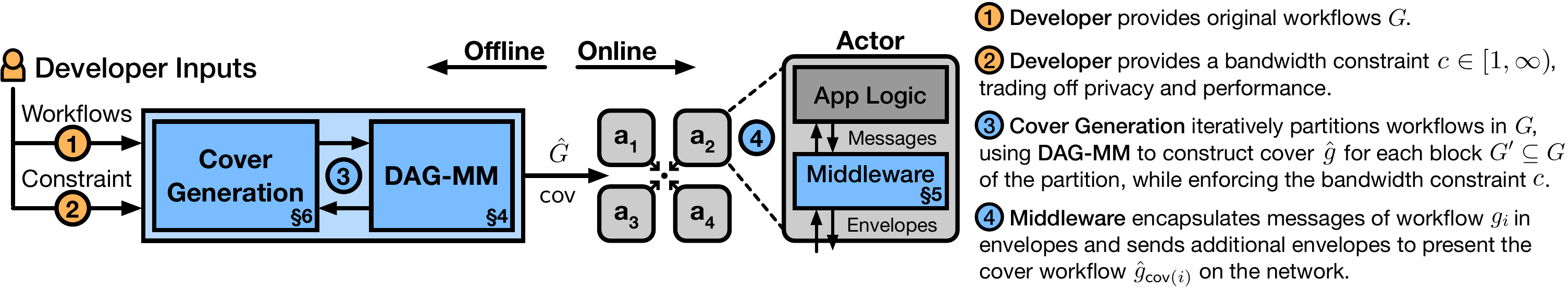}
    \caption{Overview of our approach, split into offline and online
      portions. Blue components represent our
      algorithms.}
    \label{fig:overview}
\end{figure*}

A distributed application comprises a collection of
\textit{actors}~\cite{agha1985actors, storti2015actors}, each hosted
on a physical \textit{node} and each having: a unique, immutable
address; an inbox into which \textit{messages} sent to that address
are placed when they arrive; a private memory; and a
\textit{message handler}, \ie, an algorithm for
processing the next message in the inbox.  This handler can do zero
or more of: (i) local computation; (ii) sending a message to another
actor for which it already has an address; or (iii) creating an
additional actor on the same physical node,\footnote{An actor can be
created on a different physical node by sending a message to a
``manager actor'' on that node, requesting the creation.} by which the
actor obtains an address for the new actor.  The actor processes each
message in finite time via one execution of its message handler,
and processes messages sequentially, one after the other.

An \textit{application invocation} is the invocation of an actor from
outside the application, \ie, by sending an invocation request to one
of its actors.  An application invocation induces a sequence of
\textit{events} (possibly of length zero) at each of the application's
actors.  These events are message sends only---we clarify why we omit
actor creations below---and we assume the total
set of such induced events is finite per application invocation.  In
addition, we define a partial order ``happens before''
over them~\cite{lamport1978time}.  This partial order is the
transitive closure of the smallest relation \happensBefore satisfying:
If events \happensBeforeEvent and \happensBeforeEventAlt occur
consecutively within the same execution of an actor's message handler
, then $\happensBeforeEvent \happensBefore \happensBeforeEventAlt$;
and if \happensBeforeEvent is a message send for which
\happensBeforeEventAlt is the first message-send event by its
destination actor when processing this message, then
$\happensBeforeEvent \happensBefore \happensBeforeEventAlt$.

We represent any such relation as a directed acyclic graph \dagr,
called an \textit{original workflow}, with vertices \vertices{\dagr}
and edges \edges{\dagr}. Each vertex denotes a message-send event.
The vertex \vertex has a corresponding type \vertexType{\vertex} that
specifies the address of the actor producing this message
(\vertexSender{\vertex}), and the address of the actor to which the
message is sent (\vertexReceiver{\vertex}). There is an edge \edge in
\edges{\dagr} from vertex \edgeFrom{\edge} to vertex \edgeTo{\edge} if
$\edgeFrom{\edge} \happensBefore \edgeTo{\edge}$.  So, by the
definition of \happensBefore, if $\edge \in \edges{\dagr}$ then either
$\vertexSender{\edgeFrom{\edge}} = \vertexSender{\edgeTo{\edge}}$
(\ie, the same actor sends consecutive messages) or
$\vertexReceiver{\edgeFrom{\edge}} = \vertexSender{\edgeTo{\edge}}$
(\ie, the actor receiving one message sends another when processing
it).  Moreover, if $\edgeFrom{\edge[1]} = \edgeFrom{\edge[2]} =
\vertex$ for distinct $\edge[1], \edge[2] \in \edges{\dagr}$, then
$\vertexType{\edgeTo{\edge[1]}} \neq \vertexType{\edgeTo{\edge[2]}}$,
since $\{\vertexSender{\edgeTo{\edge[1]}}$,
$\vertexSender{\edgeTo{\edge[2]}}\}$ $=$ $\{\vertexSender{\vertex}$,
$\vertexReceiver{\vertex}\}$ (and \vertexSender{\vertex},
\vertexReceiver{\vertex} are never the same).  Finally, we assume that
in any original workflow \dagr, there is only one source vertex (\ie,
having in-degree of zero), denoted $\source{\dagr} \in
\vertices{\dagr}$, which corresponds to the first sent message when
processing the invocation that initiates the workflow.

\subsubsection*{Threat model}

The adversary possesses the distributed application software (\ie, the
actor software) and is a passive observer of the entire network in
which the distributed application resides.
We assume the adversary observes only the internal communication of
the application, and external interaction (\ie, client requests and responses)
is not considered.
The adversary is
allowed to observe workflow events (\ie, message sends) as they occur.
However, it has no visibility into actor creations, since they occur
internally to a physical node, or actors' internal execution states.
(Though messages between actors on the same physical node might also
have no visible effects outside that node, for simplicity we do not
distinguish messages sent between co-resident actors from others,
allowing the attacker to observe all of them.)
We also presume that
messaging between nodes hides any other information beyond the message
type (sender and receiver) and message size from the adversary, as can be
achieved through message encryption.

We are concerned with the adversary's ability to infer sensitive
information, \eg, the arguments with which the application was
invoked, from the events that it can observe (since different
arguments can induce different workflows).  Formally, the defender
specifies a set \dagrSet of original workflows, such that the attacker
distinguishing the execution of one original workload from another in
this set might divulge sensitive information to the attacker.  The
attacker's goal, then, is to infer which $\dagr \in \dagrSet$ is
executed in any given application invocation.  We presume that the
original workflows do not have associated physical-world effects (\eg,
turning on a light) that the attacker can use; rather, the attacker
can only see message-send events at runtime.

\subsubsection*{Our goal}

To interfere with the attacker, the defender will deploy middleware to
``pad'' the workflows \dagrSet with extra events to create a set
of \textit{cover workflows} \coverDagrSet that obscures which original
workflow in \dagrSet is executed.  Each cover workflow $\coverDagr \in
\coverDagrSet$ is a directed acyclic graph of the same form as
original workflows (\ie, having vertices \vertices{\coverDagr} with
types, and directed edges \edges{\coverDagr}) except that
it can have multiple source vertices; we denote the set of source
vertices in \coverDagr by $\sources{\coverDagr} \subseteq
\vertices{\coverDagr}$.  Formally, we say that \coverDagrSet is a set
of cover workflows for \dagrSet if for every $\dagr \in \dagrSet$,
there is a $\coverDagr \in \coverDagrSet$ of which \dagr is a
subgraph.  We refer to the objects sent by the middleware when
executing a cover workflow---corresponding to vertices in
\vertices{\coverDagr}---as \textit{envelopes}, some of which will
contain original-workflow \textit{messages}.

In the limit, the middleware could play a single cover workflow
\coverDagr that is the union of \textit{every} $\dagr \in \dagrSet$,
\ie, simulating all original workflows when it executes any of them.
However, our goal is to implement cover workflows more efficiently, in
terms of the number of extra envelopes sent and the delays imposed to
execute an original workflow, while ensuring quantifiable (albeit
imperfect) workflow privacy.

The framework we develop includes both a way to compute a set
\coverDagrSet of cover workflows and a method to determine at runtime
how to induce events (send envelopes) so that the adversary ends up
observing one of these cover workflows.  A challenge in executing
these cover workflows correctly is that our middleware may not know
which original workflow \dagr is being executed until a certain
execution point is reached, since different original workflows may
share the same prefix of message-send events. As such, our middleware
must be able to infer which original workflows are possible given the
events that have occurred so far, and then decide how to proceed with
the cover workflow accordingly. Moreover, cover workflow computation
should also consider the middleware's capabilities and limitations to
ensure that the cover workflows can be correctly executed at runtime.

As summarized in \cref{fig:overview},
our method for creating a single cover workflow for a set of original
workflows will be described in \cref{sec:algo}, our middleware for
inducing one of the cover workflows will be described in
\cref{sec:runtime}, and our cover generation algorithm for generating
\coverDagrSet will be described in \cref{sec:cover_gen}.
All stages require no modifications to the distributed application, though our
middleware will manage events (\ie, envelope sends) and leverage
awareness of when an actor completes a message's processing.

\section{\dmmAlgo Algorithm}
\label{sec:algo}

In this section, we describe an algorithm called \dmmAlgo, which produces a
\textit{single} cover workflow \coverDagr for a set \dagrSet of original
workflows, with the goal of minimizing the number of vertices in \coverDagr.
Recall that vertices in \coverDagr correspond to envelopes that must be sent
when executing any $\dagr \in \dagrSet$, and so minimizing the vertices in
\coverDagr corresponds to minimizing network traffic.  In subsequent
sections we will consider how to partition \dagrSet and apply \dmmAlgo to
individual blocks of that partition.  For now, however, we focus on using
\dmmAlgo to produce a single \coverDagr for all of \dagrSet.

\subsection{Basic algorithm}
\label{sec:algo:dag-mm}

We leverage a few additional notations in this and subsequent
sections.  \nats[\nmbrDagrs] denotes the set $\{1, \ldots,
\nmbrDagrs\}$.  For a set $\vertexSet \subseteq \vertices{\dagr}$ of
vertices, we use \inducedDagr{\dagr}{\vertexSet} to denote the
subgraph of \dagr, with:
\begin{align*}
  \vertices{\inducedDagr{\dagr}{\vertexSet}}
  & = \vertices{\dagr} \cap \vertexSet \\
  \edges {\inducedDagr{\dagr}{\vertexSet}}
  & = \edges{\dagr} \cap (\vertexSet \times \vertexSet)
\end{align*}
We denote by $\sources{\inducedDagr{\dagr}{\vertexSet}} \subseteq
\vertices{\inducedDagr{\dagr}{\vertexSet}}$ the vertices of
\inducedDagr{\dagr}{\vertexSet} with zero in-degree.  We use
\characterSet to denote the set of possible types for vertices (which
so far include only the sender \vertexSender{\vertex} and receiver
\vertexReceiver{\vertex} for vertex \vertex); \ie, each $\vertex \in
\vertices{\dagr}$ has $\vertexType{\vertex} \in \characterSet$.

For each original workflow $\dagr \in \dagrSet$ and $\vertex \in
\vertices{\dagr}$, let \dagrBefore{\vertex} and \dagrAfter{\vertex}
denote the sets of vertices in \vertices{\dagr} that can reach \vertex
(``before \vertex'') and can be reached from \vertex (``after
\vertex''), respectively, by following zero or more edges in
\edges{\dagr}; in particular, $\dagrBefore{\vertex} \cap
\dagrAfter{\vertex} = \{\vertex\}$.  This notation extends naturally
to a cover workflow \coverDagr: for any $\coverVertex \in
\vertices{\coverDagr}$, \dagrBefore{\coverVertex} and
\dagrAfter{\coverVertex} denote the sets of vertices in
\vertices{\coverDagr} that can reach \coverVertex and can be reached
from \coverVertex, respectively.

We write $\dagr \dagrIsom \dagrAlt$ if \dagr and \dagrAlt are
isomorphic. In our context, two workflows \dagr and \dagrAlt are
isomorphic if and only if there is a bijection $\isomVertFn:
\vertices{\dagr} \rightarrow \vertices{\dagrAlt}$ such that (1)
$\forall \vertex \in \vertices{\dagr}: \vertexType{\vertex} =
\vertexType{\isomVertFn[\vertex]}$, (2) $\forall \edge \in
\edges{\dagr}: \exists \edgeAlt \in \edges{\dagrAlt}:
\edgeFrom{\edgeAlt} = \isomVertFn[\edgeFrom{\edge}] \wedge
\edgeTo{\edgeAlt} = \isomVertFn[\edgeTo{\edge}]$, and (3) $\forall
\edgeAlt \in \edges{\dagrAlt}: \exists \edge \in \edges{\dagr}:
\edgeFrom{\edge} = \isomVertFnRev[\edgeFrom{\edgeAlt}] \wedge
\edgeTo{\edge} = \isomVertFnRev[\edgeTo{\edgeAlt}]$.  This isomorphism
definition also extends to induced subgraphs of workflows.  For each
$\dagrIdx \in \nats[\nmbrDagrs]$ and $\vertex[\dagrIdx] \in
\vertices{\dagr[\dagrIdx]}$, let $\getIsomVerts[\vertex[\dagrIdx]]
\subseteq \nats[\nmbrDagrs] \times \bigcup_{{\dagrIdxAlt \in
    \nats[\nmbrDagrs]}} \vertices{\dagr[\dagrIdxAlt]}$ be a partial
function, for which $\getIsomVerts[\vertex[\dagrIdx]][\dagrIdxAlt]$ is
the unique vertex $\vertex[\dagrIdxAlt] \in
\vertices{\dagr[\dagrIdxAlt]}$ satisfying
$\inducedDagr{\dagr[\dagrIdx]}{\dagrBefore{\vertex[\dagrIdx]}}
\dagrIsom
\inducedDagr{\dagr[\dagrIdxAlt]}{\dagrBefore{\vertex[\dagrIdxAlt]}}$
if such a vertex exists; otherwise, it is undefined.  The uniqueness
follows from the definition of original workflows
(\cref{sec:problem}).  For every vertex $\vertex[\dagrIdx] \in
\vertices{\dagr[\dagrIdx]}$,
$\getIsomVerts[\vertex[\dagrIdx]][\dagrIdx] = \vertex[\dagrIdx]$, and
if $\getIsomVerts[\vertex[\dagrIdx]][\dagrIdxAlt] =
\vertex[\dagrIdxAlt]$, then
$\getIsomVerts[\vertex[\dagrIdxAlt]][\dagrIdx] = \vertex[\dagrIdx]$.
For a partial function \genericFn, let \domain{\genericFn} denote the domain
elements on which \genericFn is defined.

\begin{algorithm}
  \caption{\dmmAlgo}
  \label{algo:dag-mm}

  \KwIn{A set $\dagrSet = \{\dagr[\dagrIdx]\}_{\dagrIdx\in\nats[\nmbrDagrs]}$ of original workflows}
  \KwOut{A cover workflow \coverDagr}

  $\coverDagr \gets \newGraph{\vertices \gets \emptyset, \edges \gets \emptyset}$ \\ \label{algo:dag-mm:newGraph}

  \nonl\strut

  \For{$\dagrIdx \in \nats[\nmbrDagrs]$}{\label{algo:dag-mm:init-srcs}%
    $\vertexSet[\dagrIdx] \gets \{\source{\dagr[\dagrIdx]}\}$}
  \makeCover \\ \label{algo:dag-mm:makeCover-srcs}

  \nonl\strut

  \For{$\dagrIdx \in \nats[\nmbrDagrs]$}{\label{algo:dag-mm:init-others}%
    $\vertexSet[\dagrIdx] \gets \vertices{\dagr[\dagrIdx]} \setminus \{\source{\dagr[\dagrIdx]}\}$
  }
  \makeCover \\ \label{algo:dag-mm:makeCover-others}

  \nonl\strut

  \Fn{\label{algo:dag-mm:makeCover}\makeCover}{%
    \While{$\exists \dagrIdx \in \nats[\nmbrDagrs] : \vertexSet[\dagrIdx] \neq \emptyset$}{\label{algo:dag-mm:test-empty}%
      $\pluralityChar \leftarrow \displaystyle \arg \max_{\genericChar \in
        \characterSet} \setSize{\cset{\Bigg}{\dagrIdx}{\exists \vertex:
          \left(\begin{array}[m]{@{}r@{}}
            \vertex \in \sources{\inducedDagr{\dagr[\dagrIdx]}{\vertexSet[\dagrIdx]}} \\
            \wedge~\vertexType{\vertex} = \genericChar
          \end{array}\right)}}$ \\ \label{algo:dag-mm:choose-type}

      $\coverVertex \gets \newVertex{\vertexType \gets \pluralityChar, \vertexSize \gets 0}$ \\ \label{algo:dag-mm:newVertex}
      $\coverVertexSet \gets \emptyset$ \\
      $\selectedVerts \gets \emptyset$
      \label{algo:dag-mm:select-vertex-init} \\
      \For{$\dagrIdx \in \nats[\nmbrDagrs]$}{
        \label{algo:dag-mm:select-vertex-loop-begin}
        $\vertexAlt[\dagrIdx] \getsr
        \cset{\big}{\vertex}{
          \vertex \in \sources{\inducedDagr{\dagr[\dagrIdx]}
            {\vertexSet[\dagrIdx]}} \wedge \vertexType{\vertex} =
          \pluralityChar}$ \label{algo:dag-mm:choose-vertex}\\
        \If{$\vertexAlt[\dagrIdx] \neq \bot \wedge \domain{\getIsomVerts[\vertexAlt[\dagrIdx]]} \cap \domain{\selectedVerts} = \emptyset$}{
          \label{algo:dag-mm:select-vertex-loop-check}
          $\selectedVerts \gets \selectedVerts \cup \getIsomVerts[\vertexAlt[\dagrIdx]]$ \label{algo:dag-mm:select-vertex-loop-set-selectedVerts}
        }
      }

      \For{$\dagrIdx \in \nats[\nmbrDagrs]$}{
        $\vertex[\dagrIdx] \gets \selectedVerts[\dagrIdx]$ \label{algo:dag-mm:choose-vertex-in-select} \\
        \If{$\vertex[\dagrIdx] \neq \bot$}{%
          $\vertexCoversFn{\coverVertex}[\dagrIdx] \gets \vertex[\dagrIdx]$ \\ \label{algo:dag-mm:covers}
          $\vertexCoveredBy{\vertex[\dagrIdx]} \gets \coverVertex$ \\ \label{algo:dag-mm:isCoveredBy}
          $\vertexSize{\coverVertex} \gets \max\{\vertexSize{\coverVertex}, \vertexSize{\vertex[\dagrIdx]}\}$ \\ \label{algo:dag-mm:set-vertex-size}
          $\vertexSet[\dagrIdx] \gets \vertexSet[\dagrIdx] \setminus \{\vertex[\dagrIdx]\}$ \\ \label{algo:dag-mm:remove-covered}
          \For{$\edge \in \cset{\big}{\edgeAlt}{\edgeAlt \in \edges{\dagr[\dagrIdx]} \wedge \edgeTo{\edgeAlt} = \vertex[\dagrIdx]}$}{\label{algo:dag-mm:inbound-edges}%
            $\coverVertexAlt \gets \vertexCoveredBy{\edgeFrom{\edge}}$ \label{algo:dag-mm:edge-from} \\
            $\coverVertexSet \gets \coverVertexSet \cup \{\coverVertexAlt\}$ \\ \label{algo:dag-mm:edges-to-add}
            $\maxStun[\coverVertexAlt][\coverVertex]~\gets
            \begin{array}[t]{@{}l@{}}
              \maxStun[\coverVertexAlt][\coverVertex] = \bot ~?~ \edgeStun{\edge} \\
              ~:~\max\{\maxStun[\coverVertexAlt][\coverVertex], \edgeStun{\edge}\}
            \end{array}$
            \label{algo:dag-mm:set-stun}
          }
        }
      }
      $\vertices{\coverDagr} \gets \vertices{\coverDagr} \cup \{\coverVertex\}$ \\ \label{algo:dag-mm:add-vertex}
      \For{$\coverVertexAlt \in \coverVertexSet$}{\label{algo:dag-mm:add-edges}%
        $\coverEdge \gets \newEdge{\begin{array}{@{}l@{}}
            \edgeFrom \gets \coverVertexAlt,
            \edgeTo \gets \coverVertex, \\
            \edgeStun \gets \maxStun[\coverVertexAlt][\coverVertex]
        \end{array}}$ \\ \label{algo:dag-mm:newEdge}
        $\edges{\coverDagr} \gets \edges{\coverDagr} \cup \{\coverEdge\}$ \\ \label{algo:dag-mm:add-edge}
      }
    }
  }
\end{algorithm}

We present our algorithm in \cref{algo:dag-mm}.
In this pseudocode listing, the expression $\max_{\genericItem \in
  \genericSet} \genericExpr[\genericItem]$
evaluates to the largest value
in $\{\genericExpr[\genericItem]\}_{\genericItem \in \genericSet}$,
and $\arg \max_{\genericItem \in \genericSet}
\genericExpr[\genericItem]$ (line~\ref{algo:dag-mm:choose-type})
returns an arbitrary $\genericItemAlt \in \genericSet$ such that
$\genericExpr[\genericItemAlt] = \max_{\genericItem \in \genericSet}
\genericExpr[\genericItem]$.
The $\getsr$ operator (\ref{algo:dag-mm:choose-vertex}) returns an
arbitrary element of the set on its right-hand side, and $\bot$ if
that set is empty.  Each edge \edge has an associated integer value
called \edgeStun{\edge} that will be discussed in
\cref{sec:algo:stun}; for the purposes of this section, simply treat
this value as zero.  As such, the value
\maxStun[\coverVertexAlt][\coverVertex], computed in
line~\ref{algo:dag-mm:set-stun} and used in
line~\ref{algo:dag-mm:newEdge} to set \edgeStun{\coverEdge}, remains
zero for the purposes of this section.

After initializing \coverDagr with empty node and
edge sets (\ref{algo:dag-mm:newGraph}), the algorithm invokes the
procedure \makeCover (\ref{algo:dag-mm:makeCover}) twice: once after
initializing each set \vertexSet[\dagrIdx] to include
\source{\dagr[\dagrIdx]}
(lines~\ref{algo:dag-mm:init-srcs}--\ref{algo:dag-mm:makeCover-srcs}),
which ensures that the vertex
\vertexCoveredBy{\source{\dagr[\dagrIdx]}} that covers it is in
\sources{\coverDagr}, and once after initializing each
\vertexSet[\dagrIdx] to include the other vertices in \dagr[\dagrIdx]
(\ref{algo:dag-mm:init-others}--\ref{algo:dag-mm:makeCover-others}).
\makeCover creates a vertex \coverVertex (\ref{algo:dag-mm:newVertex})
for \coverDagr (\ref{algo:dag-mm:add-vertex}) with a type that equals
that of some source \vertex[\dagrIdx] in as many of the induced graphs
\inducedDagr{\dagr[\dagrIdx]}{\vertexSet[\dagrIdx]} as possible
(\ref{algo:dag-mm:choose-type}).  \makeCover records (in
lines~\ref{algo:dag-mm:covers}--\ref{algo:dag-mm:isCoveredBy}) the
vertex \vertex[\dagrIdx] in \dagr[\dagrIdx]
(\ref{algo:dag-mm:choose-vertex-in-select}) that \coverVertex covers,
and then removes
\vertex[\dagrIdx] from \vertexSet[\dagrIdx] since \vertex[\dagrIdx]
has now been covered (\ref{algo:dag-mm:remove-covered}).  \makeCover
additionally identifies any vertex \coverVertexAlt previously added to
\coverDagr for which there is an edge $\edge \in
\edges{\dagr[\dagrIdx]}$ from the vertex it covers in \dagr[\dagrIdx]
(\ie, $\coverVertexAlt = \vertexCoveredBy{\edgeFrom{\edge}}$) to
\vertex[\dagrIdx]
(\ref{algo:dag-mm:inbound-edges}--\ref{algo:dag-mm:edge-from}); each
such \coverVertexAlt is accumulated into a set \coverVertexSet
(\ref{algo:dag-mm:edges-to-add}).  Finally, a corresponding edge is
added to \coverDagr
(\ref{algo:dag-mm:add-edges}--\ref{algo:dag-mm:add-edge}) once
\coverVertex is added (\ref{algo:dag-mm:add-vertex}).

If \vertex[\dagrIdx] is covered by \coverVertex, then, for every
$\dagrIdxAlt \in \domain{\getIsomVerts[\vertex[\dagrIdx]]}$, the
vertex $\getIsomVerts[\vertex[\dagrIdx]][\dagrIdxAlt]$ is also covered
by \coverVertex.  This is ensured in
lines~\ref{algo:dag-mm:select-vertex-init}--\ref{algo:dag-mm:select-vertex-loop-set-selectedVerts},
where \makeCover coordinates vertex selection across the original
workflows using a partial function $\selectedVerts \subseteq
\nats[\nmbrDagrs] \times \bigcup_{\dagrIdx \in \nats[\nmbrDagrs]}
\vertices{\dagr[\dagrIdx]}$.  First, \selectedVerts is initialized as
an empty partial function (line~\ref{algo:dag-mm:select-vertex-init})
to indicate that no vertex has been selected to be covered by
\coverVertex.  Then, for each original workflow \dagr[\dagrIdx], we
choose an eligible vertex \vertexAlt[\dagrIdx] of type \pluralityChar
(\ref{algo:dag-mm:choose-vertex}) and add its mapping
\getIsomVerts[\vertexAlt[\dagrIdx]] into \selectedVerts
(\ref{algo:dag-mm:select-vertex-loop-set-selectedVerts}) if doing so
would create no conflicts
(\ref{algo:dag-mm:select-vertex-loop-check}).  These steps ensure that
corresponding vertices identified by \getIsomVerts are selected
together and covered by the same cover vertex.

The partial function \getIsomVerts can be precomputed without invoking a
general graph-isomorphism algorithm.
We process each original workflow in topological order and assign each
vertex a canonical signature determined by its type and its predecessors'
canonical signatures.
Two vertices have the same signature if and only if their induced prefix
subgraphs are isomorphic. Grouping vertices by signature yields
\getIsomVerts.
This preprocessing visits every vertex and
edge once and therefore takes time proportional to
$\sum_{\dagrIdx \in
  \nats[\nmbrDagrs]} \setSize{\vertices{\dagr[\dagrIdx]}} +
\sum_{\dagrIdx \in \nats[\nmbrDagrs]}
\setSize{\edges{\dagr[\dagrIdx]}}$.

The total number of iterations of the while loop
(\ref{algo:dag-mm:test-empty}--\ref{algo:dag-mm:add-edge}) across both
invocations of \makeCover is at most $\sum_{\dagrIdx \in
  \nats[\nmbrDagrs]} \setSize{\vertices{\dagr[\dagrIdx]}}$, since each
iteration removes some vertex \vertex[\dagrIdx] from some
\vertexSet[\dagrIdx] (\ref{algo:dag-mm:remove-covered}).  Moreover, in
the iteration when \vertex[\dagrIdx] is covered, edges $\edge \in
\edges{\dagr[\dagrIdx]}$ for which $\edgeTo{\edge} =
\vertex[\dagrIdx]$ must be examined (\ref{algo:dag-mm:inbound-edges}).
So, over all such iterations, each edge must be considered once.
Consequently, including the computation of
\getIsomVerts, the algorithm runs in time proportional to
$\sum_{\dagrIdx \in
  \nats[\nmbrDagrs]} \setSize{\vertices{\dagr[\dagrIdx]}} +
\sum_{\dagrIdx \in \nats[\nmbrDagrs]}
\setSize{\edges{\dagr[\dagrIdx]}}$.

Recall that the goal of \dmmAlgo was to produce a \coverDagr with the
fewest vertices.  \dmmAlgo does not achieve this goal perfectly, but
\cref{prop:upper_bound} in \cref{sec:algo:proofs} proves that the
number of vertices in \coverDagr is within a factor of \nmbrDagrs of
optimal.

\subsection{Incorporating padding and processing delays}
\label{sec:algo:stun}

The \dmmAlgo algorithm from \cref{sec:algo:dag-mm} produces one cover
workflow \coverDagr for the original workflows $\dagrSet =
\{\dagr[\dagrIdx]\}_{\dagrIdx \in \nats[\nmbrDagrs]}$.  Ensuring that
\coverDagr is played to cover any original workflow therefore hides
which of the original workflows \dagr[\dagrIdx] induced it.  To ensure
this hiding, however, the implementation of the \coverDagr execution
should account for any side channels that might divulge
\dagr[\dagrIdx] to the attacker. Because we are focused on a network
attacker, the side channels of primary concern that we have not yet
addressed are the \textit{sizes} of messages and the \textit{delays}
between the receipt of one message and the sending of the next.

Message size padding is computed in \makeCover.
\vertexSize{\vertex} records the size of the message represented by \vertex,
and we assume it is an upper bound on the message size.
For each cover vertex \coverVertex, \makeCover initializes
\vertexSize{\coverVertex} to 0 (\ref{algo:dag-mm:newVertex})
and then updates it to the maximum size of the original vertices it
covers (\ref{algo:dag-mm:set-vertex-size}).
At runtime, each message corresponding to \vertex is padded to have
size \vertexSize{\vertexCoveredBy{\vertex}} so the original message size
is hidden.

Next, we focus on extending the
\dmmAlgo algorithm to produce a cover workflow \coverDagr that
includes instructions regarding the \textit{timing} with which
messages should be sent, to suppress leakage due to processing delays.
For an edge $\edge \in \edges{\dagr[\dagrIdx]}$ that connects a vertex
\vertexAlt (representing message \msgAlt) to a vertex \vertex
(representing message \msg), we define \edgeStun{\edge} to be the time
between the receipt of \msgAlt and the sending of \msg (if
$\vertexReceiver{\vertexAlt} = \vertexSender{\vertex}$), or the time
between the sending of \msgAlt and the sending of \msg (if
$\vertexSender{\vertexAlt} = \vertexSender{\vertex}$).
We assume that \edgeStun{\edge} is an upper bound on this delay during
execution of \dagr[\dagrIdx].
Intuitively,
\edgeStun{\edge} is the time \vertexSender{\vertex} spent preparing to
send \msg, which we wish to hide.  As such, when adding a new edge
\coverEdge to \edges{\coverDagr} with $\edgeFrom{\coverEdge} =
\coverVertexAlt$ and $\edgeTo{\coverEdge} = \coverVertex$
(\ref{algo:dag-mm:add-edges}--\ref{algo:dag-mm:add-edge} in
\cref{algo:dag-mm}), \dmmAlgo calculates its processing delay
\edgeStun{\coverEdge} to be the maximum, over all $\dagrIdx \in
\nats[\nmbrDagrs]$, of $\edgeStun{\edge}$ for the edge $\edge \in
\edges{\dagr[\dagrIdx]}$ such that $\vertexCoveredBy{\edgeFrom{\edge}}
= \coverVertexAlt$ and $\vertexCoveredBy{\edgeTo{\edge}} =
\coverVertex$, if any.  This maximum value is denoted
\maxStun[\coverVertexAlt][\coverVertex] and is calculated in
line~\ref{algo:dag-mm:set-stun}.

\subsection{Properties}
\label{sec:algo:properties}

The \dmmAlgo algorithm ensures the following properties of the cover
workflow that will be useful in the proof for our runtime algorithm,
described in \cref{sec:runtime}.
We prove these properties in \cref{sec:algo:proofs}.
\begin{enumerate}[label=\textbf{P\arabic*}]
  \item \label{property:cover_srcs_same_sender}
    For all $\dagr[\dagrIdx] \in \dagrSet$,
    $\vertexCoveredBy{\source{\dagr[\dagrIdx]}} \in \sources{\coverDagr}$.
    Also, if for all $\dagr[\dagrIdx], \dagr[\dagrIdxAlt] \in \dagrSet$,
    $\vertexSender{\source{\dagr[\dagrIdx]}} = \vertexSender{\source{\dagr[\dagrIdxAlt]}}$, then
    for all distinct $\coverVertex,
    \coverVertexAlt \in \sources{\coverDagr}$,
    $\vertexSender{\coverVertex} = \vertexSender{\coverVertexAlt}$ and
    $\vertexReceiver{\coverVertex} \neq \vertexReceiver{\coverVertexAlt}$.

  \item \label{property:edge_def}
    For all $\coverEdge \in \edges{\coverDagr}$, either
    $\vertexSender{\edgeFrom{\coverEdge}} =
    \vertexSender{\edgeTo{\coverEdge}}$ or
    $\vertexReceiver{\edgeFrom{\coverEdge}} =
    \vertexSender{\edgeTo{\coverEdge}}$.

  \item \label{property:cover_verts} For each $\dagr[\dagrIdx] \in
    \dagrSet$ and $\vertex \in \vertices{\dagr[\dagrIdx]}$,
    $\vertexCoveredBy{\vertex} \in \vertices{\coverDagr}$,
    $\vertexType{\vertexCoveredBy{\vertex}} = \vertexType{\vertex}$, and
    $\vertexCoversFn{\vertexCoveredBy{\vertex}}[\dagrIdx] =
    \vertex$. There cannot be two different vertices \coverVertex and
    \coverVertexAlt in \vertices{\coverDagr} such that
    $\vertexCoversFn{\coverVertex}[\dagrIdx] =
    \vertexCoversFn{\coverVertexAlt}[\dagrIdx]
    \neq \bot$.

  \item \label{property:cover_edges} For any
    two distinct vertices $\vertex, \vertexAlt \in
    \vertices{\dagr[\dagrIdx]}$, if there is an edge from \vertex to
    \vertexAlt in \dagr[\dagrIdx], then there is an edge from
    $\vertexCoveredBy{\vertex}$ to $\vertexCoveredBy{\vertexAlt}$ in
    \coverDagr.  Conversely, for any edge $\coverEdge \in
    \edges{\coverDagr}$, there are $\dagr[\dagrIdx] \in \dagrSet$ and
    $\edge \in \edges{\dagr[\dagrIdx]}$ such that $\edgeFrom{\coverEdge} =
    \vertexCoveredBy{\edgeFrom{\edge}}$ and $\edgeTo{\coverEdge} =
    \vertexCoveredBy{\edgeTo{\edge}}$.

  \item \label{property:isom_verts_have_same_cover_vert}
    For any two distinct $\dagr[\dagrIdx], \dagr[\dagrIdxAlt] \in
    \dagrSet$, and any vertices $\vertex \in
    \vertices{\dagr[\dagrIdx]}$ and $\vertexAlt \in
    \vertices{\dagr[\dagrIdxAlt]}$, if
    $\inducedDagr{\dagr[\dagrIdx]}{\dagrBefore{\vertex}} \dagrIsom
    \inducedDagr{\dagr[\dagrIdxAlt]}{\dagrBefore{\vertexAlt}}$ then
    $\vertexCoveredBy{\vertex} = \vertexCoveredBy{\vertexAlt}$.

  \item \label{property:cover_stun_geq_original_stun}
    For all $\dagr[\dagrIdx] \in \dagrSet$ and all
    $\edge \in \edges{\dagr[\dagrIdx]}$,
    if \coverEdge is the edge in \coverDagr that corresponds to \edge (\ie, \edgeFrom{\coverEdge} = \vertexCoveredBy{\edgeFrom{\edge}} and \edgeTo{\coverEdge} = \vertexCoveredBy{\edgeTo{\edge}}), then
    $\edgeStun{\edge} \leq \edgeStun{\coverEdge}$.

  \item \label{property:cover_size_geq_original_size}
    For all $\dagr[\dagrIdx] \in \dagrSet$ and all
    $\vertex \in \vertices{\dagr[\dagrIdx]}$,
    if \coverVertex is the cover vertex in \coverDagr that corresponds to \vertex (\ie, \vertexCoveredBy{\vertex} = \coverVertex), then
    $\vertexSize{\coverVertex} \geq \vertexSize{\vertex}$.

\end{enumerate}

\section{Runtime algorithm}
\label{sec:runtime}

In this section, we describe the runtime algorithm that plays cover
workflows to hide the execution of original workflows. The algorithm
does not modify the actor code, but rather works as the middleware of the actor
system (detailed in \cref{sec:runtime:terms:middleware}).
Vertices in an original workflow correspond to messages exchanged between
actors when executing the original workflow. However, vertices in cover
workflows do not necessarily correspond to messages---they may also
represent dummy objects sent only for the purpose of confusing the attacker.
To clarify this, we refer to objects exchanged between
actors' middleware at runtime as \textit{envelopes} (detailed in
\cref{sec:runtime:envelopes}), and an envelope may or may not carry a message.

Given a collection \dagrSet of \nmbrDagrs workflows, \cref{sec:algo}
shows how to generate a single cover workflow \coverDagr for these
workflows that approximately minimizes the overhead that executing
\coverDagr in place of any $\dagr \in \dagrSet$ incurs.  Executing
\coverDagr provides perfect privacy in our threat model; \ie, from
the point of view of the network observer, the posterior probability
that the underlying, real workflow is any fixed $\dagr \in \dagrSet$,
conditioned on the observed network traffic, is simply the same as the
prior probability of \dagr without seeing that network traffic.
However, the overheads incurred by playing a single cover \coverDagr
to provide this strong property might be too high.

Therefore, in this section, we consider the possibility of
generating multiple covers $\coverDagrSet = \{\coverDagr[1], \ldots,
\coverDagr[\nmbrCoverDagrs]\}$, each with lower overhead than a single
cover for all \dagrSet, such that each $\dagr[\dagrIdx] \in \dagrSet$
is covered by a designated $\coverDagr[\coverDagrIdx] \in
\coverDagrSet$.  We represent the function that maps a workflow
\dagr[\dagrIdx] to its cover workflow \coverDagr[\coverDagrIdx] by
$\coverDagrFn: \nats[\nmbrDagrs] \rightarrow \nats[\nmbrCoverDagrs]$.
When a workflow \dagr[\dagrIdx] is executed, the cover workflow
\coverDagr[\coverDagrFn[\dagrIdx]] will then be observed on the
network, so that from the attacker's point of view, the posterior
probability that \dagr[\dagrIdx] is the workflow being executed is
simply $\prob{\dagr[\dagrIdx]} / \left(\sum_{\substack{\dagrIdxAlt:
    \coverDagrFn[\dagrIdxAlt] = \coverDagrFn[\dagrIdx]}}
\prob{\dagr[\dagrIdxAlt]}\right)$.

One challenge with multiple covers is how the actors' middleware determines
which cover to execute.  With a single cover \coverDagr, the execution of a
specific workflow \dagr does not change \coverDagr.
However, when there are $\nmbrCoverDagrs > 1$ cover workflows,
different workflows \dagr[\dagrIdx] may require different covers
\coverDagr[\coverDagrIdx].
The actors' middleware must be able to react to an incoming envelope
in accordance with that \coverDagr[\coverDagrIdx], despite having
incomplete knowledge about which workflow \dagr[\dagrIdx] and so which
$\coverDagr[\coverDagrIdx]$ to execute.

\subsection{Middleware}
\label{sec:runtime:terms:middleware}

The runtime algorithm is executed by a middleware layer that
intercepts the interfaces that actors use to receive, process, and
send messages. By an actor \actor's middleware, we mean
the middleware instance running on \actor.

The middleware on each actor exchanges envelopes
(detailed in \cref{sec:runtime:envelopes})
at runtime. All messages are encapsulated in envelopes.
When the middleware on an actor \actor receives an invocation, it
assigns a unique identifier to the application invocation and enqueues the
invocation to \actor's inbox. The middleware also records the
correspondence between each invocation and its identifier, so
when \actor starts processing the invocation later, the middleware
knows the invocation identifier. For a received envelope, the middleware
extracts and enqueues the encapsulated message to \actor's inbox if the
envelope carries a message. Similarly, the middleware maintains a mapping
from each message to the envelope carrying it, and this map
helps the middleware to retrieve the envelope when the actor processes
the message later.
When \actor produces a message, its middleware also intercepts the
message-send and creates an envelope for it.

As such, the middleware on \actor is able to know the
\textit{predecessors of a message} produced by \actor at runtime.  For
a vertex \vertex in an original workflow \dagr, we use
\dagrPredecessors{\vertex} to denote the predecessors \vertexAlt such
that the workflow \dagr contains an edge \edge with $\edgeFrom{\edge}
= \vertexAlt$ and $\edgeTo{\edge} = \vertex$.  Similarly, for a vertex
\coverVertex in a cover workflow \coverDagr,
\dagrPredecessors{\coverVertex} denotes the predecessors of
\coverVertex; \ie, $\coverVertexAlt \in
\dagrPredecessors{\coverVertex}$ iff \coverDagr contains an edge \edge
with $\edgeFrom{\edge} = \coverVertexAlt$ and $\edgeTo{\edge} =
\coverVertex$.  Due to our actor model described in
\cref{sec:problem}, a produced message has either no predecessor or exactly
one predecessor. When processing an invocation, the first
produced message has no predecessors.  When processing a received
message, the first produced message has one predecessor (\ie, the
received message). Any second or later produced
message in an invocation processing or a message processing has one
predecessor: the message produced immediately before it.

\subsection{Deciding vertices}
\label{sec:runtime:deciding_vert}

Central to our runtime algorithm is the idea of \textit{deciding}
vertices.  Intuitively, when an original workflow execution is
invoked, the original workflow execution unfolds until messages are
produced whose senders can determine the rest of the execution. We
refer to the vertices corresponding to these messages as deciding
vertices.

We define the predicate
\decidingPred{\vertex} for any original workflow \dagr[\dagrIdx] and
$\vertex \in \vertices{\dagr[\dagrIdx]}$ inductively as:
\begin{align*}
  \decidingPred{\vertex} & \equiv
      & \qquad \left(\forall \vertexAlt \in \dagrBefore{\vertex} \setminus \{\vertex\}
      : \neg \decidingPred{\vertexAlt}\right)~\wedge \\[2pt]
      && \mathllap{\left(\begin{array}{@{}l@{\hspace{2.25em}}r@{}}
        \forall \dagrIdxAlt \in \nats[\nmbrDagrs],
        \vertexAlt \in \vertices{\dagr[\dagrIdxAlt]}:
        & \inducedDagr{\dagr[\dagrIdx]}{\dagrBefore{\vertex}} \dagrIsom
          \inducedDagr{\dagr[\dagrIdxAlt]}{\dagrBefore{\vertexAlt}}
          \Rightarrow \\
        & \mathllap{\inducedDagr{\coverDagr[\coverDagrFn[\dagrIdx]]}
                      {\dagrAfter{\vertexCoveredBy{\vertex}}}
          \dagrIsom
          \inducedDagr{\coverDagr[\coverDagrFn[\dagrIdxAlt]]}
                      {\dagrAfter{\vertexCoveredBy{\vertexAlt}}}}
      \end{array}\right)}
\end{align*}
Then, for any cover workflow $\coverDagr \in \coverDagrSet$ and any
$\coverVertex \in \vertices{\coverDagr}$, we say that vertex
\coverVertex is deciding if for some $\dagrIdx \in \nats[\nmbrDagrs]$,
\vertexCoversFn{\coverVertex}[\dagrIdx] is deciding.

The above definition is a conjunction of two clauses.
The first states that a deciding vertex cannot be reached from
any other deciding vertex.
This follows from the fact that once a decision is made it can be
propagated downstream.
The second describes when an actor's middleware is able to decide
the rest of the cover execution.  When an actor produces a message in
executing an original workflow, its middleware is able to infer which
original workflows may be executed based on the message history it has
observed so far.  The message history is actually a subgraph of the
original workflow and thus the middleware can determine the possible
original workflows by checking which original workflows have subgraphs
isomorphic to the observed subgraph (i.e., left-hand side of the
implication). These possible original workflows
may correspond to the same or different cover workflows.  Even if there
are multiple possible covers, the middleware can still decide the rest
of the cover execution after the produced message, as long as these
cover workflows have isomorphic subgraphs rooted at the produced
message (i.e., right-hand side of the implication).
So, vertices in original or cover workflows that possibly correspond to
such produced messages are deciding vertices.

For original workflow \dagr, \afterDecVertices{\dagr} denotes the
vertices in \vertices{\dagr} that can be reached from some deciding
vertex by following zero or more edges in \edges{\dagr}, \ie,
$\afterDecVertices{\dagr} = \csetAuto{\vertex}{\vertex \in
  \vertices{\dagr} \wedge \exists \vertexAlt \in \dagrBefore{\vertex}:
  \decidingPred{\vertexAlt}}$. We also use \beforeDecVertices{\dagr}
to denote $\vertices{\dagr} \setminus \afterDecVertices{\dagr}$, \ie,
vertices in \vertices{\dagr} that cannot be reached from any deciding
vertex. These notations extend to cover workflows in a similar way.

\subsection{Properties required of cover workflows}
\label{sec:runtime:deciding_vert_properties}

In addition to relying on properties
\ref{property:cover_srcs_same_sender}--\ref{property:cover_size_geq_original_size}
holding for \textit{each} $\coverDagr[\coverDagrIdx] \in
\coverDagrSet$, our runtime algorithm also requires a few additional
properties of cover workflows, which we present in this subsection.
These additional properties are enforced by the algorithm that we use
to choose the partition of \dagrSet from which each block is used to
produce one of the cover workflows, which is described in
\cref{sec:cover_gen}.  In \cref{sec:runtime:proof_appendix}, we
prove that correctness of the runtime algorithm we present
in the remainder of this section follows from
\ref{property:cover_srcs_same_sender}--\ref{property:cover_size_geq_original_size}
and the properties enumerated below.

All source vertices of a cover workflow should have the same sender actor,
so that a single actor can initiate the cover workflow execution.
\begin{enumerate}[label=\textbf{P\arabic*}, resume]
  \item \label{inv:cover_worklfows_sources_have_same_sender}
  \(
    \begin{aligned}[t]
      \forall \coverDagr[\coverDagrIdx] \in \coverDagrSet:
      \setSize{\csetAuto{\vertexSender{\coverVertex}}{\coverVertex \in \sources{\coverDagr[\coverDagrIdx]}}} = 1
    \end{aligned}
  \)
\end{enumerate}

If the source vertex of an original workflow is a deciding vertex, the
middleware must choose which cover workflow to play as soon as the first
message is produced. The other source vertices of the chosen cover workflow
have no predecessors and thus must be played at this time, when the only
information available to the middleware is the type of the first message.
As such, original workflows whose source vertices are deciding vertices
of the same type must share the same cover workflow; otherwise, the
middleware cannot determine which cover workflow to execute at the beginning.
\begin{enumerate}[label=\textbf{P\arabic*}, resume]
  \item \label{inv:two_ori_srcs_are_deciding}
  \(
        \begin{aligned}[t]
          \forall \dagrIdx, \dagrIdxAlt \in \nats[\nmbrDagrs]:
          & \big(\decidingPred{\source{\dagr[\dagrIdx]}} \wedge
           \decidingPred{\source{\dagr[\dagrIdxAlt]}} \\
          & \qquad\qquad \wedge \vertexType{\source{\dagr[\dagrIdx]}} =
           \vertexType{\source{\dagr[\dagrIdxAlt]}} \big) \\
          \Rightarrow & ~\coverDagrFn[\dagrIdx] = \coverDagrFn[\dagrIdxAlt]
        \end{aligned}
  \)
\end{enumerate}

An original workflow's source vertex is not necessarily a deciding
vertex, since there may be multiple original workflows with source
vertices of the same type but different cover workflows. In this case,
the execution is simply performed according to the original workflow
until reaching a deciding vertex.  As such, for a vertex $\vertex \in
\vertices{\dagr[\dagrIdx]}$ that cannot be reached from any deciding
vertex, \dagr[\dagrIdx]'s subgraph induced by \dagrBefore{\vertex}
should be isomorphic to \coverDagr[\coverDagrFn[\dagrIdx]]'s subgraph
induced by \dagrBefore{\vertexCoveredBy{\vertex}}.
Conversely, since the middleware sends envelopes only for produced
messages before any deciding vertex is reached, every vertex in
\beforeDecVertices{\coverDagr[\coverDagrFn[\dagrIdx]]}
should cover a vertex of \dagr[\dagrIdx].
Deciding vertices of \coverDagr[\coverDagrFn[\dagrIdx]] are exempt from
this requirement because they are either source vertices played as dummies once
the first message is produced (\ref{inv:ori_src_dec}), or required by
\ref{inv:ori_src_not_dec} to cover deciding vertices of \dagr[\dagrIdx].
To ensure the above requirements always hold,
the following property is enforced on cover workflows:

\begin{enumerate}[label=\textbf{P\arabic*}, resume]
\item \label{inv:ori_eq_cover_before_dec_vert}
\(
        \begin{aligned}[t]
          &\forall \dagrIdx \in \nats[\nmbrDagrs]: \\
          &\quad \big(\forall \vertex \in \vertices{\dagr[\dagrIdx]}:
            \left(\vertex \in \beforeDecVertices{\dagr[\dagrIdx]} \vee \decidingPred{\vertex}\right) \\
          &\qquad \Rightarrow \inducedDagr{\dagr[\dagrIdx]}{\dagrBefore{\vertex}} \dagrIsom
            \inducedDagr{\coverDagr[\coverDagrFn[\dagrIdx]]}{\dagrBefore{\vertexCoveredBy{\vertex}}}\big) \\
          &\quad \wedge \big(\forall \coverVertex \in
            \beforeDecVertices{\coverDagr[\coverDagrFn[\dagrIdx]]}:
            \vertexCoversFn{\coverVertex}[\dagrIdx] \neq \bot\big)
        \end{aligned}
\)
\end{enumerate}

For any original workflow \dagr[\dagrIdx], if its source vertex (\ie,
\source{\dagr[\dagrIdx]}) is a deciding vertex, then all source vertices
of its cover workflow (\ie, \sources{\coverDagr[\coverDagrFn[\dagrIdx]]})
should also be deciding vertices. Otherwise, it is impossible for the
middleware to send envelopes corresponding to vertices in
$\sources{\coverDagr[\coverDagrFn[\dagrIdx]]} \setminus \{\vertexCoveredBy
{\source{\dagr[\dagrIdx]}}\}$. As such, the following property
should be enforced by the cover
generation algorithm:

\begin{enumerate}[label=\textbf{P\arabic*}, resume]
\item \label{inv:ori_src_dec}
\(
        \begin{aligned}[t]
          \forall \dagrIdx \in \nats[\nmbrDagrs]:
          & ~\decidingPred{\source{\dagr[\dagrIdx]}} \\
          & ~\Rightarrow \forall \coverVertex \in
          \sources{\coverDagr[\coverDagrFn[\dagrIdx]]}:
          \decidingPred{\coverVertex}
        \end{aligned}
\)
\end{enumerate}

When an original workflow \dagr[\dagrIdx]'s source vertex is not a deciding
vertex, every deciding vertex in its cover workflow should correspond
to a deciding vertex in \dagr[\dagrIdx]. The following property
ensures that, when decisions cannot
be made at the beginning, the middleware can still execute the same cover
workflow for different original workflows.

\begin{enumerate}[label=\textbf{P\arabic*}, resume]
\item \label{inv:ori_src_not_dec}
\(
        \begin{aligned}[t]
          &\forall \dagrIdx \in \nats[\nmbrDagrs]:
          \neg \decidingPred{\source{\dagr[\dagrIdx]}}
          \Rightarrow \\
          &\qquad \forall \coverVertex \in
          \vertices{\coverDagr[\coverDagrFn[\dagrIdx]]}:
          \decidingPred{\coverVertex} \Rightarrow \\
          &\qquad \qquad \left(\vertexCoversFn{\coverVertex}[\dagrIdx] \neq \bot
          \wedge \decidingPred{\vertexCoversFn{\coverVertex}[\dagrIdx]}\right)
        \end{aligned}
\)
\end{enumerate}

As described in \cref{sec:runtime:deciding_vert}, multiple cover workflows may
remain possible after a deciding vertex, as long as their subgraphs rooted at
it are isomorphic.  However, this does not restrict predecessors outside
these subgraphs. One cover workflow may add such a predecessor (\ie, one that
does not exist in the original workflow) to a vertex after the deciding
vertex, while another does not.
Consider two original workflows \dagr[\dagrIdx] and \dagr[\dagrIdxAlt] whose
cover workflows are different, and two vertices
$\vertex \in \vertices{\dagr[\dagrIdx]}$ and
$\vertexAlt \in \vertices{\dagr[\dagrIdxAlt]}$ such that
$\inducedDagr{\dagr[\dagrIdx]}{\dagrBefore{\vertex}} \dagrIsom
\inducedDagr{\dagr[\dagrIdxAlt]}{\dagrBefore{\vertexAlt}}$.
As such, when a message that may correspond to either \vertex or
\vertexAlt is produced, the middleware may be unable to determine which cover
workflow is being executed.  Assume that \coverDagr[\coverDagrFn[\dagrIdx]]
adds a predecessor to \vertexCoveredBy{\vertex}, but
\coverDagr[\coverDagrFn[\dagrIdxAlt]] does not add it to
\vertexCoveredBy{\vertexAlt}.
In this case, the middleware cannot determine whether to wait for the envelope
of the added predecessor before sending the envelope of the message.
If the middleware sends the envelope immediately,
the envelope may precede that of the added predecessor, which
violates \coverDagr[\coverDagrFn[\dagrIdx]].  If the middleware instead waits
for the envelope of the added predecessor, it will wait forever when
\coverDagr[\coverDagrFn[\dagrIdxAlt]] is being played, and the message will
never be sent.
Therefore, as long as a message may belong to original workflows with
different cover workflows, these cover workflows must not add predecessors
to the vertices covering the message, eliminating the above ambiguity:

\begin{enumerate}[label=\textbf{P\arabic*}, resume]
\item \label{eqn:covers_no_strict_subset}
  \(
  \begin{aligned}[t]
  &\forall \dagrIdx, \dagrIdxAlt \in \nats[\nmbrDagrs],
  \vertex \in \vertices{\dagr[\dagrIdx]},
  \vertexAlt \in \vertices{\dagr[\dagrIdxAlt]}: \\
  &\quad \coverDagrFn[\dagrIdx] \neq \coverDagrFn[\dagrIdxAlt] \wedge
  \inducedDagr{\dagr[\dagrIdx]}{\dagrBefore{\vertex}} \dagrIsom
  \inducedDagr{\dagr[\dagrIdxAlt]}{\dagrBefore{\vertexAlt}} \\
  &\quad \Rightarrow
  \inducedDagr{\coverDagr[\coverDagrFn[\dagrIdx]]}{\dagrBefore{\vertexCoveredBy{\vertex}}}
  \dagrIsom \inducedDagr{\dagr[\dagrIdx]}{\dagrBefore{\vertex}}
  \end{aligned}
  \)
\end{enumerate}

When computing the padding size and send time for an envelope, the middleware
may find that the envelope indicates multiple possible cover workflows.
Each such possibility corresponds to different vertices and predecessor edges,
and thus different vertex sizes and edge delays.
The following two properties ensure that all such
runtime-indistinguishable vertices and edges have identical sizes
and delays, respectively.
As such, the padding and send-time computation is independent of which
possible cover workflow the middleware uses.
\begin{enumerate}[label=\textbf{P\arabic*}, resume]
  \item \label{inv:identical_vertex_sizes}
  \(
    \begin{aligned}[t]
      &\forall \coverDagrIdx \in \nats[\nmbrCoverDagrs], \coverDagrIdxAlt \in \nats[\nmbrCoverDagrs] \setminus \{\coverDagrIdx\}:
      \forall \coverVertex \in \vertices{\coverDagr[\coverDagrIdx]},
      \coverVertexAlt \in \vertices{\coverDagr[\coverDagrIdxAlt]}:
      \\
      &\inducedDagr{\coverDagr[\coverDagrIdx]}{\dagrBefore{\coverVertex}} \dagrIsom
      \inducedDagr{\coverDagr[\coverDagrIdxAlt]}{\dagrBefore{\coverVertexAlt}}
      \!\Rightarrow\! \vertexSize{\coverVertex} = \vertexSize{\coverVertexAlt}
    \end{aligned}
  \)
\end{enumerate}

\begin{enumerate}[label=\textbf{P\arabic*}, resume]
\item \label{inv:identical_edge_delays}
\(
        \begin{aligned}[t]
          &\forall \coverDagrIdx \in \nats[\nmbrCoverDagrs], \coverDagrIdxAlt \in \nats[\nmbrCoverDagrs] \setminus \{\coverDagrIdx\}:
          \forall \coverEdge \in \edges{\coverDagr[\coverDagrIdx]},
          \coverEdgeAlt \in \edges{\coverDagr[\coverDagrIdxAlt]}:
          \\
          &\!\left(\begin{array}{@{\hspace{-2pt}}r@{\hspace{-1pt}}}
          \inducedDagr{\coverDagr[\coverDagrIdx]}{\dagrBefore{\edgeFrom{\coverEdge}}} \dagrIsom
          \inducedDagr{\coverDagr[\coverDagrIdxAlt]}{\dagrBefore{\edgeFrom{\coverEdgeAlt}}} \\
          \wedge~~\inducedDagr{\coverDagr[\coverDagrIdx]}{\dagrBefore{\edgeTo{\coverEdge}}} \dagrIsom
          \inducedDagr{\coverDagr[\coverDagrIdxAlt]}{\dagrBefore{\edgeTo{\coverEdgeAlt}}}
          \end{array}\right)
          \!\Rightarrow\! \edgeStun{\coverEdge} = \edgeStun{\coverEdgeAlt}
        \end{aligned}
\)
\end{enumerate}

The correctness of the runtime algorithm described below follows from
properties \ref{inv:cover_worklfows_sources_have_same_sender}--%
\ref{inv:identical_edge_delays}, together with properties
\ref{property:cover_srcs_same_sender}--%
\ref{property:cover_size_geq_original_size}, as we prove in
\cref{sec:runtime:proof_appendix}.

\subsection{Envelopes}
\label{sec:runtime:envelopes}

We refer to the objects transmitted between actors' middleware at
runtime as \textit{envelopes}.  That is, each envelope corresponds to
a vertex in the cover workflow \coverDagr being executed.  An envelope
\envelope is a data structure with the following fields.
\begin{itemize}[leftmargin=*]
\item \envInvID{\envelope} is a unique identifier for the application
  invocation that the envelope belongs to.
\item \envSrc{\envelope} is the actor whose middleware sent \envelope.
\item \envDest{\envelope} is the actor whose middleware will receive \envelope.
\item \envAppData{\envelope} is the message carried in the envelope. If
  $\envAppData{\envelope} \neq \bot$, \envSrc{\envelope} and
    \envDest{\envelope} correspond to the message sender and receiver.
    Otherwise, if $\bot$, the envelope is purely for cover.
\item \envPadding{\envelope} is the padding bytes. If \envelope
  corresponds to a vertex \coverVertex, then the combined size of
  \envAppData{\envelope} and \envPadding{\envelope} must be equal to
  \vertexSize{\coverVertex}. We assume all other fields have fixed sizes
  across all envelopes and
  therefore do not contribute to size-based side-channel leakage. In the
  evaluation (\cref{sec:eval:privacy_metric}), we will show how this is
  implemented.
\item \envDagrFn{\envelope} is a partial function on
  \nats[\nmbrDagrs].  If \envDagrFn{\envelope}[\dagrIdx] is defined,
  then its value is a vertex $\vertex \in \vertices{\dagr[\dagrIdx]}$
  that \envelope represents.  Only envelopes carrying messages (\ie,
  $\envAppData{\envelope} \neq \bot$) will have this field defined.
\item \envCoverDagrFn{\envelope} is a partial function on
  \nats[\nmbrCoverDagrs].  If
  \envCoverDagrFn{\envelope}[\coverDagrIdx] is defined, then its value
  is a vertex $\coverVertex \in
  \afterDecVertices{\coverDagr[\coverDagrIdx]}$ that \envelope
  represents.
\end{itemize}

\subsection{Execution}
\label{sec:runtime:execution}

As mentioned in \cref{sec:runtime:terms:middleware}, the middleware on each
actor intercepts interfaces that an actor uses to receive, process and
send messages.
The middleware tracks the following information on a per-invocation basis:
\begin{itemize}[leftmargin=*]
  \item \envelopeSetSent and \envelopeSetRecv are the sets of sent and
    received envelopes (respectively).
  \item \pendingPool is the set of envelopes that have been created
    but are not yet \textit{enabled}.  An envelope is enabled once the
    envelopes corresponding to all of its predecessors have been
    received or sent (see \cref{algo:try-enable-pending}).
  \item \readyPool is the set of envelopes that have been enabled but
    have a future \sendTimeOfEnvelope{\envelope}.
  \item \sendTimeOfEnvelope{\envelope} is the time the envelope should
    be sent.
  \item \recvTimeOfEnvelope{\envelope} is the time the envelope was
    received.
  \item \handlerFinished{\envelope} returns \boolTrue if the message handler
  has finished for \envAppData{\envelope}. $\handlerFinished{\bot} = \boolTrue$.
  For an invocation received by the actor, \handlerFinished{\cdot} is defined in
  the same way.

\end{itemize}

We additionally define several helper functions:
\begin{itemize}[leftmargin=*]
  \item \createdCoverVertex{\coverDagrIdx}{\coverVertex} returns \boolTrue
    if the envelope \envelope representing the vertex
  \coverVertex in \coverDagr[\coverDagrIdx] has been created. That is,
  $\createdCoverVertex{\coverDagrIdx}{\coverVertex} \equiv \exists \envelope
  \in \envelopeSetSent \cup \pendingPool \cup \readyPool:
  \envCoverDagrFn{\envelope}[\coverDagrIdx] = \coverVertex \vee \exists
  \dagrIdx \in \domain{\envDagrFn{\envelope}}:
  \vertexCoveredBy{\envDagrFn{\envelope}[\dagrIdx]} = \coverVertex$.

  \item \triggerEnvelope{\envelope} returns the $\envelopeAlt
    \in \envelopeSetRecv$ such that actor processing
    \envAppData{\envelopeAlt} led to producing
    \envAppData{\envelope}. If \envAppData{\envelope} was instead produced
    when the actor processed an invocation, then \triggerEnvelope{\envelope}
    returns this invocation. If
    $\envAppData{\envelope} = \bot$, then returns $\bot$.

  \item \allCovers returns the subset of \nats[\nmbrCoverDagrs] that, if
     nonempty, indicates which cover workflows are possibly being played.
     That is,
     $\allCovers \equiv \bigcap_{\substack{\envelope
     \in \envelopeSetRecv \cup \envelopeSetSent: \\ \domain{\envCoverDagrFn{\envelope}} \neq \emptyset}} \domain{\envCoverDagrFn{\envelope}}$.

  \item \seenPredecessors{\coverVertex} returns a set of envelopes
    \envelopeSet, seen in either \envelopeSetRecv or \envelopeSetSent, that
    represent the full set of predecessors for a given vertex
    $\coverVertex \in \vertices{\coverDagr[\coverDagrIdx]} \setminus
    \sources{\coverDagr[\coverDagrIdx]}$.
    Otherwise, returns $\bot$ if no such set exists. The
    conditions on \envelopeSet are as follows:
\begin{align}
  & \envelopeSet \subseteq \envelopeSetRecv \cup \envelopeSetSent ~\wedge~
  \setSize{\envelopeSet} = \setSize{\dagrPredecessors{\coverVertex}} ~\wedge
  \nonumber \\
  & \forall \coverVertexAlt \in \dagrPredecessors{\coverVertex}~
    \exists \envelope \in \envelopeSet:
    \left(\begin{array}{@{}l@{}}
      \envCoverDagrFn{\envelope}[\coverDagrIdx] = \coverVertexAlt~\vee \\
    \exists \dagrIdx \in \domain{\envDagrFn{\envelope}}: \\
      \qquad \vertexCoveredBy{\envDagrFn{\envelope}[\dagrIdx]} = \coverVertexAlt
      \end{array}\right) \nonumber
\end{align}
Similarly, \seenPredecessors{\vertex} returns a set of envelopes that
represent the predecessors of a given vertex
$\vertex \in \vertices{\dagr[\dagrIdx]} \setminus \{\source{\dagr[\dagrIdx]}\}$.
In this case, the conditions on \envelopeSet are:
$\envelopeSet \subseteq \envelopeSetRecv \cup \envelopeSetSent \wedge \setSize{\envelopeSet} = \setSize{\dagrPredecessors{\vertex}} \wedge
\forall \vertexAlt \in \dagrPredecessors{\vertex}: \exists \envelope \in \envelopeSet: \envDagrFn{\envelope}[\dagrIdx] = \vertexAlt$. If
no such set exists, $\bot$ is returned.

\end{itemize}

The middleware for an actor is event-driven, handling messages
produced by the actor (\onProduceAlgo), handling envelopes received
from other middleware (\onReceiveAlgo), and handling timers for
sending envelopes (\onTimerAlgo).
These handlers invoke a helper that advances workflow execution
(\advanceLocalStateAlgo).
These algorithms are described below.

\begin{algorithm}
  \caption{\onProduceAlgo for actor \actor}
  \label{algo:onProduce}
  \KwIn{A message \msg for destination actor \actorAlt. A set
    \envelopeSet of envelopes of predecessor messages such that
    $\forall \envelope \in \envelopeSet: \envInvID{\envelope} =
    \invIDVal \wedge \envAppData{\envelope} \neq \bot$.}

  $\envelope \gets \newEnvelope{\begin{array}{@{}l@{}}
      \envInvID \gets (\envelopeSet = \emptyset ~?~ \getRand ~:~ \invIDVal), \\
      \envSrc \gets \actor, \envDest \gets \actorAlt,
      \envAppData \gets \msg
      \end{array}}$ \label{algo:onProduce:create-env} \\[4pt]

  $\envDagrPred \gets \anonFn{(\dagrIdx, \vertex)}{\left(\begin{array}{@{}l@{}}
      \vertex \in \vertices{\dagr[\dagrIdx]}~\wedge\\
      \vertexSender{\vertex} = \envSrc{\envelope}~\wedge \\
      \vertexReceiver{\vertex} = \envDest{\envelope}~\wedge \\
      \forall \envelopeAlt \in \envelopeSet :
      \dagrIdx \in \domain{\envDagrFn{\envelopeAlt}}~\wedge \\
      \dagrPredecessors{\vertex} = \{\envDagrFn{\envelopeAlt}[\dagrIdx]\}_{\envelopeAlt \in \envelopeSet}
    \end{array}\right)}$ \label{algo:onProduce:envDagrPred}\\[4pt]

  $\envDagrFn{\envelope} \gets
  \{(\dagrIdx, \vertex) \mid \envDagrPred[\dagrIdx][\vertex]\}$
  \label{algo:onProduce:envDagrFn} \label{algo:set-oflow} \\[4pt]

  $\envCoverDagrPred \gets \anonFn{\dagrIdx}{\left(\begin{array}{@{}l@{}}
        \dagrIdx \in \domain{\envDagrFn{\envelope}}~\wedge \\
        \forall \dagrIdxAlt \in \domain{\envDagrFn{\envelope}}:\\
        \qquad \inducedDagr{\coverDagr[\coverDagrFn[\dagrIdx]]}{\dagrAfter{\vertexCoveredBy{\envDagrFn{\envelope}[\dagrIdx]}}} \dagrIsom \\
        \qquad \inducedDagr{\coverDagr[\coverDagrFn[\dagrIdxAlt]]}{\dagrAfter{\vertexCoveredBy{\envDagrFn{\envelope}[\dagrIdxAlt]}}}
    \end{array}\right)}$
  \label{algo:onProduce:envCoverDagrPred} \\[4pt]

  $\envCoverDagrFn{\envelope} \gets
  \{(\coverDagrFn[\dagrIdx], \vertexCoveredBy{\envDagrFn{\envelope}[\dagrIdx]}) \mid \envCoverDagrPred[\dagrIdx]\}$
  \label{algo:onProduce:envCoverDagrFn} \label{algo:set-cflow-1} \label{algo:set-cflow-2}\\

  \lIf{$\envelopeSet = \emptyset$}{ \label{algo:onProduce:add-src-to-ready}
    $\readyPool \gets \readyPool \cup \{\envelope\}$;
    \setSendTimeAndPaddingAlgo(\envelope)
  }
  \lElse{ \label{algo:onProduce:add-non-src-to-pending}
    $\pendingPool \gets \pendingPool \cup \{\envelope\}$
  }

  \If{$\envelopeSet = \emptyset \wedge
    \domain{\envCoverDagrFn{\envelope}} \neq \emptyset$}{
    Let $\coverDagrIdx$ be such that
    $\domain{\envCoverDagrFn{\envelope}} = \{\coverDagrIdx\}$
    \label{algo:onProduce:singleton} \\
    \For{$\coverVertex \in \sources{\coverDagr[\coverDagrIdx]} \setminus
    \{\envCoverDagrFn{\envelope}[\coverDagrIdx]\}$}{ \label{algo:onProduce:for-others-srcs}
      $\envelopeAlt \gets \newEnvelope{\begin{array}{@{}l@{}}
          \envInvID \gets \envInvID{\envelope},
          \envSrc \gets \envSrc{\envelope}, \\
          \envDest \gets \vertexReceiver{\coverVertex}, \\
          \envAppData \gets \bot, \envDagrFn \gets \emptyset, \\
          \envCoverDagrFn \gets \{(\coverDagrIdx, \coverVertex)\}
      \end{array}}$
      \label{algo:onProduce:others-srcs} \\
      $\readyPool \gets \readyPool \cup \{\envelopeAlt\}$ \label{algo:onProduce:add-others-srcs-to-ready} \\
      \setSendTimeAndPaddingAlgo(\envelopeAlt) \label{algo:onProduce:set-send-time-for-others-srcs}
    }
  }

  \advanceLocalStateAlgo() \label{algo:onProduce:advance}
\end{algorithm}

\subsubsection*{\onProduceAlgo}

This algorithm (\cref{algo:onProduce}) runs when actor \actor produces a new message \msg
destined for actor \actorAlt.
The actor executes in the context of handling a given message \msgAlt,
for which the middleware maintains the mapping to a set of predecessor
envelopes \envelopeSet.
\onProduceAlgo allocates a new envelope \envelope, setting
\envInvID{\envelope} to match prior envelopes if they exist
(otherwise, generating a random identifier for this invocation), and
setting \envSrc{\envelope}, \envDest{\envelope}, and
\envAppData{\envelope} to \actor, \actorAlt, and \msg, respectively
(\ref{algo:onProduce:create-env}).  To set \envDagrFn{\envelope},
\onProduceAlgo needs to determine all of the original workflows
\dagr[\dagrIdx] that are possibly being executed (\ie, $\forall
\envelopeAlt \in \envelopeSet : \dagrIdx \in
\domain{\envDagrFn{\envelopeAlt}}$) and that contain a vertex \vertex
that corresponds to this envelope (\ie, $\vertexSender{\vertex} =
\envSrc{\envelope}$, $\vertexReceiver{\vertex} = \envDest{\envelope}$,
and $\dagrPredecessors{\vertex} =
\{\envDagrFn{\envelopeAlt}[\dagrIdx]\}_{\envelopeAlt \in
  \envelopeSet}$).  These original workflows \dagr[\dagrIdx] are those
containing a vertex \vertex that satisfies
\envDagrPred[\dagrIdx][\vertex], defined (using $\lambda$-calculus
notation) in line~\ref{algo:onProduce:envDagrPred} and used in
line~\ref{algo:onProduce:envDagrFn}.
If \envelopeSet is empty (this is the first message sent when processing
an invocation), this is based only on the source
vertex \source{\dagr[\dagrIdx]} (i.e., \dagrPredecessors{\vertex} is
empty) that match the source and destination.
However, as execution proceeds, the number of defined entries in
\envDagrFn{\envelope} monotonically decreases based on which workflows
were previously possible according to \envelopeSet and which remain
possible given the newly produced message.
To set \envCoverDagrFn{\envelope}, \onProduceAlgo needs to determine
whether it reached a vertex in \afterDecVertices{\dagr[\dagrIdx]} in
original workflow \dagr[\dagrIdx]. This is captured by
\envCoverDagrPred (\ref{algo:onProduce:envCoverDagrPred}).
If so, then \envCoverDagrFn{\envelope} should contain a mapping for
each $\dagrIdx \in \domain{\envDagrFn{\envelope}}$ between
\coverDagrFn[\dagrIdx] and the corresponding vertex
$\vertexCoveredBy{\envDagrFn{\envelope}[\dagrIdx]} \in
\vertices{\coverDagr[\coverDagrFn[\dagrIdx]]}$
(\ref{algo:onProduce:envCoverDagrFn}).
At this point, we put the constructed envelope \envelope into the \readyPool
and install a timer for it if it represents a source vertex without any
predecessors, or just put it into the \pendingPool otherwise
(\ref{algo:onProduce:add-src-to-ready}--%
\ref{algo:onProduce:add-non-src-to-pending}).

Initially, given an empty \envelopeSet, we also need to consider the case in
which the cover contains additional source vertices beyond the one that
corresponds to the new envelope \envelope.
Note that there is at most one \coverDagrIdx in \domain{\envCoverDagrFn{\envelope}} in this case (\ref{algo:onProduce:singleton}) due to
\propertyEqnRef{inv:two_ori_srcs_are_deciding}
and \propertyEqnRef{inv:ori_src_dec}.
For any such vertex \coverVertex in \sources{\coverDagr[\coverDagrIdx]},
we need to generate additional envelopes
\envelopeAlt at this time that do not carry any message (i.e.,
$\envAppData{\envelopeAlt} = \bot$) but specify the same cover in
\envCoverDagrFn{\envelopeAlt}, put them into the \readyPool, and install
timers for them (\ref{algo:onProduce:for-others-srcs}--%
\ref{algo:onProduce:set-send-time-for-others-srcs}).
Finally, \onProduceAlgo calls \advanceLocalStateAlgo to handle the possibly
updated \pendingPool.

\subsubsection*{\onReceiveAlgo}

This algorithm (\cref{algo:onReceive}) runs when actor \actor's middleware receives a new envelope.
First, \onReceiveAlgo updates state, recording the receive time of the
envelope and adding it to \envelopeSetRecv.
If the envelope carries a message, the \onReceiveAlgo invokes the actor's
handler and marks the envelope as finished once it returns.
Finally, \onReceiveAlgo calls \advanceLocalStateAlgo to handle the updated \envelopeSetRecv.

\begin{algorithm}
  \caption{\onReceiveAlgo for actor \actor}
  \label{algo:onReceive}
  \KwIn{An envelope \envelope received by \actor's middleware}

  $\recvTimeOfEnvelope{\envelope} \gets \currentTimestamp$ \\
  $\envelopeSetRecv \gets \envelopeSetRecv \cup \{\envelope\}$ \\
  \If{$\envAppData{\envelope} \neq \bot$}{
    Invoke \actor with \envAppData{\envelope} \\
    After the message handler returns,
    $\handlerFinished{\envelope} \gets \boolTrue$ \\
  }
  \advanceLocalStateAlgo()
\end{algorithm}

\subsubsection*{\onTimerAlgo}

This algorithm (\cref{algo:onTimer}) runs when an actor \actor has an envelope \envelope in its
\readyPool that can be sent (i.e., $\sendTimeOfEnvelope{\envelope} \leq
\currentTimestamp$).
\onTimerAlgo sends the envelope to the destination actor's middleware and
then moves the envelope from the \readyPool to \envelopeSetSent.
Finally, \onTimerAlgo calls \advanceLocalStateAlgo to handle the updated
\envelopeSetSent.

\begin{algorithm}
  \caption{\onTimerAlgo for actor \actor}
  \label{algo:onTimer}
  \KwIn{An envelope \envelope whose send timer has fired}

  Send \envelope to \envDest{\envelope} \\
  $\readyPool \gets \readyPool \setminus \{\envelope\},~\envelopeSetSent \gets \envelopeSetSent \cup \{\envelope\}$ \\
  \advanceLocalStateAlgo()
\end{algorithm}

\subsubsection*{\advanceLocalStateAlgo}

At the end of each event handler (i.e., \onProduceAlgo, \onReceiveAlgo, and
\onTimerAlgo), and when the invoked actor finishes processing the invocation,
we need to iteratively attempt to advance the state of the
workflow execution in two ways (as shown in
\cref{algo:advance-local-state}).
First, in \tryEnablePendingEnvelopesAlgo, we need to determine whether we
can enable any envelopes in the \pendingPool to be sent by moving them to
the \readyPool.
Second, in \tryCreateDummyEnvelopesAlgo, we need to determine if we should
create any envelopes that are purely for cover (i.e., do not correspond to
application messages handled by \onProduceAlgo).
Both of these steps condition their actions based on the set of predecessor
envelopes that the middleware has either received or sent.
This process stops once both steps result in no further updates.

\begin{algorithm}
  \small
  \caption{\advanceLocalStateAlgo for actor \actor}
  \label{algo:advance-local-state}
  \Repeat{no envelope was enabled or created}{
    \tryEnablePendingEnvelopesAlgo() \\
    \tryCreateDummyEnvelopesAlgo()
  }
\end{algorithm}

\subsubsection*{\tryEnablePendingEnvelopesAlgo}
\label{sec:runtime:enabling:has_msg}

As shown in \cref{algo:try-enable-pending},
an envelope \envelope
in the \pendingPool may be enabled to be sent once all
of the predecessor envelopes for a given \dagrIdx in
\domain{\envDagrFn{\envelope}} or cover \coverDagrIdx in
\domain{\envCoverDagrFn{\envelope}} have been received or sent
(\ref{algo:try-enable-pending:for-pending}--%
\ref{algo:try-enable-pending:condition}).
In the case that $\domain{\envCoverDagrFn{\envelope}} = \emptyset$, the
middleware still waits for the predecessor envelopes as it needs to
compute the exact send time of \envelope using the timestamps of the
predecessor envelopes.

\begin{algorithm}
  \caption{\tryEnablePendingEnvelopesAlgo for actor \actor
    }
  \label{algo:try-enable-pending}
  \For{$\envelope \in \pendingPool$}{ \label{algo:try-enable-pending:for-pending}
    \If{\parbox[t]{0.8\linewidth}{$ \label{algo:try-enable-pending:condition}
\begin{aligned}[t]
&\bigl(\domain{\envCoverDagrFn{\envelope}} = \emptyset~\wedge \\
&~\exists \dagrIdx \in \domain{\envDagrFn{\envelope}}:
  \seenPredecessors{\envDagrFn{\envelope}[\dagrIdx]} \neq \bot \bigr)~\vee \\
&\bigl(\domain{\envCoverDagrFn{\envelope}} \neq \emptyset~\wedge\\
&~\exists \coverDagrIdx \in \domain{\envCoverDagrFn{\envelope}}:
  \seenPredecessors{\envCoverDagrFn{\envelope}[\coverDagrIdx]} \neq \bot \bigr)
\end{aligned}$}}
    {
        \For{$\coverDagrIdx \in \domain{\envCoverDagrFn{\envelope}}$}{ \label{algo:try-enable-pending:refine-loop}
          \If{$\seenPredecessors{\envCoverDagrFn{\envelope}[\coverDagrIdx]}
          = \bot$}{ \label{algo:try-enable-pending:refine-check}
            $\envCoverDagrFn{\envelope}[\coverDagrIdx] \gets \bot$ \label{algo:try-enable-pending:refine-remove}
          }
        }
      $\pendingPool \gets \pendingPool \setminus \{\envelope\}$ \label{algo:try-enable-pending:remove-from-pending} \\
      $\readyPool \gets \readyPool \cup \{\envelope\}$ \label{algo:try-enable-pending:add-to-ready} \\
      \setSendTimeAndPaddingAlgo(\envelope) \label{algo:try-enable-pending:set-send-time}
    }
  }
\end{algorithm}

Now consider the case where
$\domain{\envCoverDagrFn{\envelope}} \neq \emptyset$.
The existence of a set of predecessor envelopes (\ie,
$\seenPredecessors{\envCoverDagrFn{\envelope}[\coverDagrIdx]} \neq \bot$
in line~\ref{algo:try-enable-pending:condition})
indicates that all envelopes
corresponding to the predecessors of some vertex
\envCoverDagrFn{\envelope}[\coverDagrIdx] that \envelope may
represent have appeared, and thus the middleware can enable \envelope.
To ensure that this is the correct requirement for enabling \envelope,
it must never be the case that there exists a vertex in a different cover
workflow \coverDagrIdxAlt that \envelope may represent such that
$\seenPredecessors{\envCoverDagrFn{\envelope}[\coverDagrIdx]} \subset
\seenPredecessors{\envCoverDagrFn{\envelope}[\coverDagrIdxAlt]}$.
If this were to happen, the middleware cannot be sure whether to wait for
additional envelopes or enable \envelope immediately.
Satisfying \cref{eqn:covers_no_strict_subset} eliminates this ambiguous
case, and this is proved in \cref{prop:cover_not_ambiguous}.

When \envelope is put in \pendingPool, the middleware
may not have been able to set \envCoverDagrFn{\envelope} precisely since
all predecessor envelopes may not have been seen at that point.
As a result, \tryEnablePendingEnvelopesAlgo updates
\envCoverDagrFn{\envelope} to remove redundant cover workflow indices
(\ref{algo:try-enable-pending:refine-loop}--%
\ref{algo:try-enable-pending:refine-remove}).
Finally, \tryEnablePendingEnvelopesAlgo moves the envelope from the pending
pool to the ready pool and sets its send time and padding.
(\ref{algo:try-enable-pending:remove-from-pending}--%
\ref{algo:try-enable-pending:set-send-time}).

\subsubsection*{\tryCreateDummyEnvelopesAlgo}
\label{sec:runtime:enabling:no_message}

As execution progresses, \allCovers indicates the set of possible cover
workflows; however, even if there are multiple cover workflows, all of them
necessarily require sending envelopes to exactly the same destinations (as
per \cref{sec:runtime:deciding_vert}).
The middleware needs to identify vertices in workflows indicated by \allCovers
that it can create envelopes for as a result of having seen envelopes
for all of the predecessors.
We present this in \cref{algo:try-create-dummy-envelopes}.

\begin{algorithm}
  \caption{\tryCreateDummyEnvelopesAlgo for actor \actor}
  \label{algo:try-create-dummy-envelopes}
  \For{$\coverDagrIdx \in \allCovers$}{ \label{algo:dummy:forCover}
    \For{$\coverVertex \in \csetAuto{\coverVertexAlt}{\begin{array}[m]{@{}l@{}}
      \coverVertexAlt \in \afterDecVertices{\coverDagr[\coverDagrIdx]}~\wedge~
      \neg \decidingPred{\coverVertexAlt} \\
      \wedge~ \vertexSender{\coverVertexAlt} = \actor
    \end{array}}$}{ \label{algo:dummy:forVertex}
      $\envelopeSet \gets \seenPredecessors{\coverVertex}$ \label{algo:dummy:seenPreds} \\
      \If{$\neg \createdCoverVertex{\coverDagrIdx}{\coverVertex} \wedge
        \envelopeSet \neq \bot$}{ \label{algo:dummy:outerIf}

        $\appDataEnvelopeSet \gets
        \csetAuto{\envelopeAlt}{\envelopeAlt \in \envelopeSet
        \wedge \envAppData{\envelopeAlt} \neq \bot}$
        \label{algo:dummy:setMsg} \\
        $\envelopeSetRecvAlt \gets
        \csetAuto{\envelopeAlt}{\envelopeAlt \in \appDataEnvelopeSet
        \cap \envelopeSetRecv}$ \label{algo:dummy:setRecv} \\
        $\envelopeSetRecvAlt \gets \envelopeSetRecvAlt \cup
        \csetAuto{\triggerEnvelope{\envelopeAlt}}{\envelopeAlt \in
        \appDataEnvelopeSet \cap \envelopeSetSent}$
        \label{algo:dummy:setTrig} \\

        \If{$\forall \envelopeAlt \in \envelopeSetRecvAlt:
        \handlerFinished{\envelopeAlt}$}{ \label{algo:dummy:innerIf}

          $\envelopeAlt \getsr \envelopeSet$ \label{algo:dummy:pick-pred-envelope} \\
          $\envelope \gets \newEnvelope{\begin{array}{@{}l@{}}
          \envInvID \gets \envInvID{\envelopeAlt},
          \envSrc \gets \actor, \\
          \envDest \gets \vertexReceiver{\coverVertex}, \\
          \envAppData \gets \bot, \envDagrFn \gets \emptyset, \\
          \envCoverDagrFn \gets \{(\coverDagrIdx, \coverVertex)\}
          \end{array}}$ \label{algo:dummy:create-envelope} \\

          $\cflowEnvelopeSet \gets \csetAuto{\envelopeAlt}{\envelopeAlt \in \envelopeSet \wedge \domain{\envCoverDagrFn{\envelopeAlt}} \neq \emptyset}$ \label{algo:dummy:cflow-envelopes} \\
          \For{$\coverDagrIdxAlt \in \bigcap\limits_{\envelopeAlt
          \in \cflowEnvelopeSet} \domain{\envCoverDagrFn{\envelopeAlt}} \setminus \{\coverDagrIdx\}$}{ \label{algo:dummy:update-cflow-loop}
            $\vertexSet \gets \csetAuto{\coverVertexAlt}{\coverVertexAlt \in \vertices{\coverDagr[\coverDagrIdxAlt]} \wedge \vertexType{\coverVertexAlt} = \vertexType{\coverVertex}}$ \label{algo:dummy:same-type-vertices} \\
            \If{$\exists \coverVertexAlt \in \vertexSet:
                \seenPredecessors{\coverVertexAlt} = \envelopeSet$
            }{ \label{algo:dummy:update-cflow-vertex-if-condition}
              $\envCoverDagrFn{\envelope}[\coverDagrIdxAlt] \gets \coverVertexAlt$ \label{algo:dummy:update-cflow-vertex}
            }
          }

          $\readyPool \gets \readyPool \cup \{\envelope\}$ \label{algo:dummy:add-to-ready} \\
          \setSendTimeAndPaddingAlgo(\envelope) \label{algo:dummy:set-send-time}
        }
      }
    }
  }
\end{algorithm}

\tryCreateDummyEnvelopesAlgo iterates over all vertices \coverVertex in the
possible cover workflows \allCovers such that the sender is actor \actor
and \coverVertex is reachable from a deciding vertex but not deciding itself
(\ref{algo:dummy:forCover}--\ref{algo:dummy:forVertex}).
Note that other vertices either correspond to messages (\ref{inv:ori_eq_cover_before_dec_vert} and \ref{inv:ori_src_not_dec}) or
are source vertices, whose envelopes are created by \onProduceAlgo
and thus do not need to be created by this algorithm.
If the envelope corresponding to \coverVertex has not been created and we have
seen all of the predecessor envelopes in \envelopeSet (\ref{algo:dummy:seenPreds}--%
\ref{algo:dummy:outerIf}),
we can create an envelope at
this time.
However, we need to further check that this \coverVertex could not possibly
correspond to an envelope that carries a message produced by the actor.
Let \appDataEnvelopeSet be the subset of \envelopeSet that carry
messages (\ref{algo:dummy:setMsg}).
\tryCreateDummyEnvelopesAlgo then collects the envelopes whose messages
the actor must have finished processing in \envelopeSetRecvAlt:
1) each envelope \envelopeAlt in \appDataEnvelopeSet that is received by
the middleware (\ref{algo:dummy:setRecv}); and 2) for each envelope
\envelopeAlt in \appDataEnvelopeSet that is sent by the middleware, the
envelope \triggerEnvelope{\envelopeAlt} carrying the message whose
processing caused \envAppData{\envelopeAlt} to be produced, or the invocation
if \envAppData{\envelopeAlt} was produced when processing it
(\ref{algo:dummy:setTrig}).
Since there is still no envelope created for \coverVertex
(\ref{algo:dummy:outerIf}), if the actor has finished processing the
message of every envelope in \envelopeSetRecvAlt
(\ref{algo:dummy:innerIf}), then it is impossible for \coverVertex to
correspond to an envelope carrying a message.
At this point, \tryCreateDummyEnvelopesAlgo creates an envelope \envelope
that does not carry a message (i.e., $\envAppData{\envelope} = \bot$ and
$\envDagrFn{\envelope} = \emptyset$) to be sent to
\vertexReceiver{\coverVertex}, as shown in
lines~\ref{algo:dummy:pick-pred-envelope}--%
\ref{algo:dummy:create-envelope}.
Note that \envCoverDagrFn{\envelope} is initialized as $\{(\coverDagrIdx,
\coverVertex)\}$ and expanded immediately. Lines
\ref{algo:dummy:cflow-envelopes}--\ref{algo:dummy:update-cflow-vertex}
traverse all possible \coverDagrIdxAlt that \envelope may represent and
assigns the appropriate \coverVertexAlt to
\envCoverDagrFn{\envelope}[\coverDagrIdxAlt] if the condition in
\ref{algo:dummy:update-cflow-vertex-if-condition} holds, which ensures that
\envelope can represent \coverVertexAlt.
Finally, \tryCreateDummyEnvelopesAlgo puts \envelope in the ready pool
and sets its send time and padding. (\ref{algo:dummy:add-to-ready}--%
\ref{algo:dummy:set-send-time}).

\subsubsection*{Setting send times and paddings}

When an envelope \envelope is added to \readyPool, the middleware first
determines the send time and padding of \envelope following
\cref{algo:set-send-time-and-padding}.
In the algorithm, \getEdge is a function that takes the source vertex and
destination vertex of an edge as input and returns the edge.

\begin{algorithm}
  \caption{\setSendTimeAndPaddingAlgo}
  \label{algo:set-send-time-and-padding}
  \KwIn{An envelope \envelope}

  Integer $\maxSendTime \gets \currentTimestamp$ \\ \label{algo:set-time-padding:init}
  $\coverDagrIdx \getsr \domain{\envCoverDagrFn{\envelope}}$;
  $\coverVertex \gets \envCoverDagrFn{\envelope}[\coverDagrIdx]$ \\
  \label{algo:set-time-padding:get-cover-vertex}

  \If{$\coverDagrIdx = \bot$}{ \label{algo:set-time-padding:no-cover-vertex}
    $\dagrIdx \getsr \domain{\envDagrFn{\envelope}}$;
    $\coverDagrIdx \gets \coverDagrFn[\dagrIdx]$ \\
    \label{algo:set-time-padding:get-cover-dagr}
    $\coverVertex \gets \vertexCoveredBy{\envDagrFn{\envelope}[\dagrIdx]}$
    \label{algo:set-time-padding:get-covered-vertex}
  }

  \For{$\coverVertexAlt \in \dagrPredecessors{\coverVertex}$}{ \label{algo:set-time-padding:for-predecessors}

    Find \envelopeAlt from $\envelopeSetSent \cup \envelopeSetRecv$ such that
    $\envCoverDagrFn{\envelopeAlt}[\coverDagrIdx] = \coverVertexAlt$ or
    $\exists \dagrIdx \in \domain{\envDagrFn{\envelopeAlt}}:
    \vertexCoveredBy{\envDagrFn{\envelopeAlt}[\dagrIdx]} = \coverVertexAlt$
    \\
    \label{algo:set-time-padding:find-predecessor-envelope}

    $\maxSendTime \gets \max(
      \edgeStun{\getEdge[\coverVertexAlt, \coverVertex]} +
      (\vertexSender{\coverVertexAlt} = \vertexSender{\coverVertex} ~?~
      \sendTimeOfEnvelope{\envelopeAlt} ~:~ \recvTimeOfEnvelope{\envelopeAlt})
      ,\ \maxSendTime)$
    \label{algo:set-time-padding:update-max}
  }

  $\sendTimeOfEnvelope{\envelope} \gets \maxSendTime$ \\
    \label{algo:set-time-padding:set-send-time}
  Set \envPadding{\envelope} according to \vertexSize{\coverVertex} and the size of \envAppData{\envelope} \\ \label{algo:set-time-padding:set-padding}
  Install a timer for \envelope (scheduled to fire at \sendTimeOfEnvelope{\envelope})
  \label{algo:set-time-padding:install-timer}
\end{algorithm}

\setSendTimeAndPaddingAlgo starts by initializing \maxSendTime, a variable to store
the maximum computed send time, to the current time
(\ref{algo:set-time-padding:init}), so even if \envelope has no predecessors,
its send time will be set correctly.
It then tries to interpret \envelope as a vertex in a cover
workflow by randomly selecting \coverDagrIdx from
\domain{\envCoverDagrFn{\envelope}} and setting \coverVertex
(\ref{algo:set-time-padding:get-cover-vertex}).
If this selection yields $\bot$, the algorithm then selects one possible
\dagrIdx from \domain{\envDagrFn{\envelope}}, maps it to its corresponding
cover workflow \coverDagrFn[\dagrIdx], and sets \coverVertex to the cover
vertex that covers \envDagrFn{\envelope}[\dagrIdx]
(\ref{algo:set-time-padding:no-cover-vertex}--%
\ref{algo:set-time-padding:get-covered-vertex}).
No matter which way the algorithm chooses, \coverDagrIdx is randomly selected
if there are multiple choices. This is well-defined because
\cref{inv:identical_edge_delays} ensures that choosing any one of them yields
the same processing delays for edges.
The algorithm tries to locate \coverDagrIdx and \coverVertex even though
\envelope does not carry any cover information, as it needs to get
edge processing delays in the cover workflow for computing the send time.

After identifying \coverDagrIdx and \coverVertex, the algorithm considers
every predecessor \coverVertexAlt of \coverVertex
(\ref{algo:set-time-padding:for-predecessors}). For each such predecessor,
it searches $\envelopeSetSent \cup \envelopeSetRecv$ for the envelope \envelopeAlt that represents
\coverVertexAlt. This predecessor envelope
may carry an application message whose original vertex is covered by
\coverVertexAlt, or may directly represent \coverVertexAlt in
\coverDagr[\coverDagrIdx] (\ref{algo:set-time-padding:find-predecessor-envelope}).
Once \envelopeAlt is found, the processing delay of the edge
\getEdge[\coverVertexAlt,\coverVertex] specifies the gap between when
\envelopeAlt is sent or received and when \envelope can be sent, and so
the algorithm updates \maxSendTime accordingly
(\ref{algo:set-time-padding:update-max}).

Finally, \setSendTimeAndPaddingAlgo sets \sendTimeOfEnvelope{\envelope} to
\maxSendTime, fills in \envPadding{\envelope} to make the combined size of
\envAppData{\envelope} and \envPadding{\envelope} equal to
\vertexSize{\coverVertex}, and installs a timer scheduled to fire
at \sendTimeOfEnvelope{\envelope}
(\ref{algo:set-time-padding:set-send-time}--%
\ref{algo:set-time-padding:install-timer}).
When the timer fires, \onTimerAlgo (\cref{algo:onTimer}) sends \envelope.

\section{Cover Generation Algorithm}
\label{sec:cover_gen}

Generating cover workflows \coverDagrSet from original workflows
\dagrSet is done by partitioning \dagrSet and applying \dmmAlgo
(\cref{sec:algo}) to each block \dagrSetAlt of the partition.  This
partition is chosen by a \coverGenAlgo to meet the constraints
summarized below.

\subsubsection*{Message overhead constraint}
For an original workflow \dagr[\dagrIdx] and its cover workflow
\coverDagr[\coverDagrFn[\dagrIdx]], the message(-count) overhead
\dagBandwidthOverhead[\dagrIdx] of protecting \dagr[\dagrIdx] is
defined as the ratio of the number of vertices in the cover workflow
to that in the original workflow: $\dagBandwidthOverhead[\dagrIdx] =
\setSize{\vertices{\coverDagr[\coverDagrFn[\dagrIdx]]}} /
\setSize{\vertices{\dagr[\dagrIdx]}}$.  We consider a message
overhead constraint $\bandwidthOverheadBound > 1$ such that the
geometric mean of the message overhead across \nmbrDagrs original
workflows must not exceed \bandwidthOverheadBound:
\begin{align}
\label{eq:bandwidth_overhead_constraint}
\sqrt[\nmbrDagrs]{\textstyle
\prod_{\dagrIdx=1}^{\nmbrDagrs} \dagBandwidthOverhead[\dagrIdx]}
~\le~ \bandwidthOverheadBound
\end{align}

\subsubsection*{Optimization objective}
Given original workflows \dagrSet and $\bandwidthOverheadBound > 1$,
our goal is to compute cover workflows \coverDagrSet satisfying
\ref{property:cover_srcs_same_sender}--\ref{inv:identical_edge_delays}
and \cref{eq:bandwidth_overhead_constraint} to minimize
\textit{maximum leakage}, or equivalently~\cite{issa2020operational},
Sibson mutual information of order infinity~\cite{sibson1969radius}.
This value is defined as
\begin{align}
  \label{eq:max_leakage_computation}
  \mutInfoInf{\dagrRandVar}{\coverDagrRandVar} =
  \log_2 \sum_{\coverDagr \in \coverDagrSet} \max_{\dagr \in \dagrSet}
  \prob{\coverDagrRandVar = \coverDagr \mid \dagrRandVar = \dagr}
\end{align}
where \dagrRandVar and \coverDagrRandVar are random variables
representing an original workflow and a cover workflow, respectively.
This measure quantifies the worst-case multiplicative increase in the
adversary's guessing probability of any sensitive information upon
observing the cover workflow, compared to guessing
blindly~\cite{issa2020operational}. If
$\mutInfoInf{\dagrRandVar}{\coverDagrRandVar} = \maxLeakBit \ \bits$,
the adversary's guessing probability can increase by at most a factor
of $2^{\maxLeakBit}$ after observing the cover workflow.

In our design, each original workflow has exactly one cover workflow,
so for every \coverDagr in \coverDagrSet, there is at least one \dagr
in \dagrSet such that $\prob{\coverDagrRandVar = \coverDagr \mid
  \dagrRandVar = \dagr} = 1$.  Consequently, the summation term in
\cref{eq:max_leakage_computation} equals the number of cover workflows
in \coverDagrSet, \ie, \nmbrCoverDagrs.  Thus, minimizing
\mutInfoInf{\dagrRandVar}{\coverDagrRandVar} is equivalent to
minimizing \nmbrCoverDagrs. In other words, minimizing the number of
cover workflows while satisfying our constraints achieves our
optimization objective.

\subsubsection*{Algorithm}

The brute force approach to evaluate all possible partitions of \dagrSet is
infeasible due to the exponential growth of the number of
partitions~\cite[Sec.5.4]{comtet1974advanced}. Even for $\nmbrDagrs = 20$, the
number of partitions already exceeds $51$ trillion.
Our cover generation algorithm enforces
\ref{property:cover_srcs_same_sender}--\ref{inv:identical_edge_delays}
and \cref{eq:bandwidth_overhead_constraint} while heuristically
minimizing \cref{eq:max_leakage_computation}, as summarized in
\cref{algo:cover_gen_overview}.

\begin{algorithm}
  \caption{Overview of \coverGenAlgo}
  \label{algo:cover_gen_overview}
  \KwIn{Original workflows $\dagrSet$ and overhead constraint \bandwidthOverheadBound}
  \KwOut{Cover workflows $\coverDagrSet$, and $\coverDagrFn: \nats[\nmbrDagrs] \rightarrow \nats[\nmbrCoverDagrs]$}
  Enumerate valid minimal source-sink separators and their induced \preDags for
  each workflow in \dagrSet\\
  Group workflows with isomorphic \preDags into candidate blocks, prioritized
  by block size \\
  \While{Candidate blocks are available}{
    Dequeue the largest candidate block \dagrSetAlt \\
    \lIf{\dagrSetAlt satisfies \bandwidthOverheadBound and is compatible with accepted blocks}{
      Accept \dagrSetAlt as a new block
    }
  }
  Create singleton blocks for workflows not in any block \\
  Merge same-sender blocks when doing so still satisfies
  \bandwidthOverheadBound \\
  Build \coverDagrSet and \coverDagrFn from the final partition \\
  Unify processing delays in \coverDagrSet to satisfy \cref{inv:identical_edge_delays}
\end{algorithm}

The key heuristic is to use shared prefixes of original workflows (\ie,
\preDags, which are subgraphs induced by vertices before valid minimal
source-sink separators~\cite{conte2020enumeration}) to identify
promising blocks. This heuristic effectively leverages
the structural similarities among original workflows to find partitions that
satisfy the aforementioned constraints.
We put the detailed description of this heuristic algorithm in
\cref{sec:cover_gen_appendix}.

\section{Evaluation}
\label{sec:evaluation}

In this section, we report on our evaluation of the effectiveness of
\sysName in concealing distributed workflows under different
message overhead bounds.

\subsection{Experimental setup}
\label{sec:eval:setup}

\subsubsection*{Implementation}

We implemented our prototype of \sysName in around 4k
SLOC using
\protoActor~\cite{protoActorWebsite}, a popular,
actively-maintained, open-source actor framework written in Go.
We leverage \protoActor's middleware support to mediate at the level of sent
and received messages, reflecting \onProduceAlgo and \onReceiveAlgo in our
design; we did not need to modify the \protoActor codebase.
We validate all
correctness properties for middleware execution, and confirm that all
execution results reported in this section satisfy these properties.

\subsubsection*{Applications}

We evaluated \sysName on a widely-used microservices benchmark,
\dsBench~\cite{gan2019open}, designed to represent six real-world
microservices applications. We focus on the three open-source
applications~\cite{deathstarbenchRepo}:
\textit{hotel reservation}, \textit{social network}, and \textit{movie
review}.
Each application comprises tens of microservices, where a client
request (\ie, application invocation) triggers a workflow involving
multiple interactions across microservices.

The actor model considered in our work applies to the microservice
architecture in \dsBench, where each microservice can be viewed as an
actor that receives messages, processes them, and optionally sends new
messages. The \dsBench implementation is close to the actor model,
except that some microservices may process multiple messages in
parallel, while actors process messages sequentially.
We ported the \dsBench applications to the \protoActor
framework.
During the porting, we directly migrated the application code from the
\dsBench repository.
For some third-party services, such as Memcached, MongoDB, and Nginx,
faithfully implementing their functionality within our actor-based
setting was impractical.
We instead implemented simplified versions of these services, while
preserving their communication patterns.
Each ported application consists of approximately 5--6k SLOC.

\subsubsection*{Testbeds}

We performed all evaluation on a machine with 10 CPU cores
(Intel Xeon E5-2640 v4 CPU) and 96\gbytes of RAM.
We ran the ported \dsBench applications following the configuration and
environment defaults: all actors of an application run on the same machine
as independent processes, and communicate over TCP/IP.
We assigned eight CPU cores to \dsBench applications and two cores to clients
that issue invocations.

\subsubsection*{Original workflow construction}

\dsBench uses Jaeger~\cite{jaegerWebsite} to
produce traces for the interactions among microservices. We followed
the same approach, using \protoActor's support for Jaeger, and
constructed original workflows from the traces.
The hotel reservation, social network, and movie review applications
expose 8, 9 and 11 APIs, respectively. \dsBench provides scripts for
generating workloads for some of these APIs. For the other APIs, we
generated workloads following the same pattern, \ie, by filling
request parameters with random values.

From each collected trace, we constructed one original workflow that
complies with the actor model described in \cref{sec:problem}.
Many traces induce the same causal structure, so we group the
resulting workflows by isomorphism (see \cref{sec:algo:properties})
and count each isomorphism class once in an application.

We constructed \dagrSet in two steps. We first collected a base set
of original workflows by issuing $2{,}000$ invocations per API
with \sysName disabled, which resulted in $93$,
$62$, and $135$ original workflows for the hotel reservation, social
network, and movie review applications, respectively.
Throughout this collection and the expansion below, we simulated network
jitter by randomly delaying $1\%$ of the messages by 5--10\msecs, to
capture more message arrival orders.
Playing covers also changes message timing and can induce workflows
hardly observed without \sysName (\eg, when an actor's behavior
depends on the order in which responses arrive). To collect
more workflows, we iteratively expanded the base set. In each round,
we 1) generated covers from the current set of original workflows
for \bandwidthOverheadBound values from 1.1 to 10 (step size: 0.1),
2) played these covers with \sysName enabled for each
\bandwidthOverheadBound value that changes \mutInfoInf by at least
$0.5$ bits, also issuing $2{,}000$ invocations per API for each such
value, and 3) added the previously
unregistered workflows (those not isomorphic to any workflow in the
current set) to the set.
For an API and a \bandwidthOverheadBound value, we define the
\textit{unregistered workflow rate} as the fraction of the API's
invocations that induce unregistered workflows when playing the covers
generated under that \bandwidthOverheadBound value.
We stopped when, in a round, the unregistered workflow rate was below
1\% for every API under every \bandwidthOverheadBound value played in
that round. The three applications converged after $2$, $3$, and $2$
rounds, respectively, and the maximum unregistered workflow rates in
their final rounds were $0.25\%$, $0.1\%$, and $0.3\%$, respectively.
In total, we obtained $\nmbrDagrs = 129$, $81$, and
$225$ original workflows for the hotel reservation, social network, and movie
review applications, respectively.
We injected jitter only when constructing \dagrSet, and all latency and
throughput experiments below ran without it.

We also break the \dagrSet down by API.
\cref{eval:tab:num_workflows_per_api} reports, for each API, the
number of unique original workflows induced by that API.
These per-API counts are not necessarily disjoint across APIs. If two
APIs produce isomorphic workflows, we keep only one such workflow in
\dagrSet, rather than treating the workflows as distinct original
workflows. For example, in the hotel reservation application,
``cinema,'' ``museums,'' and ``restaurants'' APIs produce isomorphic
workflows, so these workflows contribute three entries to the per-API
counts in \cref{eval:tab:num_workflows_per_api} but only one workflow
in \dagrSet. While we keep only one workflow for each isomorphism class,
we use all traces mapped to that workflow to assign processing delays
and vertex sizes. For each workflow, we set each edge's processing delay and
each vertex's size to the respective maximum values across all traces whose
workflows belong to the same isomorphism class when the workflow is added to
\dagrSet.

\begin{table}[htbp]
  \centering
  \caption{Number of unique original workflows for each API in the
  \dsBench applications.
  }
  \begin{adjustbox}{width=\columnwidth,center}
  \begin{tabular}{cccccc}
  \toprule
    \textbf{Hotel} & \textbf{Count} & \textbf{Social} & \textbf{Count} & \textbf{Movie} & \textbf{Count} \\
  \midrule
cinema          & 1  & home-timeline/read & 12 & cast-info/read    & 2   \\
hotels          & 66 & post/compose       & 30 & cast-info/write   & 1   \\
museums         & 1  & user-timeline/read & 11 & movie-info/read   & 2   \\
recommendations & 3  & user/follow        & 16 & movie-info/write  & 1   \\
restaurants     & 1  & user/get\_followee & 2  & movie-review/read & 21  \\
review          & 2  & user/get\_follower & 2  & movie/register    & 2   \\
reservation     & 56 & user/login         & 3  & plot/read         & 2   \\
user            & 1  & user/register      & 2  & plot/write        & 1   \\
              &    & user/unfollow      & 19 & review/compose    & 186 \\
              &    &                    &    & user/login        & 5   \\
              &    &                    &    & user/register     & 2   \\
  \bottomrule
  \end{tabular}
  \end{adjustbox}
  \label{eval:tab:num_workflows_per_api}
\end{table}

Several factors determine the number of unique workflows per API,
including request parameters, concurrent branches, and cache
hits or misses (\eg, an actor queries database only when its cache
lookup misses). For example, in the
hotel reservation application, both ``hotels'' and ``reservation'' APIs have
higher numbers of workflows because their executions heavily
depend on the number of requested hotels and reservations, which
varies across invocations. In the movie review application, the
``review/compose'' API has the most workflows because each invocation
causes five actors to concurrently send components of the review
(\eg, the user ID and the review text) to the compose-review actor,
which stores the review only after it receives all five components.
The actor whose message arrives last triggers the subsequent storage
steps, so different arrival orders induce different workflows.

\subsection{Privacy metric}
\label{sec:eval:privacy_metric}

\begin{figure}[htbp]
  \centering
  \resizebox{0.75\columnwidth}{!}{\includegraphics{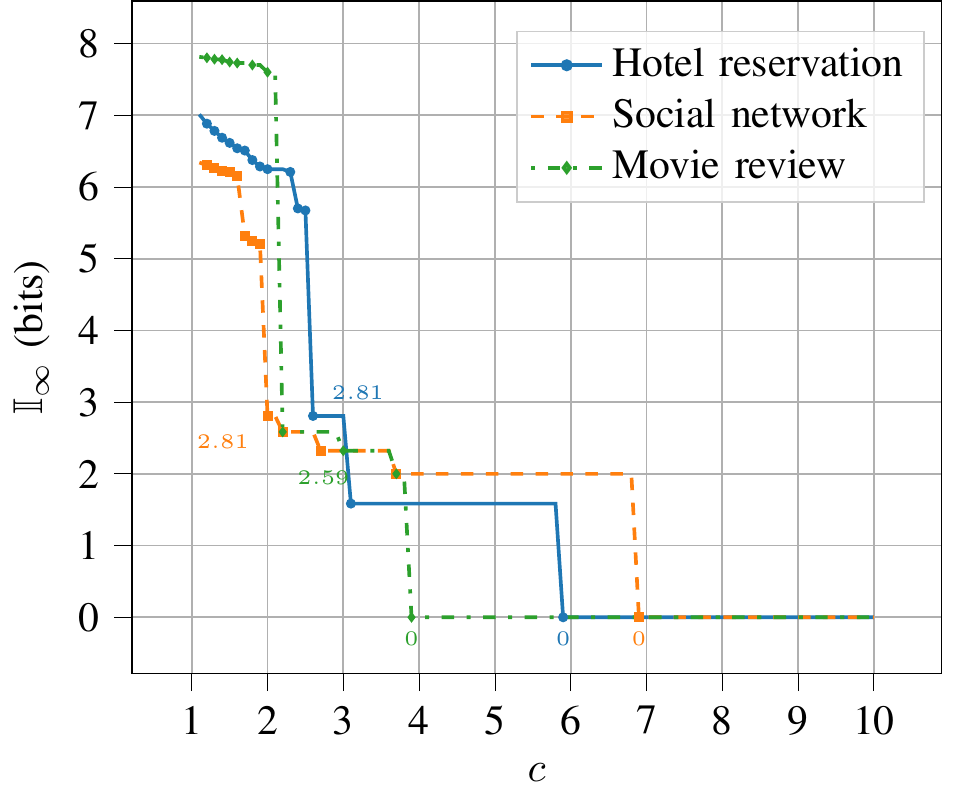}}
  \caption{Privacy metric results for \bandwidthOverheadBound values from
  1.1 to 10 (step size: 0.1). Only points where \mutInfoInf
  changes are marked.}
  \label{eval:fig:i_inf}
\end{figure}

We designed our algorithm (see \cref{sec:cover_gen}) to minimize
the maximal leakage under a given message overhead bound
\bandwidthOverheadBound. In this section, we report the maximal leakage
$\mutInfoInf$ (in bits) achieved by \coverGenAlgo for each application under
different bounds, as shown in \cref{eval:fig:i_inf}.

\subsubsection*{Overview}
The results demonstrate a clear trade-off between the overhead bound
\bandwidthOverheadBound and the privacy metric \mutInfoInf. As
\bandwidthOverheadBound increased, the maximal leakage consistently
decreased, which is expected because a higher bound allows the
algorithm to put more original workflows into a cluster, thus reducing
the leakage.
Notably, the hotel reservation, social network, and movie review
applications achieved perfect security (\ie, $\mutInfoInf = 0~\bits$)
at $\bandwidthOverheadBound~=$ 5.9, 6.9, and 3.9, respectively.  For
comparison, we also report the worst-case message overheads for
perfect security by treating $\setSize{\vertices{\coverDagr}} =
\sum_{\dagr[\dagrIdx]\in\dagrSet}
\setSize{\vertices{\dagr[\dagrIdx]}}$ (\ie, no merging of workflows)
and calculating the required \bandwidthOverheadBound values according
to \cref{eq:bandwidth_overhead_constraint}.  In this case, the
worst-case message overheads were $147.97\times$, $94.37\times$, and
$274.96\times$ for the hotel reservation, social network, and movie
review applications, respectively. The much lower
\bandwidthOverheadBound values required for perfect security suggest
that \dmmAlgo is able to effectively leverage the structural
similarities among original workflows, performing far better than the
upper bound proved in \cref{prop:upper_bound}.

We observe step-wise decreases in the privacy metric. This is due to the
fact that the original workflows exhibit topological similarities, and a
minor increase in the overhead bound sometimes allows for the merging of
many previously disjoint clusters. An example of this behavior can be
observed in the movie review application,
where the leakage sharply decreases from $7.60$ \bits to $2.59$ \bits just
by increasing $\bandwidthOverheadBound$ from $2.1$ to $2.2$.

\subsubsection*{Bandwidth overhead}
The bound \bandwidthOverheadBound constrains the number of messages (envelopes)
(\cref{eq:bandwidth_overhead_constraint}), and here we report the
\textit{bandwidth overhead},
\ie, the ratio of the bytes actually sent by the
generated covers to the bytes of the original workflows.

As mentioned in \cref{sec:runtime:envelopes}, to eliminate message-size
leakage, for all envelope \envelope, the combined size of \envAppData and
\envPadding must be equal to the size of the cover vertex that \envelope
represents, and \envInvID, \envSrc, \envDest, \envDagrFn, and \envCoverDagrFn
fields need to have constant sizes. In our implementation, except for \envAppData and \envPadding, other fields take 24 bytes in total:
8\bytes for the invocation identifier \envInvID,
3\bytes each for \envSrc and \envDest (actor indices),
3\bytes each for \envDagrFn and \envCoverDagrFn,
and 4\bytes for the length of \envAppData.

To encode \envDagrFn and \envCoverDagrFn efficiently, we compute
lookup tables of all possible fillings offline and use a single 3\bytes integer
to index the filling.
In our experiments there are at most $2{,}107$ fillings of
\envDagrFn and at most $1{,}442$ fillings of \envCoverDagrFn.
As such, 3\bytes should be generally sufficient.

For an original workflow \dagr[\dagrIdx] with cover
\coverDagr[\coverDagrFn[\dagrIdx]], the bandwidth
overhead of \dagr[\dagrIdx] is defined as follows:

\begin{align}
\label{eq:envelope_size_overhead}
\frac{
\sum_{\coverVertex \in \vertices{\coverDagr[\coverDagrFn[\dagrIdx]]}}
\bigl(\vertexSize{\coverVertex} + 24\bigr)
}{
\sum_{\vertex \in \vertices{\dagr[\dagrIdx]}}
\vertexSize{\vertex}
}
\end{align}

\begin{figure}[htbp]
  \centering
  \captionsetup[subfloat]{farskip=0pt}
  \resizebox{\linewidth}{!}{\includegraphics{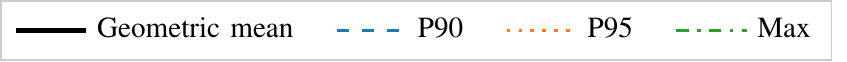}}\\[2pt]
  \subfloat[Hotel reservation]{
      \resizebox{\linewidth}{!}{\includegraphics{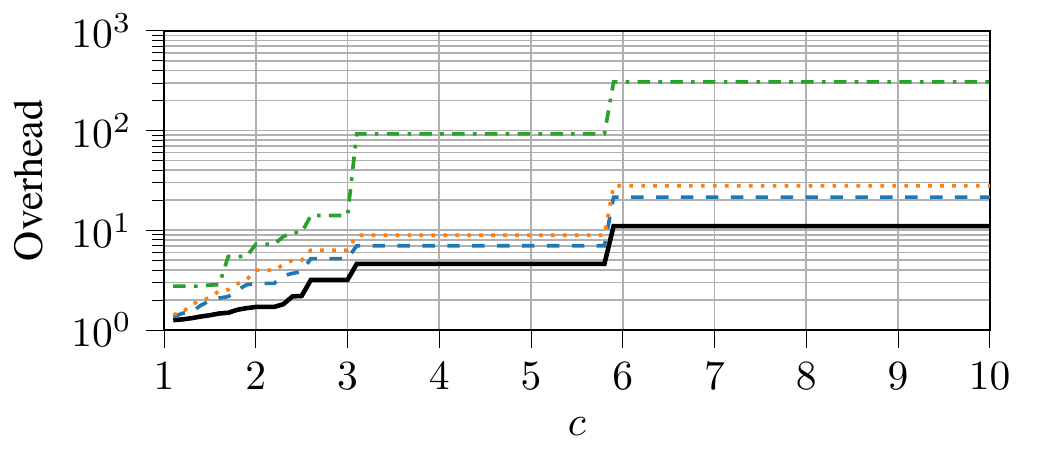}}
      \label{eval:fig:envelope_size_overhead:hotel}
  }\\[10pt]
  \subfloat[Social network]{
      \resizebox{\linewidth}{!}{\includegraphics{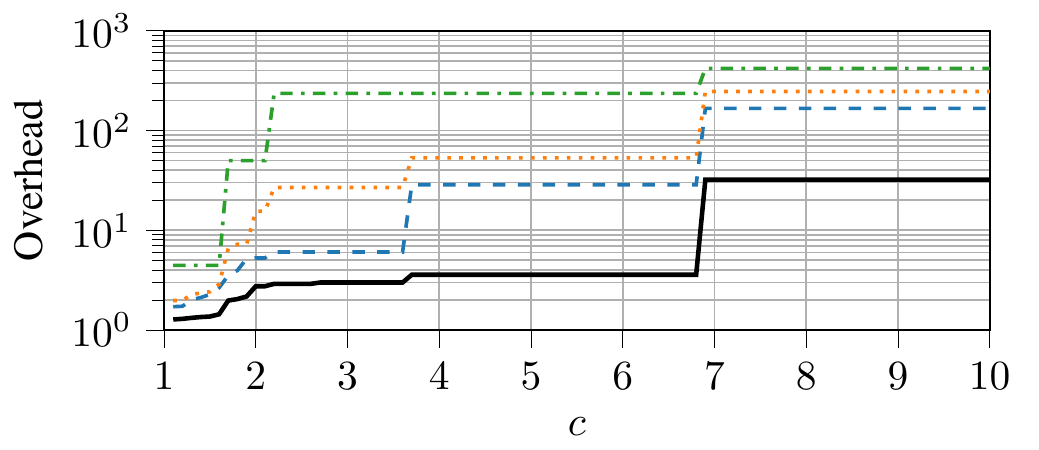}}
      \label{eval:fig:envelope_size_overhead:social}
  }\\[10pt]
  \subfloat[Movie review]{
      \resizebox{\linewidth}{!}{\includegraphics{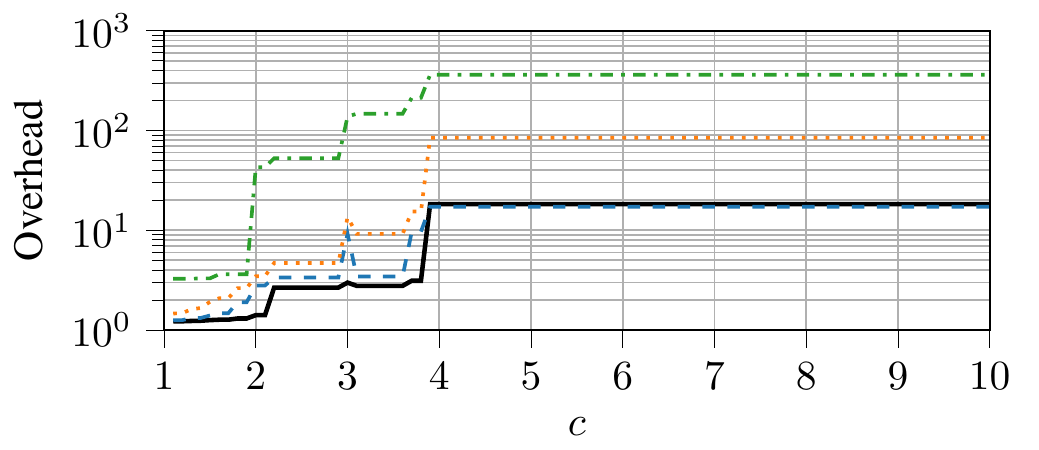}}
      \label{eval:fig:envelope_size_overhead:movie}
  }
  \caption{Bandwidth overhead results computed according to \cref{eq:envelope_size_overhead},
  log scale is used in the vertical axis.}
  \label{eval:fig:envelope_size_overhead}
\end{figure}

\cref{eval:fig:envelope_size_overhead} reports the geometric mean,
90$^{\text{th}}$ percentile, 95$^{\text{th}}$ percentile, and maximum
bandwidth overhead across original workflows under different
\bandwidthOverheadBound values. Overall, the geometric mean closely tracks
\bandwidthOverheadBound, suggesting that the message overhead bound
provides a reasonable approximation for the realized bandwidth overhead.
In single-cover cases, the bandwidth overhead is magnified,
and the geometric mean overheads are much higher
($11.0\times$, $32.1\times$, and $18.3\times$ for the three applications)
than the \bandwidthOverheadBound values.

The tail overhead can become substantially larger at high bounds. Nevertheless,
for $\bandwidthOverheadBound < 3.5$, where applications typically achieve
significant privacy improvement,
the 90$^{\text{th}}$-percentile overhead remains below $10\times$ for
all applications.

\subsubsection*{Adversarial advantage reduction factor}
To better understand the security implications of the observed
\mutInfoInf values, we calculated the \textit{Adversarial Advantage
  Reduction Factor} following the operational interpretation of
maximal leakage~\cite[Definition 1]{issa2020operational}. Assume the maximal
leakage in the unprotected baseline is \maxLeakBit \bits, and the one
achieved by our algorithm under a certain overhead bound is
\maxLeakBitAlt \bits. The reduction factor is calculated as
$2^{\maxLeakBit} / 2^{\maxLeakBitAlt}$.  This factor quantifies, relative to
unprotected, how many times our algorithm reduces the
worst-case upper bound on the adversary's optimal multiplicative
guessing advantage over blind guessing for inferring any sensitive
information associated with the original
workflow~\cite{issa2020operational}.
In perfect-security cases, the reduction factors ranged from
$81\times$ to $225\times$ for the three applications.
At $\bandwidthOverheadBound=3$, the reduction factor reached $45\times$
for movie review, $18.43\times$ for hotel reservation, and
$16.2\times$ for social network. These results highlight the
practicality of our approach, which substantially diminishes the
adversary's advantage without requiring prohibitively high overheads.

\subsection{Invocation latency overhead}
\label{sec:eval:invocation_latency_overhead}

In \dsBench, each application invocation enters via a single actor:
the Nginx actor for hotel reservation and social network, and the
frontend actor for movie review. For each invocation, this entry actor
communicates with downstream actors to execute the application logic
and returns the result to the external client. We define invocation
latency as the client-observed time from when the invocation enters
the application until its result is returned. After an invocation
completes, the application may still contain in-flight envelopes,
including ``fire-and-forget'' messages (\eg, setting a key-value pair in
Memcached) and dummy envelopes sent for cover-workflow
execution. Our measurements exclude time spent
processing such post-invocation envelopes since they do not affect
the client-observed completion time.

\cref{eval:fig:i_inf} shows where \mutInfoInf changes as
\bandwidthOverheadBound varies for each application. For each
\bandwidthOverheadBound value that changes \mutInfoInf by at least $0.5$ bits,
we ran the application with and without \sysName enabled, issuing $1{,}000$
invocations per API in each run and measuring invocation latency.
For each invocation, we computed its
invocation latency overhead as the ratio of its latency with \sysName to
the corresponding baseline latency without \sysName.

\begin{figure}[t]
  \centering
  \resizebox{0.75\columnwidth}{!}{\includegraphics{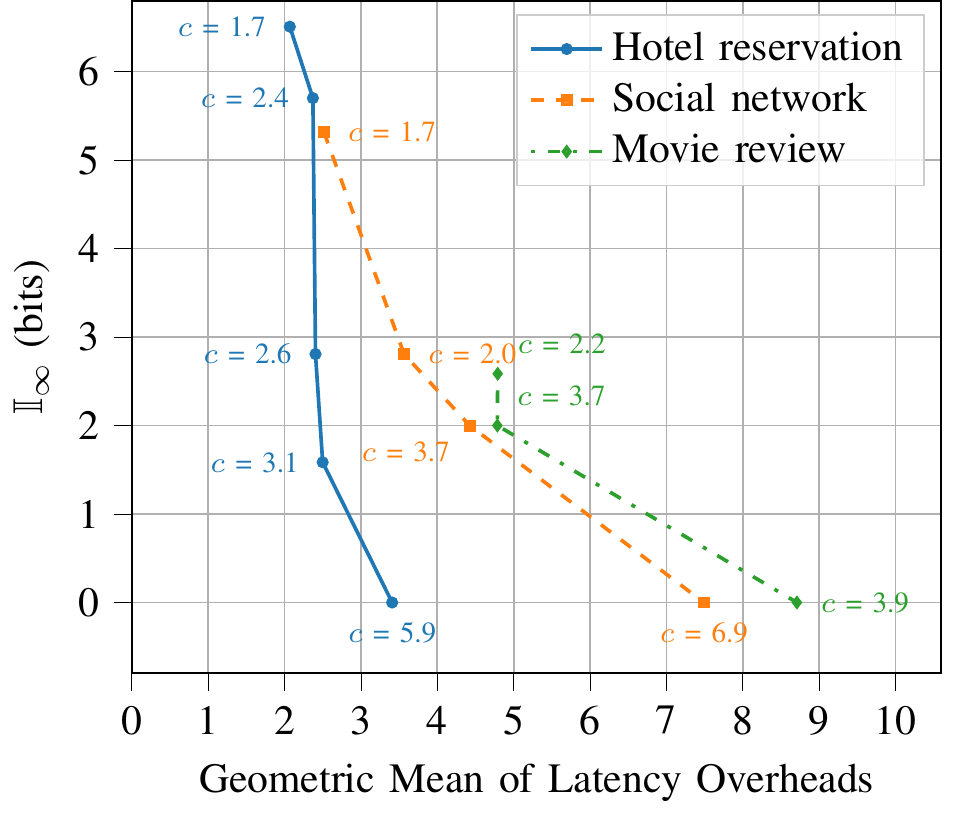}}
  \caption{Privacy metric vs.\ invocation latency overhead.
  \bandwidthOverheadBound values that yield the results in the figure
  are labeled.}
  \label{eval:fig:i_inf_invocation_latency}
\end{figure}

\cref{eval:fig:i_inf_invocation_latency} reports the geometric mean of
latency overheads across all invocations of all APIs in each application.
Each data point presents the geometric-mean latency
overhead and the achieved \mutInfoInf for a certain \bandwidthOverheadBound
value.

As expected, smaller \mutInfoInf values typically required higher latency
overheads, as merging more original workflows yielded more complex
cover workflows with longer processing times.
Exceptions to this trend sometimes happen. For example, the movie
review application has nearly the same geometric-mean latency overhead
($4.79\times$) at $\bandwidthOverheadBound=2.2$ and $3.7$, even though
the latter yields a lower \mutInfoInf. Under both values, the largest
cover, which covers all workflows of the ``review/compose,''
``user/login,'' and ``user/register'' APIs, is identical. Increasing
\bandwidthOverheadBound from 2.2 to 3.7 only merges the covers of a few
APIs with small workflows (\eg, ``movie-review/read'' and
``movie/register''). Since these workflows have only a few vertices,
merging them requires a large \bandwidthOverheadBound but barely
changes the latencies of these APIs.

Overall, movie review
had the highest latency overhead, followed by social network and
then hotel reservation. Movie review has the most original workflows,
so its covers merge more workflows. Although hotel reservation has
more original workflows than social network, five of its eight APIs
each involve only a few actors that the other APIs rarely use, so
merging barely affects their invocations, whereas most APIs of social
network share the same actors.
At the point of perfect security, the
geometric-mean latency overheads were $3.41\times$, $7.49\times$, and
$8.71\times$ for hotel reservation, social network, and movie review
applications, respectively.

\begin{figure*}[htbp]
  \centering
  \subfloat[Hotel reservation]{
      \resizebox{0.33\linewidth}{!}{\includegraphics{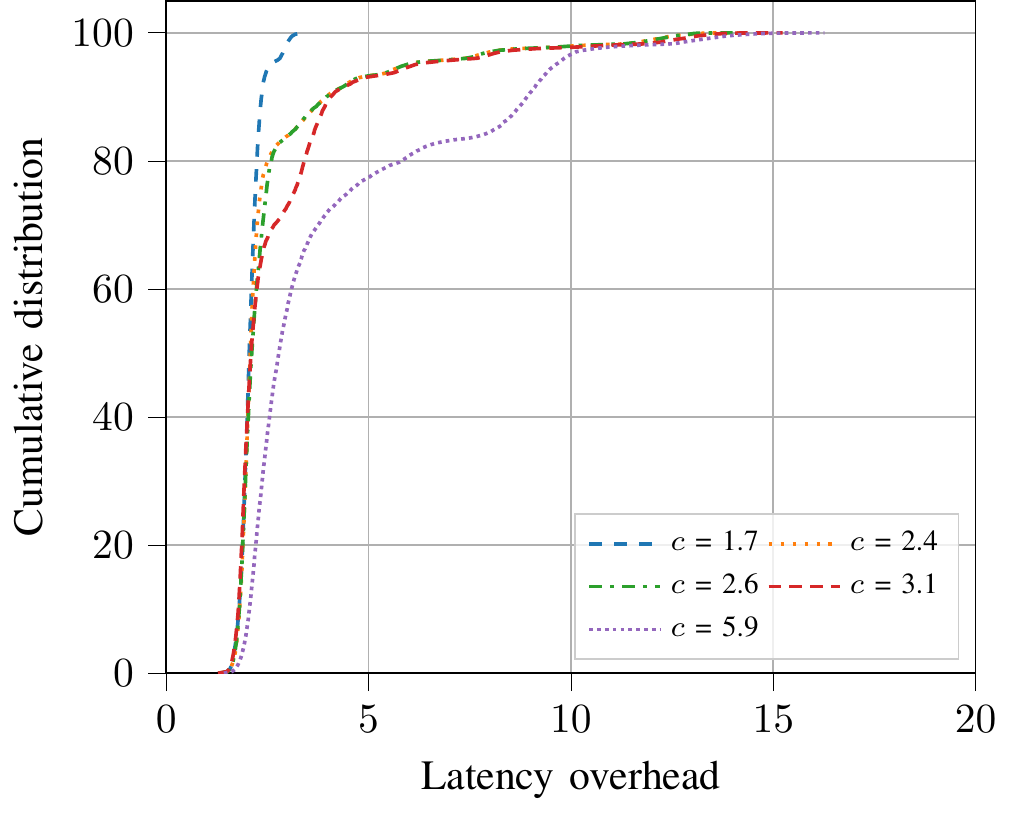}}
      \label{eval:fig:invocation_latency_cdf:hotel}
  }
  \subfloat[Social network]{
      \resizebox{0.33\linewidth}{!}{\includegraphics{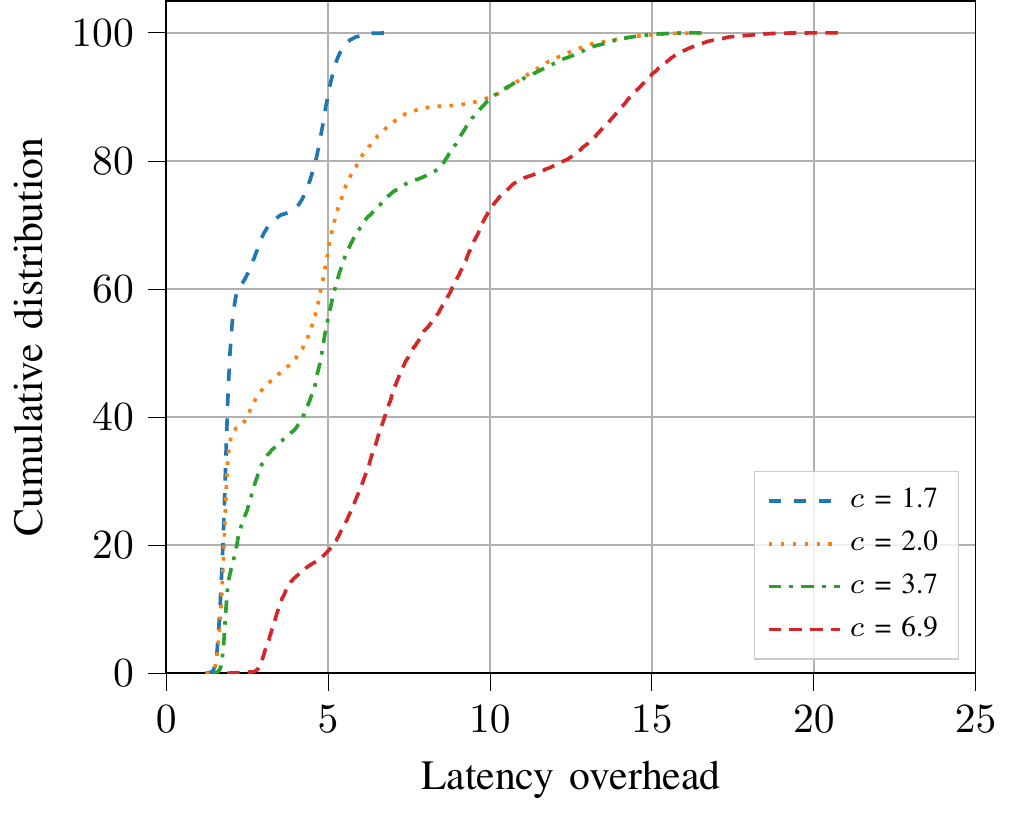}}
      \label{eval:fig:invocation_latency_cdf:social}
  }
  \subfloat[Movie review]{
      \resizebox{0.33\linewidth}{!}{\includegraphics{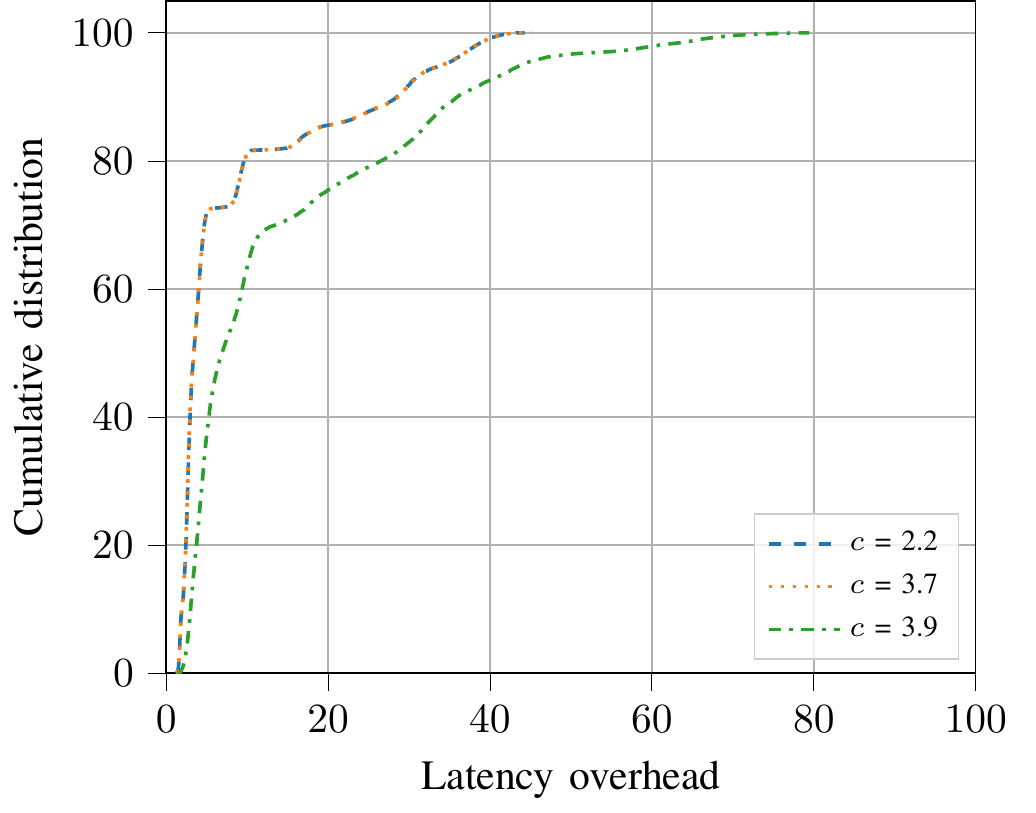}}
      \label{eval:fig:invocation_latency_cdf:movie}
  }
  \caption{Invocation-latency overhead CDF results.}
  \label{eval:fig:invocation_latency_cdf}
\end{figure*}

\cref{eval:fig:invocation_latency_cdf} plots the latency overhead
distributions for each application.
Most invocations see only modest overheads: at bounds that do not
achieve perfect security, medians stay below $5\times$ for all
applications, and the 90$^{\text{th}}$ percentiles remain below $4.1\times$
for hotel reservation and around $10\times$ for social network. Movie review, which has the
most original workflows, has a heavier tail (90$^{\text{th}}$
percentiles around $29\times$).

The distributions are in line with the results in
\cref{eval:fig:i_inf_invocation_latency}. \bandwidthOverheadBound values
having similar geometric mean overheads tend to have similar distributions.
Take hotel reservation as an example, when
$2.4 \le \bandwidthOverheadBound \le 3.1$,
the geometric mean overheads are all around $2.4\times$, and their
curves overlap heavily.

\cref{sec:eval:privacy_metric} illustrates that all three applications
achieved significant privacy improvement with moderate message
overheads, and \cref{eval:fig:i_inf_invocation_latency} shows that the
corresponding invocation latency overheads were also acceptable. For
example, at the smallest \bandwidthOverheadBound value where \mutInfoInf is at most two bits, the invocation
latency overhead was $2.50\times$, $4.42\times$, and $4.79\times$ for
hotel reservation, social network, and movie review applications,
respectively. These results indicate that the privacy protection
incurred only a modest latency overhead.
\cref{sec:eval:stun_percentile} reports the latency overheads when the
processing delays are set to the 99$^{\text{th}}$, 97$^{\text{th}}$, or
95$^{\text{th}}$ percentile of the traces instead of the maximum.

\subsection{Throughput}
\label{sec:eval:throughput}

We report the achieved throughput in this section.
We first ran the application without \sysName enabled. In each run,
we issued invocations of all APIs concurrently at a fixed sending rate
for 10~seconds, and recorded the throughput and average.
We increased the sending rate from 200 requests per second (RPS) in
steps of 200~RPS until the throughput fell below 95\% of the sending
rate, and then starting from the highest sending rate that stayed above
95\%, refined it in steps of 50~RPS until the throughput fell below
95\% again. These results serve as baselines.

\begin{figure*}[htbp]
  \centering
  \subfloat[Hotel reservation]{
      \resizebox{0.33\linewidth}{!}{\includegraphics{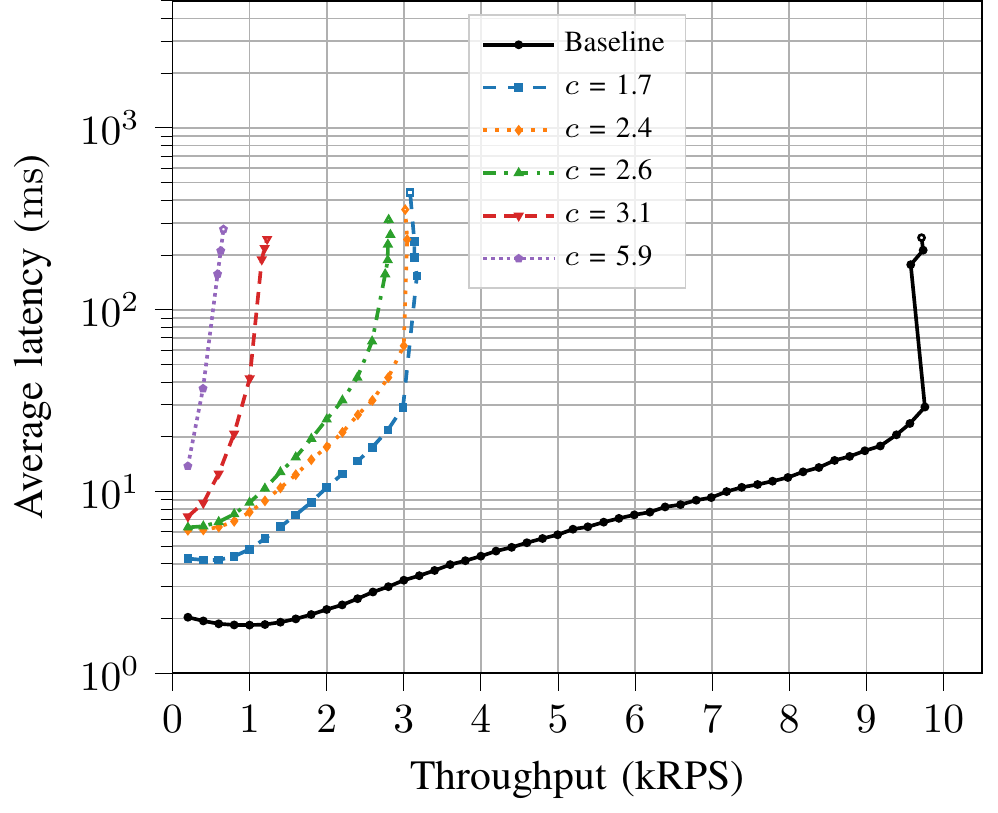}}
      \label{eval:fig:throughput:hotel}
  }
  \subfloat[Social network]{
      \resizebox{0.33\linewidth}{!}{\includegraphics{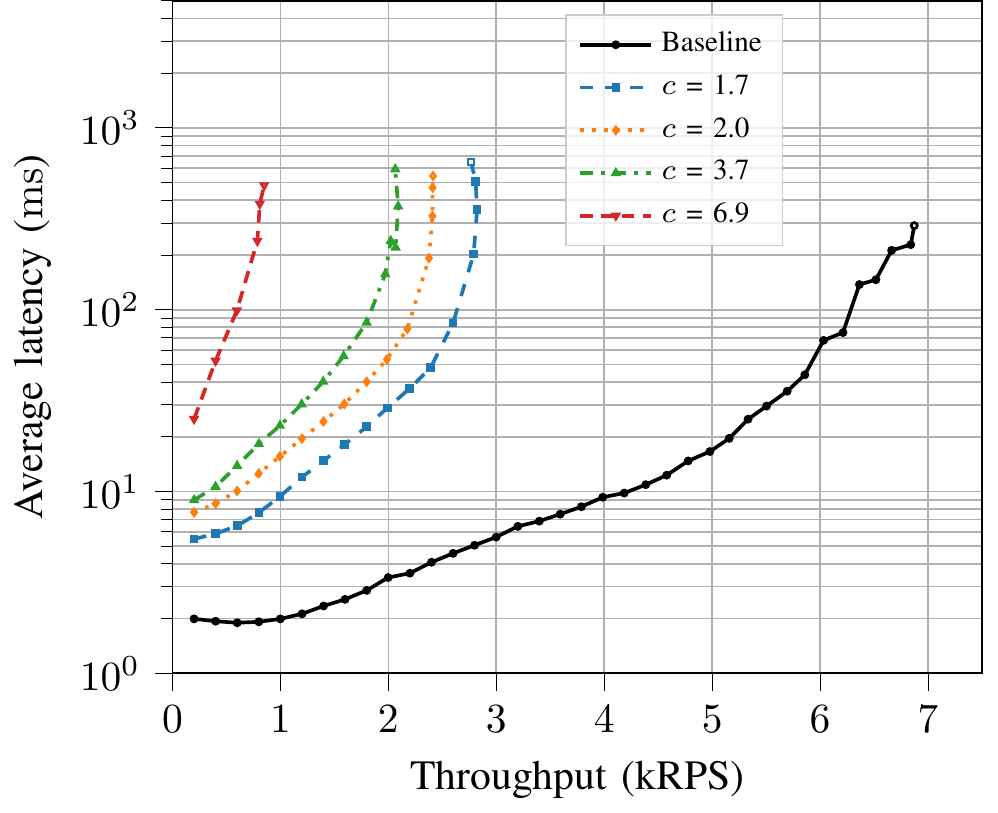}}
      \label{eval:fig:throughput:social}
  }
  \subfloat[Movie review]{
      \resizebox{0.33\linewidth}{!}{\includegraphics{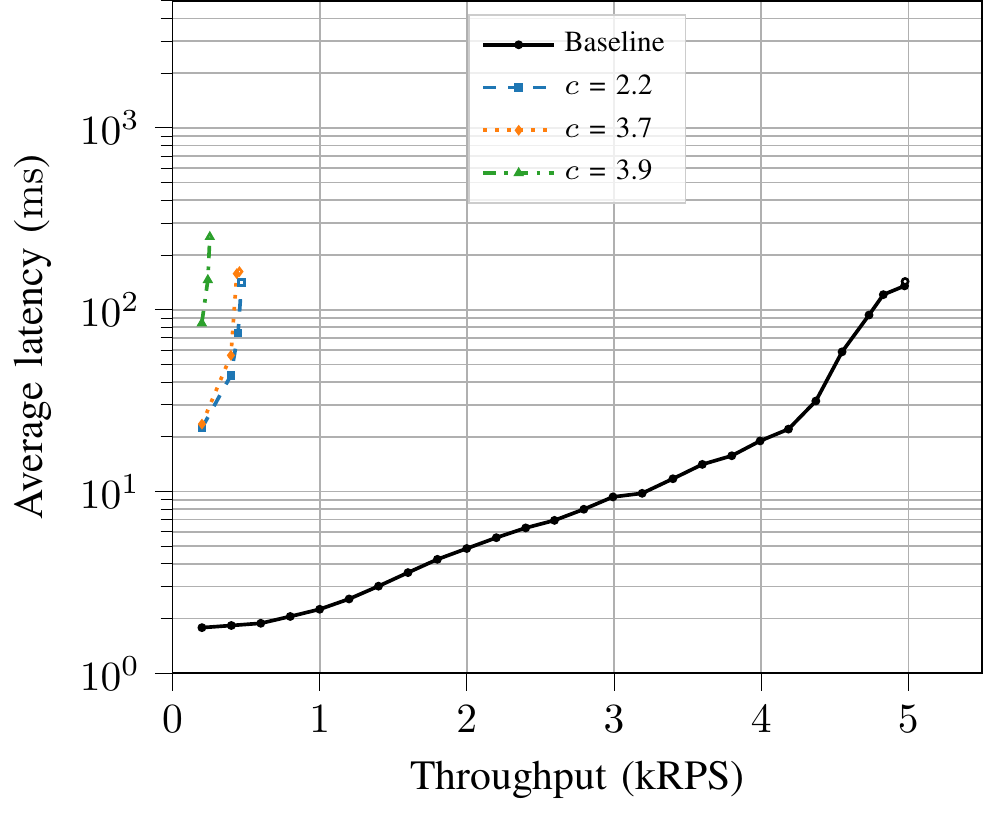}}
      \label{eval:fig:throughput:movie}
  }
  \caption{Throughput results for concurrent workloads. The hollow marker on each curve shows the measurement at the sending rate where the evaluation stopped.}
  \label{eval:fig:throughput}
\end{figure*}

Then, for each \bandwidthOverheadBound value selected in
\cref{eval:fig:i_inf_invocation_latency}, we measured its latency and
throughput in the same way. \cref{eval:fig:throughput} presents the results.
We take the highest measured throughput, \ie, the rightmost point of
each curve, as the \textit{maximum throughput}.

Before saturation, the throughput grows with the sending rate while the
average latency increases gradually.
As the sending rate approaches the system's capacity, invocations start to
queue, causing the throughput to plateau or even decrease while
the latency increases sharply.
This explains the bend-back of some curves at their saturation points.

Without \sysName, the three applications achieved maximum
throughputs of 9.76 kRPS for hotel reservation, 6.87 kRPS
for social network, and 4.98 kRPS for movie review.

Enabling \sysName shifts the saturation knee toward lower throughputs,
and this shift generally becomes larger as \bandwidthOverheadBound
increases and \mutInfoInf decreases. Larger cover workflows require
the middleware to process more dummy envelopes and thus consume
more computational and network resources. Concurrent workloads amplify
this effect as more invocations need to compete for these resources.
As a result, as \bandwidthOverheadBound increases, the throughput
begins to plateau at a lower offered load and the latency at maximum throughput
point increases more sharply.

Consider the smallest \bandwidthOverheadBound value where $\mutInfoInf$ is at most $2~\bits$ as a representative security--performance
trade-off point. This corresponds to
$\bandwidthOverheadBound=3.1$ for hotel reservation,
$\bandwidthOverheadBound=3.7$ for social network, and
$\bandwidthOverheadBound=3.7$ for movie review.
These configurations reduce the original workflows to three or four covers
and achieve reduction factors of $43\times$, $20.25\times$,
and $56.25\times$, respectively. Their maximum throughputs are
1.23, 2.09, and 0.45~kRPS, retaining 12.6\%, 30.4\%, and 9.1\% of their
respective baselines.
The significant privacy improvement justifies the throughput reduction,
suggesting that \sysName achieves a reasonable trade-off between
privacy and throughput under heavy concurrent workloads.
\cref{sec:eval:overhead_breakdown} breaks the throughput overhead down into the
costs of the runtime components, and \cref{sec:eval:core_scaling} shows how
the throughput scales with the number of CPU cores.

\section{Discussion}
\label{sec:discussion}

\subsubsection*{Closed-world setting}
\sysName assumes that every invocation induces an original workflow
in \dagrSet. Since \dagrSet is
constructed from collected traces, an invocation may induce a workflow
not in \dagrSet, \eg, due to a rare combination of concurrent branches
and cache hits or misses. \sysName provides
no privacy guarantee for such invocations. Our runtime middleware
detects some of these unregistered workflows online. For example, an
actor that observes messages inconsistent with every workflow in
\dagrSet stops playing the cover workflow for the invocation. However,
online detection cannot be complete, as the deviation may be spread
over multiple actors, each of which still observes messages consistent
with some workflow in \dagrSet.

Nonetheless, all unregistered workflows can be identified offline. Production
microservice systems routinely trace a sample of invocations: Dapper
sampled one in every 1,024 requests~\cite{google2010dapper}, and Alibaba samples
call graphs based on trace IDs~\cite{luo2021characterizing}, with its released
traces sampled at a rate of 0.5\%~\cite{alibaba2021trace}.
By comparing the sampled traces with \dagrSet, developers can identify
unregistered workflows, add them to \dagrSet, and regenerate the cover
workflows, as we did when constructing \dagrSet (\cref{sec:eval:setup}).
As observed in Dapper, even with low sampling rates, ``the vast
majority of events of interest were still very likely to appear often
enough to be captured''~\cite[Section~4.4]{google2010dapper}. The more frequently an
unregistered workflow occurs, the more likely it is to be sampled and
thus registered soon; one that escapes sampling for long must be rare
and thus affects only a small fraction of invocations.

In our evaluation, after the iterative
expansion of \dagrSet, the unregistered workflow rates in the final
rounds were at most $0.25\%$, $0.1\%$, and $0.3\%$ for the three
applications, suggesting that the closed-world setting is
reasonable in practice.

\subsubsection*{Client-side interactions}
Our threat model considers only the internal communication of the
application and excludes its interactions with external clients
(\cref{sec:problem}). Including clients in workflows would require
them to play cover workflows, \eg, by sending
dummy requests and padding their messages. This would in turn require
modifying client-side software, such as browsers and
third-party SDKs, which is typically beyond the control of application
developers. \sysName requires no modifications to the
application or its clients and thus can be deployed more easily.

Moreover, protecting the point-to-point link between
a client and the application is orthogonal to our work and can be
addressed by existing traffic-shaping techniques
(\eg,~\cite{wright2009morphing, sabzi2024netshaper}; see
\cref{sec:related}).

\subsubsection*{Black-box protection}
\sysName treats the application as a black box. It is unaware of how
secrets, \eg, invocation arguments, map to original workflows.
Determining this mapping would require white-box analysis of the
application, \eg, annotating sensitive variables and tracking how they
affect communication. Moreover, a defense based on such analysis would
protect only the secrets it identifies.
However, since the adversary possesses
the application software, it may correlate workflows with private
information in ways that are difficult to anticipate.
\sysName therefore protects the original workflow itself. Since the
cover workflow, including its processing delays, is determined solely
by the original workflow, any secret \secretRandVar, \ie, any
information the adversary may be interested in, satisfies the Markov
chain \secretRandVar--\dagrRandVar--\coverDagrRandVar. Maximal leakage
bounds the adversary's guessing advantage for all such \secretRandVar
simultaneously, regardless of the prior distribution of \secretRandVar
or how \secretRandVar relates to the original
workflows~\cite[Definition 1]{issa2020operational}.
In other words, no matter how secrets are mapped to original
workflows, the adversary can tell apart at most \nmbrCoverDagrs
groups of secrets (one per cover workflow), instead of up to
\nmbrDagrs groups (one per original workflow).
\section{Conclusion}
\label{sec:conclusion}

Microservice architectures expose traffic patterns
to a network observer that would typically be invisible in monolithic
service implementations.  These workflow outlines, or patterns, can
divulge sensitive information about the invocations that induced them.
\sysName is a framework for mitigating this leakage while controlling
the overheads of doing so.  \sysName pads multiple workflows into a
``cover workflow,'' and ensures that a network attacker observes only
the cover when one of these original workflows is executed.  \sysName
constructs cover workflows to minimize their maximum leakage, subject
to a message-overhead constraint, by partitioning the original
workflows and forming a cover workflow for each block of the
partition.  Our experiments with DeathStarBench services show that
\sysName mitigates leakage effectively with moderate overhead.

\appendices
\section{Proofs of \dmmAlgo Algorithm Properties}
\label{sec:algo:proofs}

\begin{prop}
  \label{prop:upper_bound}
  For a set $\dagrSet = \{\dagr[\dagrIdx]\}_{\dagrIdx \in
    \nats[\nmbrDagrs]}$ of original workflows, if
  $\coverDagr \gets \dmmAlgo(\dagrSet)$ then
  \(
  \setSize{\vertices{\coverDagr}}
  \le \nmbrDagrs \setSize{\vertices{\optCoverDagr}}
  \)
  where \optCoverDagr is the graph with the fewest vertices that
  contains each $\dagr[\dagrIdx] \in \dagrSet$ as a subgraph.
\end{prop}
\begin{proof}
First, $\setSize{\vertices{\optCoverDagr}} \ge
\max_{\dagr[\dagrIdx]\in\dagrSet}
\setSize{\vertices{\dagr[\dagrIdx]}}$ since each vertex in the
original workflow with the most vertices must be included in
\optCoverDagr.  Second, $\setSize{\vertices{\coverDagr}} \le
\nmbrDagrs \max_{\dagr[\dagrIdx]\in\dagrSet}
\setSize{\vertices{\dagr[\dagrIdx]}}$ since there are
$\sum_{\dagr[\dagrIdx]\in\dagrSet}
\setSize{\vertices{\dagr[\dagrIdx]}} \le \nmbrDagrs
\max_{\dagr[\dagrIdx]\in\dagrSet}
\setSize{\vertices{\dagr[\dagrIdx]}}$ vertices in total and \dmmAlgo
will not include the same vertex more than once in \coverDagr.  So,
\[
\frac{\setSize{\vertices{\coverDagr}}}{\setSize{\vertices{\optCoverDagr}}}
\le \frac{\nmbrDagrs \max_{\dagr[\dagrIdx]\in\dagrSet} \setSize{\vertices{\dagr[\dagrIdx]}}}{\max_{\dagr[\dagrIdx]\in\dagrSet} \setSize{\vertices{\dagr[\dagrIdx]}}}
= \nmbrDagrs
\]
\end{proof}

\begin{prop}
\label{prop:dag_mm_properties}
The output of \cref{algo:dag-mm} satisfies \propertyRef{property:cover_srcs_same_sender}--\propertyRef{property:cover_size_geq_original_size}.
\end{prop}
\begin{proof}

\propertyRef{property:cover_srcs_same_sender}.
Following the premise, we have:
$\forall \dagr, \dagrAlt \in \dagrSet:
\vertexSender{\source{\dagr}} = \vertexSender{\source{\dagrAlt}}$.
Also, for every original workflow \dagr, there is only one source vertex
$\source{\dagr}$ and
$\vertexSender{\source{\dagr}} \neq \vertexReceiver{\source{\dagr}}$
(see \cref{sec:problem}).
Then, per the behavior of merging source vertices in \dmmAlgo
(\ref{algo:dag-mm:makeCover-srcs}),
\propertyRef{property:cover_srcs_same_sender} is satisfied.

\propertyRef{property:edge_def}.
\cref{sec:problem} specifies that for every original workflow
\dagr and every edge \edge in \edges{\dagr}, either
$\vertexSender{\edgeFrom{\edge}} = \vertexSender{\edgeTo{\edge}}$ or
$\vertexReceiver{\edgeFrom{\edge}} = \vertexSender{\edgeTo{\edge}}$ holds.
When \dmmAlgo produces a cover workflow \coverDagr, for every
edge \coverEdge in \edges{\coverDagr} (let
$\edgeFrom{\coverEdge} = \coverVertex$ and
$\edgeTo{\coverEdge} = \coverVertexAlt$), there must exist some original
workflow \dagr[\dagrIdx] covered by \coverDagr such that
$\exists \edge \in \edges{\dagr[\dagrIdx]}: \edgeFrom{\edge} = \vertexCoversFn{\coverVertex}[\dagrIdx] \wedge \edgeTo{\edge} = \vertexCoversFn{\coverVertexAlt}[\dagrIdx]$
due to the edge adding behavior of \dmmAlgo
(\ref{algo:dag-mm:inbound-edges}--\ref{algo:dag-mm:edges-to-add},
and \ref{algo:dag-mm:add-edges}--\ref{algo:dag-mm:add-edge}).
Consequently, \coverDagrSet satisfies \propertyRef{property:edge_def}.

\propertyRef{property:cover_verts}.
In \dmmAlgo, each vertex \vertex in original workflows is processed once and
assigned to exactly one vertex \coverVertex in the cover workflow
(\ref{algo:dag-mm:isCoveredBy}). Since \vertex is processed once, there will
not be multiple vertices in the cover workflow covering \vertex. Moreover,
\coverVertex is created with type \pluralityChar
(\ref{algo:dag-mm:newVertex}), and only vertices of this type are selected to
be covered by it (\ref{algo:dag-mm:choose-vertex}--\ref{algo:dag-mm:select-vertex-loop-set-selectedVerts}). So,
\propertyRef{property:cover_verts} is satisfied.

\propertyRef{property:cover_edges}.
Per the edge adding behavior of \dmmAlgo (\ref{algo:dag-mm:inbound-edges}--\ref{algo:dag-mm:edges-to-add}, and \ref{algo:dag-mm:add-edges}--\ref{algo:dag-mm:add-edge}), this property holds trivially in both directions.

\propertyRef{property:isom_verts_have_same_cover_vert}.
If $\inducedDagr{\dagr[\dagrIdx]}{\dagrBefore{\vertex}} \dagrIsom \inducedDagr{\dagr[\dagrIdxAlt]}{\dagrBefore{\vertexAlt}}$ holds, then
$\getIsomVerts[\vertex][\dagrIdxAlt] = \vertexAlt$ and
$\getIsomVerts[\vertexAlt][\dagrIdx] = \vertex$ hold per the
definition of \getIsomVerts.
Following the vertex selection behavior in \ref{algo:dag-mm:select-vertex-init}--\ref{algo:dag-mm:select-vertex-loop-set-selectedVerts},
\vertex and \vertexAlt will always be selected together and merged
into the same cover vertex.
As such, \propertyRef{property:isom_verts_have_same_cover_vert} holds.

\propertyRef{property:cover_stun_geq_original_stun}.
This property holds trivially as \dmmAlgo always calculates the processing
delay of an edge \coverEdge in \coverDagr to be the maximum processing delay
of all edges in the original workflow that correspond to \coverEdge, as shown
in \ref{algo:dag-mm:set-stun} and \ref{algo:dag-mm:newEdge}.

\propertyRef{property:cover_size_geq_original_size}.
For every vertex \coverVertex in \coverDagr, its size is initialized to 0
(\ref{algo:dag-mm:newVertex}) and subsequently updated
to the maximum size among all original-workflow vertices it covers
(\ref{algo:dag-mm:set-vertex-size}).
Consequently, \propertyRef{property:cover_size_geq_original_size} holds.

\end{proof}
\section{Runtime Algorithm Proof}
\label{sec:runtime:proof_appendix}

\subsection{Correctness Properties}
\label{sec:runtime:proof}

In this subsection, we discuss the correctness of the runtime algorithm.
Let \envelopeSet be the set of envelopes sent on the network with
identifier $\envInvID{\envelope} = \invIDVal$ following the
application invocation, assigned identifier \invIDVal, of original
workflow \dagr[\dagrIdx]. Intuitively, if \dagr[\dagrIdx] is being
executed without the intervention of the runtime algorithm, then there
is a bijection \msgExplFn from sent messages to \vertices{\dagr[\dagrIdx]},
and we prove this in \cref{lemma:msgExplFn_is_bijection}.
Moreover, we say that a function $\envExplFn:
\envelopeSet \rightarrow
\vertices{\coverDagr[\coverDagrFn[\dagrIdx]]}$ is \textit{admissible}
if for every $\envelope \in \envelopeSet$,
$\vertexSender{\envExplFn[\envelope]} = \envSrc{\envelope}$ and
$\vertexReceiver{\envExplFn[\envelope]} = \envDest{\envelope}$.
Then, correctness requires that there be an admissible
function \envExplFn satisfying:
\begin{itemize}
\item \textbf{Cover correctness.} \envExplFn is a bijection such that
  for any two distinct envelopes $\envelope, \envelopeAlt \in
  \envelopeSet$, if $\envExplFn[\envelope] \in
  \dagrBefore{\envExplFn[\envelopeAlt]}$ then \envelope appears on the
  network before \envelopeAlt.

\item \textbf{Invocation correctness.}
  If $\envAppData{\envelope} \neq \bot$, then $\envAppData{\envelope} \in
  \domain{\msgExplFn}$. Also, for each $\msg \in \domain{\msgExplFn}$, there
  is an envelope \envelope such that $\envAppData{\envelope} = \msg$.

  \item \textbf{Timing correctness.}
  For all \dagr[\dagrIdxAlt] covered by \coverDagr[\coverDagrFn[\dagrIdx]]
  (\ie, \coverDagrFn[\dagrIdxAlt] = \coverDagrFn[\dagrIdx]), all
  $\edge \in \edges{\dagr[\dagrIdxAlt]}$, then
  $\edgeStun{\edge} \leq \edgeStun{\coverEdge}$ should hold, where
  \coverEdge is the edge in \coverDagr[\coverDagrFn[\dagrIdx]] that corresponds to \edge (\ie, \edgeFrom{\coverEdge} = \vertexCoveredBy{\edgeFrom{\edge}} and \edgeTo{\coverEdge} = \vertexCoveredBy{\edgeTo{\edge}}).
  Also, for any two distinct envelopes
  $\envelope, \envelopeAlt \in \envelopeSet$ such that there is an edge
  \coverEdge from \envExplFn[\envelope] to \envExplFn[\envelopeAlt], the
  following should hold:
  if $\vertexSender{\envExplFn[\envelope]} =
  \vertexSender{\envExplFn[\envelopeAlt]}$, then
  $\sendTimeOfEnvelope{\envelopeAlt} - \sendTimeOfEnvelope{\envelope} \geq
  \edgeStun{\coverEdge}$;
  and if $\vertexReceiver{\envExplFn[\envelope]} =
  \vertexSender{\envExplFn[\envelopeAlt]}$, then
  $\sendTimeOfEnvelope{\envelopeAlt} - \recvTimeOfEnvelope{\envelope} \geq
  \edgeStun{\coverEdge}$.

  \item \textbf{Padding correctness.}
  For all \dagr[\dagrIdxAlt] covered by \coverDagr[\coverDagrFn[\dagrIdx]]
  (\ie, \coverDagrFn[\dagrIdxAlt] = \coverDagrFn[\dagrIdx]), all
  $\vertex \in \vertices{\dagr[\dagrIdxAlt]}$,
  $\vertexSize{\vertex} \leq \vertexSize{\coverVertex}$ should hold, where
  \coverVertex is the vertex in \coverDagr[\coverDagrFn[\dagrIdx]] that corresponds to \vertex (\ie, \vertexCoveredBy{\vertex} = \coverVertex).
  Also, for every sent envelope $\envelope \in \envelopeSet$, the combined size of
  \envAppData{\envelope} and \envPadding{\envelope} should be equal to
  \vertexSize{\envExplFn[\envelope]}.
\end{itemize}

In our runtime algorithm, for each sent envelope \envelope in
\envelopeSet, we define $\envExplFn[\envelope]$ as follows: if
$\coverDagrFn[\dagrIdx] \in \domain{\envCoverDagrFn{\envelope}}$, then let
$\envExplFn[\envelope] = \envCoverDagrFn{\envelope}[\coverDagrFn[\dagrIdx]]$;
if $\coverDagrFn[\dagrIdx] \notin \domain{\envCoverDagrFn{\envelope}}$ and
$\dagrIdx \in \domain{\envDagrFn{\envelope}}$, then let
$\envExplFn[\envelope] = \vertexCoveredBy{\envDagrFn{\envelope}[\dagrIdx]}$;
otherwise \envExplFn is undefined for \envelope. Per this definition,
\envExplFn is a partial function from \envelopeSet to
\vertices{\coverDagr[\coverDagrFn[\dagrIdx]]}.

We prove that \envExplFn is a total function
(\cref{lemma:envExplFn_total}) and a bijection
(\cref{lemma:envExplFn_injective,lemma:envExplFn_surjective}) in
\cref{sec:runtime:proof_appendix}.  In the proofs, we assume the
network is reliable, \ie, any sent envelope will eventually be
delivered to the middleware on the receiver actor.  Also, we assume
that middleware and actors will eventually process any pending
envelopes and inbox messages, and such processing will complete in
finite time.

\subsection{Proofs}
For $\coverDagrIdx \neq \coverDagrIdxAlt$, we say that $\coverVertex \in
\vertices{\coverDagr[\coverDagrIdx]}$ and $\coverVertexAlt \in
\vertices{\coverDagr[\coverDagrIdxAlt]}$ are \textit{counterparts} if there are
$\vertex \in \vertices{\dagr[\dagrIdx]}$ and $\vertexAlt \in
\vertices{\dagr[\dagrIdxAlt]}$ such that $\coverDagrFn[\dagrIdx] =
\coverDagrIdx$, $\coverDagrFn[\dagrIdxAlt] = \coverDagrIdxAlt$,
$\vertexCoveredBy{\vertex} = \coverVertex$, $\vertexCoveredBy{\vertexAlt} =
\coverVertexAlt$, and $\inducedDagr{\dagr[\dagrIdx]}{\dagrBefore{\vertex}}
\dagrIsom \inducedDagr{\dagr[\dagrIdxAlt]}{\dagrBefore{\vertexAlt}}$.

\begin{lemma}
\label{lemma:counterparts}
Let $\coverVertex \in \vertices{\coverDagr[\coverDagrIdx]}$ and
$\coverVertexAlt \in \vertices{\coverDagr[\coverDagrIdxAlt]}$ be counterparts.
\begin{enumerate}[label=(\alph*), ref=(\alph*)]
\item \label{lemma:counterparts:prefix}
  $\inducedDagr{\coverDagr[\coverDagrIdx]}{\dagrBefore{\coverVertex}}
  \dagrIsom
  \inducedDagr{\coverDagr[\coverDagrIdxAlt]}{\dagrBefore{\coverVertexAlt}}$, and
  each vertex in these subgraphs has at most one predecessor.  Moreover, any
  $\vertex \in \vertices{\dagr[\dagrIdx]}$ with $\vertexCoveredBy{\vertex} =
  \coverVertex$ satisfies
  $\inducedDagr{\dagr[\dagrIdx]}{\dagrBefore{\vertex}} \dagrIsom
  \inducedDagr{\coverDagr[\coverDagrIdx]}{\dagrBefore{\coverVertex}}$.
\item \label{lemma:counterparts:unique}
  \coverVertexAlt is the only counterpart of \coverVertex in
  \coverDagr[\coverDagrIdxAlt].
\item \label{lemma:counterparts:preds}
  If \coverVertex has a predecessor, then \coverVertex and \coverVertexAlt
  have exactly one predecessor each, and these predecessors are counterparts.
\item \label{lemma:counterparts:succs}
  If $\coverVertex \in \afterDecVertices{\coverDagr[\coverDagrIdx]}$, then
  $\coverVertexAlt \in \afterDecVertices{\coverDagr[\coverDagrIdxAlt]}$,
  $\inducedDagr{\coverDagr[\coverDagrIdx]}{\dagrAfter{\coverVertex}} \dagrIsom
  \inducedDagr{\coverDagr[\coverDagrIdxAlt]}{\dagrAfter{\coverVertexAlt}}$, and
  every successor of \coverVertex has a counterpart that is a successor of
  \coverVertexAlt.
\end{enumerate}
\end{lemma}

\begin{proof}
Let $\vertex \in \vertices{\dagr[\dagrIdx]}$ and $\vertexAlt \in
\vertices{\dagr[\dagrIdxAlt]}$ be the vertices
in the definition of counterparts.

\ref{lemma:counterparts:prefix} The first claim is
\propertyEqnRef{eqn:covers_no_strict_subset}, since
each vertex of an original workflow has at most one predecessor.  In
particular, \inducedDagr{\coverDagr[\coverDagrIdx]}{\dagrBefore{\coverVertex}}
is a path.  Now let \vertex be any vertex as in the second claim.  By
\propertyRef{property:cover_srcs_same_sender},
\propertyRef{property:cover_verts}, and
\propertyRef{property:cover_edges}, taking
each vertex to the cover vertex covering it maps the path
\inducedDagr{\dagr[\dagrIdx]}{\dagrBefore{\vertex}} one-to-one, preserving types
and edges, to a path from a source of \coverDagr[\coverDagrIdx] to
\coverVertex.  The only such path is
\inducedDagr{\coverDagr[\coverDagrIdx]}{\dagrBefore{\coverVertex}} itself.

\ref{lemma:counterparts:unique} Let $\coverVertexAltAlt \in
\vertices{\coverDagr[\coverDagrIdxAlt]}$ also be a counterpart of \coverVertex.
By~\ref{lemma:counterparts:prefix}, all original vertices covered by
\coverVertex, \coverVertexAlt, or \coverVertexAltAlt have isomorphic induced
subgraphs leading up to them.  So $\coverVertexAlt = \coverVertexAltAlt$ by
\propertyRef{property:isom_verts_have_same_cover_vert}.

\ref{lemma:counterparts:preds} By~\ref{lemma:counterparts:prefix},
both vertices have exactly one predecessor.  By
\propertyRef{property:cover_edges}, these are the vertices covering the
predecessors of \vertex and of \vertexAlt, and the subgraphs leading up to
these two original vertices are isomorphic because those leading up to
\vertex and \vertexAlt are. As such, the predecessors are counterparts.

\ref{lemma:counterparts:succs} By definition, whether an original vertex is
deciding depends only on the
isomorphism class of the induced subgraph leading up to it.  So
by~\ref{lemma:counterparts:prefix}, if two cover vertices are counterparts,
then either both or none of them are deciding.
Since $\coverVertex \in \afterDecVertices{\coverDagr[\coverDagrIdx]}$, there is
a deciding $\coverVertex[1] \in \dagrBefore{\coverVertex}$, and
by~\ref{lemma:counterparts:preds} it has a counterpart $\coverVertexAlt[1] \in
\dagrBefore{\coverVertexAlt}$, which is deciding as well.
Hence $\coverVertexAlt \in
\afterDecVertices{\coverDagr[\coverDagrIdxAlt]}$.
By the definition of deciding vertices, there is an isomorphism \isomVertFn
from \inducedDagr{\coverDagr[\coverDagrIdx]}{\dagrAfter{\coverVertex[1]}} to
\inducedDagr{\coverDagr[\coverDagrIdxAlt]}{\dagrAfter{\coverVertexAlt[1]}}.  The
definition does not say which vertex \isomVertFn maps \coverVertex to, so we
first show that \isomVertFn maps every vertex to its counterpart, \ie,
\coverVertex[2] and \isomVertFn[{\coverVertex[2]}] are counterparts
for every $\coverVertex[2] \in \dagrAfter{\coverVertex[1]}$.  This holds for
\coverVertex[1] since \coverVertex[1] and \coverVertexAlt[1] are the only
vertices without predecessors in the two subgraphs (\ie,
$\isomVertFn[{\coverVertex[1]}] = \coverVertexAlt[1]$) and they are
counterparts.  Suppose that it holds for
\coverVertex[2], and let \coverVertex[3] be a successor of \coverVertex[2].
Then \isomVertFn[{\coverVertex[3]}] is a successor of
\isomVertFn[{\coverVertex[2]}] with the same type as \coverVertex[3].  By
\propertyRef{property:cover_edges}, the edge from \coverVertex[2] to
\coverVertex[3] is the image of an edge from \vertex[2] to \vertex[3] in some
original workflow, and the edge from \isomVertFn[{\coverVertex[2]}] to
\isomVertFn[{\coverVertex[3]}] is the image of an edge from \vertexAlt[2] to
\vertexAlt[3].  By~\ref{lemma:counterparts:prefix}, which applies to any
original vertices covered by \coverVertex[2] and
\isomVertFn[{\coverVertex[2]}], the subgraphs leading up to \vertex[2] and
\vertexAlt[2] are isomorphic.
Since \vertex[3] and \vertexAlt[3] have the same type
(\propertyRef{property:cover_verts}) and no other predecessors, the subgraphs
leading up to them are isomorphic as well.  So \coverVertex[3] and
\isomVertFn[{\coverVertex[3]}] are counterparts.
As $\coverVertex \in \dagrAfter{\coverVertex[1]}$, we get
$\isomVertFn[\coverVertex] = \coverVertexAlt$
by~\ref{lemma:counterparts:unique}.  Restricting \isomVertFn
to \dagrAfter{\coverVertex} yields the remaining claims.
\end{proof}

\begin{lemma}
\label{lemma:message_envelopes}
When an original workflow \dagr[\dagrIdx] is being executed, let \envelope
be the envelope created by \onProduceAlgo for the message corresponding to
$\vertex \in \vertices{\dagr[\dagrIdx]}$, and let $\coverVertex =
\vertexCoveredBy{\vertex}$.
\begin{enumerate}[label=(\alph*), ref=(\alph*)]
\item \label{lemma:message_envelopes:oflow}
  For every $\dagrIdxAlt \in \domain{\envDagrFn{\envelope}}$, the vertex
  \vertexCoveredBy{\envDagrFn{\envelope}[\dagrIdxAlt]} is \coverVertex if
  $\coverDagrFn[\dagrIdxAlt] = \coverDagrFn[\dagrIdx]$, and a counterpart of
  \coverVertex otherwise.  Moreover, every counterpart of \coverVertex is
  \vertexCoveredBy{\envDagrFn{\envelope}[\dagrIdxAlt]} for some $\dagrIdxAlt \in
  \domain{\envDagrFn{\envelope}}$.
\item \label{lemma:message_envelopes:cflow}
  If $\coverVertex \in
  \beforeDecVertices{\coverDagr[\coverDagrFn[\dagrIdx]]}$, then
  $\domain{\envCoverDagrFn{\envelope}} = \emptyset$ after
  line~\ref{algo:onProduce:envCoverDagrFn}.  Otherwise,
  $\envCoverDagrFn{\envelope}[\coverDagrFn[\dagrIdx]] = \coverVertex$, and for
  every other \coverDagrIdxAlt, \envCoverDagrFn{\envelope}[\coverDagrIdxAlt] is
  the counterpart of \coverVertex in \coverDagr[\coverDagrIdxAlt] if there is
  one, and $\bot$ otherwise.
\end{enumerate}
\end{lemma}

\begin{proof}
\ref{lemma:message_envelopes:oflow}
Lines~\ref{algo:onProduce:envDagrPred}--\ref{algo:onProduce:envDagrFn}
are executed for \envelope and for the envelopes of the messages preceding it.
So, \domain{\envDagrFn{\envelope}} consists of all \dagrIdxAlt such that some
$\vertexAlt \in \vertices{\dagr[\dagrIdxAlt]}$ satisfies
$\inducedDagr{\dagr[\dagrIdx]}{\dagrBefore{\vertex}} \dagrIsom
\inducedDagr{\dagr[\dagrIdxAlt]}{\dagrBefore{\vertexAlt}}$, and
$\envDagrFn{\envelope}[\dagrIdxAlt] = \vertexAlt$.  If
$\coverDagrFn[\dagrIdxAlt] = \coverDagrFn[\dagrIdx]$, then
$\vertexCoveredBy{\vertexAlt} = \coverVertex$ by
\propertyRef{property:isom_verts_have_same_cover_vert}; otherwise,
\vertexCoveredBy{\vertexAlt} is a counterpart of \coverVertex by definition.
Conversely, by \cref{lemma:counterparts}\ref{lemma:counterparts:prefix},
any counterpart of \coverVertex covers such a vertex \vertexAlt, \ie,
\envDagrFn{\envelope}[\dagrIdxAlt].

\ref{lemma:message_envelopes:cflow} By lines~
\ref{algo:onProduce:envCoverDagrPred}--\ref{algo:onProduce:envCoverDagrFn},
if the second clause in the definition of
\decidingPred{\vertex} holds, then \envCoverDagrFn{\envelope} contains
$(\coverDagrFn[\dagrIdxAlt],
\vertexCoveredBy{\envDagrFn{\envelope}[\dagrIdxAlt]})$ for all $\dagrIdxAlt \in
\domain{\envDagrFn{\envelope}}$; otherwise,
$\domain{\envCoverDagrFn{\envelope}} = \emptyset$.

First, suppose that
$\coverVertex \in \beforeDecVertices{\coverDagr[\coverDagrFn[\dagrIdx]]}$.
If the clause hold, then some vertex in \dagrBefore{\vertex}
would be deciding, and by \propertyRef{property:cover_edges},
\coverVertex would be in
\afterDecVertices{\coverDagr[\coverDagrFn[\dagrIdx]]},
leading to a contradiction.  So the
clause does not hold, and $\domain{\envCoverDagrFn{\envelope}} = \emptyset$.

Now suppose that $\coverVertex \in
\afterDecVertices{\coverDagr[\coverDagrFn[\dagrIdx]]}$.
By~\ref{lemma:message_envelopes:oflow}, each
\vertexCoveredBy{\envDagrFn{\envelope}[\dagrIdxAlt]} is \coverVertex or a
counterpart of \coverVertex, so the clause holds by
\cref{lemma:counterparts}\ref{lemma:counterparts:succs}.
By~\ref{lemma:message_envelopes:oflow}, \envCoverDagrFn{\envelope} thus contains
\coverVertex and all counterparts of \coverVertex, and by
\cref{lemma:counterparts}\ref{lemma:counterparts:unique}, there is at most one
counterpart in each other cover workflow.
\end{proof}

\begin{prop}
  \label{prop:cover_not_ambiguous}
  For any two different cover workflows
  \coverDagr[\coverDagrIdx] and \coverDagr[\coverDagrIdxAlt] in \coverDagrSet
  and any vertices $\coverVertex \in \vertices{\coverDagr[\coverDagrIdx]}$ and
  $\coverVertexAlt \in \vertices{\coverDagr[\coverDagrIdxAlt]}$,
  satisfying \cref{eqn:covers_no_strict_subset} eliminates this
  ambiguous case:
  \begin{align*}
  &\exists \envelope \in \text{\upshape \pendingPool}: \coverDagrIdx, \coverDagrIdxAlt \in \text{\upshape \domain{\envCoverDagrFn{\envelope}}} \ \wedge
  \\
  & \seenPredecessors{\envCoverDagrFn{\envelope}[\coverDagrIdx]} \subset \seenPredecessors{\envCoverDagrFn{\envelope}[\coverDagrIdxAlt]}
  \end{align*}
\end{prop}
\begin{proof}
Let $\coverVertex = \envCoverDagrFn{\envelope}[\coverDagrIdx]$ and
$\coverVertexAlt = \envCoverDagrFn{\envelope}[\coverDagrIdxAlt]$.  Since
$\envelope \in \pendingPool$, \envelope was created by \onProduceAlgo with a
nonempty set of predecessor envelopes
(line~\ref{algo:onProduce:add-non-src-to-pending}).  By
line~\ref{algo:onProduce:envCoverDagrFn}, there are $\dagrIdx, \dagrIdxAlt \in
\domain{\envDagrFn{\envelope}}$ such that \coverVertex and \coverVertexAlt cover
\envDagrFn{\envelope}[\dagrIdx] and \envDagrFn{\envelope}[\dagrIdxAlt], and by
lines~\ref{algo:onProduce:envDagrPred}--\ref{algo:onProduce:envDagrFn} the
subgraphs leading up to these two vertices are isomorphic.  So \coverVertex and
\coverVertexAlt are counterparts, and by
\cref{lemma:counterparts}\ref{lemma:counterparts:preds}
each of them has exactly one
predecessor.  Thus \seenPredecessors{\coverVertex} and
\seenPredecessors{\coverVertexAlt} contain exactly one envelope each if they are
not $\bot$, and neither can be a strict subset of the other.
\end{proof}

\begin{lemma}
\label{lemma:msgExplFn_is_bijection}
When an original workflow \dagr[\dagrIdx] is being executed without
the intervention of the runtime algorithm, there is a bijection
\msgExplFn from sent messages to \vertices{\dagr[\dagrIdx]}.
\end{lemma}
\begin{proof}
Let \msg denote the first message produced when the actor processes the
invocation (there is only one source vertex in \dagr[\dagrIdx]).
It is \dagr[\dagrIdx] being executed, so
the sender and receiver of \msg must be those prescribed by
\vertexType{\source{\dagr[\dagrIdx]}}.
So, $\msgExplFn[\msg] = \source{\dagr[\dagrIdx]}$.
Let \vertexSet be the vertex set containing only \source{\dagr[\dagrIdx]},
and let \msgSet be the message set containing only \msg. Obviously,
\msgExplFn is a bijection from \msgSet to \vertexSet.

Consider a message $\msgAlt \notin \msgSet$ whose predecessor message (see
\cref{sec:runtime:terms:middleware}) is in \msgSet.
The vertex corresponding to the predecessor message of \msgAlt is in \vertexSet.
As \dagr[\dagrIdx] captures the causal dependencies among messages, there
must be a vertex \vertexAlt in
$\vertices{\dagr[\dagrIdx]} \setminus \vertexSet$ such that all its
predecessors are in \vertexSet and $\vertexType{\vertexAlt}$
prescribes the sender and receiver of \msgAlt.
The original workflow specification in \cref{sec:problem} ensures
that there is only one such vertex \vertexAlt.
So, \msgExplFn[\msgAlt] = \vertexAlt.
Let $\vertexSet \gets \vertexSet \cup \{\vertexAlt\}$ and
$\msgSet \gets \msgSet \cup \{\msgAlt\}$, the property that \msgExplFn is
a bijection from \msgSet to \vertexSet still holds.

By repeating the above process, we can eventually add all vertices in
\vertices{\dagr[\dagrIdx]} to \vertexSet, and all messages sent during
the execution to \msgSet. Thus, \msgExplFn is a bijection from sent
messages to \vertices{\dagr[\dagrIdx]}.
\end{proof}

\begin{lemma}
\label{lemma:safety:oflow}
When an original workflow \dagr[\dagrIdx] is being executed, for a produced
message \msg such that
$\msgExplFn[\msg] \in \beforeDecVertices{\dagr[\dagrIdx]}$,
the middleware on \vertexSender{\msgExplFn[\msg]}
will create exactly one envelope \envelope
for it, let $\envAppData{\envelope}$ be \msg, correctly set
$\envDagrFn{\envelope}[\dagrIdx] = \msgExplFn[\msg]$,
$\envCoverDagrFn{\envelope}[\coverDagrIdx] = \bot$ for all
$\coverDagrIdx \in \nats[\nmbrCoverDagrs]$, and eventually sent \envelope.
Moreover, for every vertex
$\coverVertex \in \beforeDecVertices{\coverDagr[\coverDagrFn[\dagrIdx]]}$,
$\vertexCoversFn{\coverVertex}[\dagrIdx] \neq \bot$, and the middleware
will eventually send exactly one envelope \envelope such that
$\envDagrFn{\envelope}[\dagrIdx] = \vertexCoversFn{\coverVertex}[\dagrIdx]$.
\end{lemma}

\begin{proof}
\dagr[\dagrIdx] has only one source vertex.
If \decidingPred{\source{\dagr[\dagrIdx]}} is \boolTrue,
then $\beforeDecVertices{\dagr[\dagrIdx]} = \emptyset$ and the first part
of the lemma holds trivially.
Now consider the case where \source{\dagr[\dagrIdx]} is not a deciding vertex.
As shown in \cref{algo:onProduce}, when the actor processes
the invocation and produces the first message \msg[1]
($\msgExplFn[\msg[1]] = \source{\dagr[\dagrIdx]}$), the middleware will
create an envelope \envelope[1] for it, let $\envAppData{\envelope[1]}$ be
\msg[1], and correctly set
$\envDagrFn{\envelope[1]}[\dagrIdx] = \source{\dagr[\dagrIdx]}$ because it
will observe that the sender and receiver prescribed by
\vertexType{\source{\dagr[\dagrIdx]}} are the same as those of \msg[1].

Let $\vertexSet[1] = \{\source{\dagr[\dagrIdx]}\}$,
and let $\vertexSet[2] = \beforeDecVertices{\dagr[\dagrIdx]}$ (note that
$\vertexSet[1] \subseteq \vertexSet[2]$). Obviously, the lemma holds for
all vertices in \vertexSet[1].

Consider a vertex $\vertex \in \vertexSet[2] \setminus \vertexSet[1]$ that
satisfies: $\forall \vertexAlt \in \dagrPredecessors{\vertex}:
\vertexAlt \in \vertexSet[1]$. That is, predecessors of \vertex are
all in \vertexSet[1]. Since all envelopes carrying messages corresponding
to vertices in \vertexSet[1] will eventually be sent, the message \msg[2]
such that $\msgExplFn[\msg[2]] = \vertex$ will eventually be produced.
According to \cref{algo:onProduce}, when \msg[2] is produced,
the middleware on \vertexSender{\vertex} will create an
envelope \envelope[2] for it and let $\envAppData{\envelope[2]}$ be
\msg[2]. As predecessors of \vertex are all in
\vertexSet[1], whose envelopes have been correctly set, the middleware can
correctly set $\envDagrFn{\envelope[2]}[\dagrIdx] = \vertex$ following
line~\ref{algo:set-oflow} and put it into the \pendingPool.
Note that there is no ambiguity when setting \envDagrFn{\envelope[2]}[\dagrIdx]
using line~\ref{algo:set-oflow} because the original workflow specification in
\cref{sec:problem}
ensures that no vertex in \dagr[\dagrIdx] connects to two different
vertices of the same type (\ie, \vertex is the only option).
\envelope[2] is enabled immediately after being created as its enabling
condition has been satisfied, and moved to \readyPool for sending.
So, it will eventually be sent.

Now let $\vertexSet[1] \gets \vertexSet[1] \cup \{\vertex\}$, the
lemma still holds for all vertices in \vertexSet[1].
We can keep finding such vertices \vertex in
$\vertexSet[2] \setminus \vertexSet[1]$,
and repeat the above process until $\vertexSet[1] = \vertexSet[2]$.
In the above process, for every created envelope \envelope, the middleware
will set $\envCoverDagrFn{\envelope}[\coverDagrIdx] = \bot$ for all
$\coverDagrIdx \in \nats[\nmbrCoverDagrs]$ following line~\ref{algo:set-cflow-1}
because \envDagrFn{\envelope}[\dagrIdx] is in
\beforeDecVertices{\dagr[\dagrIdx]}.

For the second part of the lemma, consider any vertex
$\coverVertex \in \beforeDecVertices{\coverDagr[\coverDagrFn[\dagrIdx]]}$.
By \propertyEqnRef{inv:ori_eq_cover_before_dec_vert},
$\vertex = \vertexCoversFn{\coverVertex}[\dagrIdx] \neq \bot$.
Moreover, $\vertex \in \beforeDecVertices{\dagr[\dagrIdx]}$; otherwise, there
is a deciding vertex $\vertexAlt \in \dagrBefore{\vertex}$, and by
\propertyRef{property:cover_edges} the deciding vertex
\vertexCoveredBy{\vertexAlt} can reach \coverVertex, contradicting
$\coverVertex \in \beforeDecVertices{\coverDagr[\coverDagrFn[\dagrIdx]]}$.
As such, by the first part, the middleware will eventually send exactly one
envelope \envelope such that $\envDagrFn{\envelope}[\dagrIdx] = \vertex$.
So, the lemma holds.
\end{proof}

\begin{lemma}
\label{lemma:safety:deciding_vertices}
When an original workflow \dagr[\dagrIdx] is being executed, for any
deciding vertex \coverVertex in \coverDagr[\coverDagrFn[\dagrIdx]], the
middleware on \vertexSender{\coverVertex} will eventually send
exactly one envelope \envelope such that
$\envCoverDagrFn{\envelope}[\coverDagrFn[\dagrIdx]] = \coverVertex$.
Also, both $\envAppData{\envelope} = \bot \iff \vertexCoversFn{\coverVertex}
  [\dagrIdx] = \bot$ and $\envAppData{\envelope} \neq \bot \iff
  \envDagrFn{\envelope}[\dagrIdx] = \msgExplFn[\envAppData{\envelope}]$ hold.
For every other \coverDagrIdxAlt, \envCoverDagrFn{\envelope}[\coverDagrIdxAlt]
is the counterpart of \coverVertex in \coverDagr[\coverDagrIdxAlt] if there is
one, and $\bot$ otherwise.
\end{lemma}

\begin{proof}
Consider the case where \source{\dagr} is a deciding vertex and the middleware
knows that there is only one possible cover workflow at workflow initiation
(\propertyEqnRef{inv:two_ori_srcs_are_deciding}).
According to \propertyEqnRef{inv:ori_src_dec},
if \decidingPred{\source{\dagr}} holds, then all vertices in
\sources{\coverDagr[\coverDagrFn[\dagrIdx]]} must be deciding vertices.
As described in \cref{algo:onProduce}, when the message \msg
corresponding to \source{\dagr} is produced
(\ie, $\msgExplFn[\msg] = \source{\dagr}$),
the middleware will create an envelope \envelope
for it, let $\envAppData{\envelope}$ be \msg, and correctly set
$\envDagrFn{\envelope}[\dagrIdx] = \source{\dagr}$ and
$\envCoverDagrFn{\envelope}[\coverDagrFn[\dagrIdx]] =
  \vertexCoveredBy{\source{\dagr}}$.
\propertyRef{inv:cover_worklfows_sources_have_same_sender} ensures that all source vertices
in \coverDagr[\coverDagrFn[\dagrIdx]] have the same sender actor but
different receiver actors.
So, for each source vertex \coverVertex in
$\sources{\coverDagr[\coverDagrFn[\dagrIdx]]} \setminus
  \{\vertexCoveredBy{\source{\dagr}}\}$,
the middleware will also
create an envelope \envelopeAlt for it, let $\envAppData{\envelopeAlt} = \bot$,
and correctly set
$\envCoverDagrFn{\envelopeAlt}[\coverDagrFn[\dagrIdx]] = \coverVertex$.
These envelopes are enabled
immediately as there is no predecessor. So, the middleware will eventually send them. Once these envelopes are sent, the
middleware will not create any more envelopes for
\sources{\coverDagr[\coverDagrFn[\dagrIdx]]},
\ie, each such envelope will be sent exactly once.
As all source vertices are deciding, other vertices of
\coverDagr[\coverDagrFn[\dagrIdx]] are not deciding vertices.
None of the source vertices has a
counterpart, since a counterpart would cover a deciding source vertex of the
same type, contradicting \propertyEqnRef{inv:two_ori_srcs_are_deciding}.
As such, \coverDagrFn[\dagrIdx] is the only element of
\domain{\envCoverDagrFn} for each of these envelopes.

Then, consider the case where \source{\dagr} is not a deciding vertex. In
this case, according to \propertyEqnRef{inv:ori_src_not_dec},
we know that every deciding vertex \coverVertex in
\coverDagr[\coverDagrFn[\dagrIdx]] corresponds to a deciding vertex \vertex
in \dagr[\dagrIdx] such that $\vertexCoveredBy{\vertex} = \coverVertex$.
\cref{lemma:safety:oflow} shows all envelopes corresponding to vertices of
\dagrPredecessors{\vertex} will eventually be sent. So, the message \msgAlt
corresponding to \vertex (\ie, $\msgExplFn[\msgAlt] = \vertex$) will
eventually be produced, and the middleware on \vertexSender{\vertex}
will create an envelope \envelope for it,
let $\envAppData{\envelope}$ be \msgAlt, and correctly set
$\envDagrFn{\envelope}[\dagrIdx] = \vertex$
and $\envCoverDagrFn{\envelope}[\coverDagrFn[\dagrIdx]] = \coverVertex$
following lines~\ref{algo:set-oflow} and~\ref{algo:set-cflow-1}.

Moreover, property \propertyEqnRef{inv:ori_eq_cover_before_dec_vert} shows that
$\inducedDagr{\dagr[\dagrIdx]}{\dagrBefore{\vertex}} \dagrIsom
  \inducedDagr{\coverDagr[\coverDagrFn[\dagrIdx]]}
  {\dagrBefore{\coverVertex}}$, meaning all envelopes corresponding to
predecessors of \vertex are exactly those that correspond to
predecessors of \coverVertex. These predecessor envelopes have
appeared when \envelope is created, and thus the middleware will
be able to immediately enable \envelope following the enabling condition
in line~\ref{algo:try-enable-pending:condition}.
By \cref{lemma:message_envelopes},
\envCoverDagrFn{\envelope}[\coverDagrIdxAlt] is the counterpart of
\coverVertex in \coverDagr[\coverDagrIdxAlt], if any, for every other
\coverDagrIdxAlt.  Lines~\ref{algo:try-enable-pending:refine-loop}--%
\ref{algo:try-enable-pending:refine-remove} do not change
\envCoverDagrFn{\envelope}, since by
\cref{lemma:counterparts}\ref{lemma:counterparts:preds} and
\cref{lemma:message_envelopes}\ref{lemma:message_envelopes:oflow}, the envelope
representing the predecessor of \coverVertex also represents the predecessors of
its counterparts.
So, \envelope will eventually be sent.
Once \envelope is created, the middleware will not create any more
envelopes for \vertex as \msgAlt is produced only once,
\ie, \envelope will be sent exactly once.

Based on the above two cases, the lemma holds.
\end{proof}

\begin{lemma}
\label{lemma:safety:cflow}
When an original workflow \dagr[\dagrIdx] is being executed,
for every vertex $\coverVertex$ in
\afterDecVertices{\coverDagr[\coverDagrFn[\dagrIdx]]},
the middleware will eventually send exactly one envelope \envelope such that
$\envCoverDagrFn{\envelope}[\coverDagrFn[\dagrIdx]] = \coverVertex$.
Also, both $\envAppData{\envelope} = \bot \iff \vertexCoversFn{\coverVertex}
  [\dagrIdx] = \bot$ and $\envAppData{\envelope} \neq \bot \iff
  \envDagrFn{\envelope}[\dagrIdx] = \msgExplFn[\envAppData{\envelope}]$ hold.
For every other \coverDagrIdxAlt, \envCoverDagrFn{\envelope}[\coverDagrIdxAlt]
is the counterpart of \coverVertex in \coverDagr[\coverDagrIdxAlt] if there is
one, and $\bot$ otherwise.  Moreover, the
middleware sends no envelopes other than these and the ones in
\cref{lemma:safety:oflow}.
\end{lemma}

\begin{proof}
Let
$\coverVertexSet[1] = \csetAuto{\coverVertex}{\coverVertex \in \vertices{\coverDagr[\coverDagrFn[\dagrIdx]]} \wedge \decidingPred{\coverVertex}}$,
and let
$\coverVertexSet[2] = \afterDecVertices{\coverDagr[\coverDagrFn[\dagrIdx]]}$
(so $\coverVertexSet[1] \subseteq \coverVertexSet[2]$).
Following \cref{lemma:safety:deciding_vertices}, the current lemma holds for all vertices in \coverVertexSet[1] as they are deciding vertices.

Let
$\coverVertexSet[3] = \beforeDecVertices{\coverDagr[\coverDagrFn[\dagrIdx]]}$.
Now consider a vertex
$\coverVertex[2] \in \coverVertexSet[2] \setminus \coverVertexSet[1]$
that satisfies:
$\forall \coverVertexAlt[2] \in \dagrPredecessors{\coverVertex[2]}:
  \coverVertexAlt[2] \in \coverVertexSet[1] \vee \coverVertexAlt[2] \in
  \coverVertexSet[3]$.
As envelopes corresponding to vertices in \coverVertexSet[1] and
\coverVertexSet[3] will have their fields set correctly and will
eventually be sent and processed (per
\cref{lemma:safety:deciding_vertices,lemma:safety:oflow}),
the middleware will eventually know that
\coverVertex[2] should be sent. We divide this into two cases.

First, consider there is a vertex $\vertex \in \vertices{\dagr[\dagrIdx]}$
such that $\vertexCoversFn{\coverVertex[2]}[\dagrIdx] = \vertex$
and $\vertexCoveredBy{\vertex} = \coverVertex[2]$, then the
middleware will know that \coverVertex[2] should be sent and creates
\envelope[2] for it when the underlying actor produces the message \msg
corresponding to \vertex (\ie, $\msgExplFn[\msg] = \vertex$). As shown in
\cref{algo:onProduce}, the middleware will
let $\envAppData{\envelope[2]}$ be \msg, and set
\envDagrFn{\envelope[2]}[\dagrIdx] following line~\ref{algo:set-oflow}. Since
all envelopes of \dagrPredecessors{\vertex} have their fields set correctly,
the middleware will also be able to correctly set
$\envDagrFn{\envelope[2]}[\dagrIdx] = \vertex$.
Since $\coverVertex[2] \in \coverVertexSet[2]$,
\cref{lemma:message_envelopes} shows that line~\ref{algo:set-cflow-2} sets
\envCoverDagrFn{\envelope[2]}[\coverDagrFn[\dagrIdx]] to \coverVertex[2], and
\envCoverDagrFn{\envelope[2]}[\coverDagrIdxAlt] to the counterpart of
\coverVertex[2] in \coverDagr[\coverDagrIdxAlt], if any, for every other
\coverDagrIdxAlt.
Then, \envelope[2] is put into the \pendingPool.

Following the enabling condition in line~\ref{algo:try-enable-pending:condition},
\envelope[2] will be enabled eventually as envelopes corresponding to vertices
in \coverVertexSet[1] and \coverVertexSet[3] will eventually be sent and
received. It is not enabled before all envelopes representing
\dagrPredecessors{\coverVertex[2]} have been sent or received.
This is immediately true
if $\domain{\envCoverDagrFn{\envelope[2]}} = \{\coverDagrFn[\dagrIdx]\}$.
Otherwise, by \cref{lemma:counterparts}\ref{lemma:counterparts:preds},
the vertices in the range
of \envCoverDagrFn{\envelope[2]} have exactly one predecessor each, and these
predecessors are counterparts of each other, so by
\cref{lemma:message_envelopes} and
the induction hypothesis, an envelope representing one of them represents all of
them.  The condition in
line~\ref{algo:try-enable-pending:condition} thus becomes true for all elements
of \domain{\envCoverDagrFn{\envelope[2]}} at the same time, and
lines~\ref{algo:try-enable-pending:refine-loop}--%
\ref{algo:try-enable-pending:refine-remove} do not change
\envCoverDagrFn{\envelope[2]}.  Finally, no second envelope is created for
\coverVertex[2]: by \propertyRef{property:cover_edges}, the envelope carrying
the message that precedes \msg is in \seenPredecessors{\coverVertex[2]}, so the
check in line~\ref{algo:dummy:innerIf} requires that the message-handler
execution producing \msg has returned; by then \envelope[2] exists, and the
check in line~\ref{algo:dummy:outerIf} fails.

Second, consider \coverVertex[2] is sent only for the purpose of playing
the cover workflow (\ie,
$\vertexCoversFn{\coverVertex[2]}[\dagrIdx] = \bot$), the middleware can see
$\coverDagrFn[\dagrIdx] \in \allCovers$ (because each envelope \envelopeAlt[2]
corresponding a vertex in \coverVertexSet[1] has
$\coverDagrFn[\dagrIdx] \in \domain{\envCoverDagrFn{\envelopeAlt[2]}}$)
after all envelopes corresponding to vertices in \coverVertexSet[1] have been
processed. Since \coverVertex[2] is in \coverVertexSet[2] and not deciding, it
is considered in line~\ref{algo:dummy:forVertex}.
There are two checks before the middleware creates \envelope[2]
for \coverVertex[2] and enables it. The first check is to see whether the
envelopes corresponding to \dagrPredecessors{\coverVertex[2]} have all
appeared, as shown in line~\ref{algo:dummy:outerIf}. This check
will eventually be satisfied as envelopes corresponding to vertices in
\coverVertexSet[1] and \coverVertexSet[3] eventually appear. The second check
is to see whether \coverVertex[2] corresponds to a produced message. This
check will eventually be satisfied as well, because the middleware will know
there is no produced message corresponding to \coverVertex[2] after
processing all envelopes corresponding to \dagrPredecessors{\coverVertex[2]}.
As such, the middleware will eventually pass these two checks, create an
envelope \envelope[2] for \coverVertex[2], set
$\envAppData{\envelope[2]} = \bot$, and enable it. Note that the
middleware will correctly set
$\envCoverDagrFn{\envelope[2]}[\coverDagrFn[\dagrIdx]] = \coverVertex[2]$
following line~\ref{algo:dummy:create-envelope}.

As \coverVertex[2] is in \coverVertexSet[2] and not deciding, it has a
predecessor $\coverVertexAlt[2] \in \coverVertexSet[2]$.  Let \envelopeAlt[2] be
the envelope representing \coverVertexAlt[2], and consider another
cover workflow \coverDagr[\coverDagrIdxAlt].  If $\coverDagrIdxAlt \in
\domain{\envCoverDagrFn{\envelopeAlt[2]}}$, then $\coverVertexAltAltAlt[2] =
\envCoverDagrFn{\envelopeAlt[2]}[\coverDagrIdxAlt]$ is a counterpart of
\coverVertexAlt[2].  By \cref{lemma:counterparts}\ref{lemma:counterparts:preds}
and~\ref{lemma:counterparts:succs}, \coverVertex[2] has a counterpart
\coverVertexAltAlt[2] that is a successor of \coverVertexAltAltAlt[2], and
\coverVertexAlt[2] and \coverVertexAltAltAlt[2] are
the only predecessors of \coverVertex[2] and \coverVertexAltAlt[2].  So
$\seenPredecessors{\coverVertex[2]} = \seenPredecessors{\coverVertexAltAlt[2]} =
\{\envelopeAlt[2]\}$, and \coverVertexAltAlt[2] satisfies the condition in
line~\ref{algo:dummy:update-cflow-vertex-if-condition}.  No other vertex does:
such a vertex would also be a successor of \coverVertexAltAltAlt[2] with type
\vertexType{\coverVertex[2]}, and two successors of
\coverVertexAltAltAlt[2] with
the same type cover original vertices with isomorphic subgraphs
leading up to them (\propertyRef{property:cover_edges},
\cref{lemma:counterparts}\ref{lemma:counterparts:prefix}) and
are equal by \propertyRef{property:isom_verts_have_same_cover_vert}.
Therefore, line~\ref{algo:dummy:update-cflow-vertex} sets
$\envCoverDagrFn{\envelope[2]}[\coverDagrIdxAlt] = \coverVertexAltAlt[2]$.
Conversely, if \coverVertex[2] has a counterpart in
\coverDagr[\coverDagrIdxAlt], then the predecessor of this counterpart is a
counterpart of \coverVertexAlt[2] by
\cref{lemma:counterparts}\ref{lemma:counterparts:preds}, and thus
$\coverDagrIdxAlt \in \domain{\envCoverDagrFn{\envelopeAlt[2]}}$.

It remains to show that line~\ref{algo:dummy:create-envelope} creates no
other envelopes.  For the cover workflow \coverDagr[\coverDagrFn[\dagrIdx]],
line~\ref{algo:dummy:forVertex} only considers vertices covered by the two cases
above.  Now suppose that line~\ref{algo:dummy:create-envelope} is reached for a
vertex \coverVertexAlt of another cover workflow \coverDagr[\coverDagrIdxAlt].
By line~\ref{algo:dummy:forVertex}, \coverVertexAlt has a predecessor in
\afterDecVertices{\coverDagr[\coverDagrIdxAlt]}.  Let \envelopeAlt be the
envelope in \seenPredecessors{\coverVertexAlt} representing this predecessor;
it also represents a counterpart of this predecessor in
\coverDagr[\coverDagrFn[\dagrIdx]].  By
\cref{lemma:counterparts}\ref{lemma:counterparts:preds}
and~\ref{lemma:counterparts:succs},
\coverVertexAlt has a counterpart \coverVertex
that is a successor of the latter, and
$\seenPredecessors{\coverVertexAlt} = \seenPredecessors{\coverVertex} =
\{\envelopeAlt\}$.  Since an envelope represents \coverVertexAlt if and only if
it represents \coverVertex, the checks in lines~\ref{algo:dummy:outerIf}
and~\ref{algo:dummy:innerIf} have the same outcome for both vertices.  So
\coverVertex belongs to the second case, no envelope has been created for it
yet, and the envelope created now is the one considered there: the only
difference is that line~\ref{algo:dummy:create-envelope} sets the entry of
\envCoverDagrFn for \coverDagrIdxAlt, and
line~\ref{algo:dummy:update-cflow-vertex} sets the one for
\coverDagrFn[\dagrIdx].

No matter which case happens, let
$\coverVertexSet[1] \gets \coverVertexSet[1] \cup \{\coverVertex[2]\}$, and
the lemma still holds for all vertices in \coverVertexSet[1].
By repeating the above process, we can eventually add all vertices in
\coverVertexSet[2] to \coverVertexSet[1], and thus the lemma holds.

\end{proof}

\begin{lemma}
\label{lemma:envExplFn_total}
The function \envExplFn is a total function.
\end{lemma}
\begin{proof}
When an original workflow \dagr[\dagrIdx] is being executed, the execution
is the same as the one of executing \dagr[\dagrIdx] alone until reaching
some deciding vertex.
So, the cover workflow execution is twofold. \cref{lemma:safety:oflow} shows
that the execution before reaching any deciding vertex is correctly
handled, and \cref{lemma:safety:cflow} shows that the execution after
reaching deciding vertices is also correctly handled. That is, any envelope
sent on the network with identifier \invIDVal is either captured by
\cref{lemma:safety:oflow} or \cref{lemma:safety:cflow}
(see the last claim of \cref{lemma:safety:cflow}). Per the definition
of \envExplFn, for any sent envelope on the network, \envExplFn is defined
for it. Thus, \envExplFn is a total function.
\end{proof}

\begin{lemma}
\label{lemma:envExplFn_injective}
The function \envExplFn is injective.
\end{lemma}
\begin{proof}
We prove this lemma by contradiction.
Assume there are two distinct envelopes \envelope[1] and \envelope[2] in
the sent envelope set \envelopeSet such that
$\envExplFn[\envelope[1]] = \envExplFn[\envelope[2]] = \coverVertex$.
First, consider
$\coverVertex \in \afterDecVertices{\coverDagr[\coverDagrFn[\dagrIdx]]}$.
\cref{lemma:safety:cflow} shows that the middleware will send exactly one
envelope \envelope such that
$\envCoverDagrFn{\envelope}[\coverDagrFn[\dagrIdx]] = \coverVertex$. So,
this case cannot happen.
Second, consider
$\coverVertex \in \beforeDecVertices{\coverDagr[\coverDagrFn[\dagrIdx]]}$.
According to \cref{lemma:safety:oflow}, we know that the middleware will
send exactly one envelope \envelope such that
$\envDagrFn{\envelope}[\dagrIdx] = \vertexCoversFn{\coverVertex}[\dagrIdx]$. Thus, this case cannot happen either.
Based on the above, the lemma holds.
\end{proof}

\begin{lemma}
\label{lemma:envExplFn_surjective}
The function \envExplFn is surjective.
\end{lemma}
\begin{proof}
Consider any vertex $\coverVertex \in \vertices{\coverDagr[\coverDagrFn[\dagrIdx]]}$.
If $\coverVertex \in \afterDecVertices{\coverDagr[\coverDagrFn[\dagrIdx]]}$,
there will be a sent envelope \envelope such that
$\envCoverDagrFn{\envelope}[\coverDagrFn[\dagrIdx]] = \coverVertex$
following \cref{lemma:safety:cflow}.
If $\coverVertex \in \beforeDecVertices{\coverDagr[\coverDagrFn[\dagrIdx]]}$,
according to \cref{lemma:safety:oflow}, there will be a sent envelope \envelope such that
$\envDagrFn{\envelope}[\dagrIdx] = \vertexCoversFn{\coverVertex}[\dagrIdx]$.
In both cases, per the definition of \envExplFn, we have
$\envExplFn[\envelope] = \coverVertex$, \ie, the lemma holds.
\end{proof}

\begin{theorem}
\label{theorem:cover_correctness}
The runtime algorithm satisfies the cover correctness property.
\end{theorem}

\begin{proof}
\cref{lemma:envExplFn_total,lemma:envExplFn_injective,lemma:envExplFn_surjective}
show that \envExplFn is a bijection from the sent envelope set \envelopeSet
to \vertices{\coverDagr[\coverDagrFn[\dagrIdx]]}.
It is admissible by \propertyRef{property:cover_verts} for envelopes carrying
messages, and by
lines~\ref{algo:onProduce:others-srcs}, \ref{algo:dummy:create-envelope},
and~\ref{algo:dummy:same-type-vertices} for dummy envelopes.

Consider any envelope \envelope in \envelopeSet.
Before \envelope is sent, the middleware on the sender actor needs to
enable it. Waiting until all envelopes representing
\dagrPredecessors{\coverVertex} are received or sent is a necessary condition
for enabling \envelope.
So, whenever \envelope is sent, all
envelopes representing \dagrPredecessors{\coverVertex} must have been sent
and observed by the network observer (we assume envelopes sent first are
observed first).
As such, cover correctness property holds.
\end{proof}

\begin{theorem}
\label{theorem:invocation_correctness}
The runtime algorithm satisfies the invocation correctness property.
\end{theorem}
\begin{proof}
For each received envelope \envelope, the middleware only forwards
\envAppData{\envelope} to the underlying actor if
$\envAppData{\envelope} \neq \bot$. Also, the middleware does not interfere
with the underlying actor when it processes inbox messages. So, intuitively,
the execution of the original workflow \dagr[\dagrIdx] is not affected, and
this can be immediately proved by combining \cref{lemma:safety:oflow}
and \cref{lemma:safety:cflow}.
\end{proof}

\begin{theorem}
\label{theorem:timing_correctness}
The runtime algorithm satisfies the timing correctness property.
\end{theorem}
\begin{proof}
The first requirement of the timing correctness property is trivially satisfied
by \cref{property:cover_stun_geq_original_stun} as all cover workflows
are outputs of \dmmAlgo.

Now consider the second requirement.
\cref{theorem:cover_correctness} shows that \envExplFn is a bijection from the
sent envelope set \envelopeSet to \vertices{\coverDagr[\coverDagrFn[\dagrIdx]]},
which means the middleware is able to recognize all sent envelopes and
use \cref{algo:set-send-time-and-padding} to compute the send time
of each envelope.
If \cref{algo:set-send-time-and-padding} picks a vertex of a cover workflow
other than \coverDagr[\coverDagrFn[\dagrIdx]], this vertex is a counterpart of
\envExplFn[\envelope] (\cref{lemma:message_envelopes,lemma:safety:cflow}).  By
\cref{lemma:counterparts}, the subgraphs leading up to the two vertices
are isomorphic, and their predecessors, if any, are unique, are counterparts,
and are represented by the same envelope.
Moreover, \cref{inv:identical_edge_delays} ensures that all
runtime-indistinguishable edges in cover workflows have identical processing
delays, and always using the latest computed time as the final send time
(line~\ref{algo:set-time-padding:update-max}) ensures that all processing delays
are correctly accounted for.
As such, the timing correctness property holds.
\end{proof}

\begin{theorem}
  \label{theorem:padding_correctness}
  The runtime algorithm satisfies the padding correctness property.
\end{theorem}
\begin{proof}
  \propertyRef{property:cover_size_geq_original_size} directly implies the
  first requirement and next we prove the second requirement.

  The proof of \cref{theorem:timing_correctness} shows that the middleware is
  able to recognize all sent envelopes and
  invoke \cref{algo:set-send-time-and-padding} before sending them.
  \cref{inv:identical_vertex_sizes} ensures that all runtime-indistinguishable
  vertices in cover workflows have identical sizes, and any vertex that
  \cref{algo:set-send-time-and-padding} may pick is \envExplFn[\envelope] or
  a counterpart of it (see the proof of \cref{theorem:timing_correctness}),
  so when the middleware
  sets the padding following line~\ref{algo:set-time-padding:set-padding}, the
  combined size of \envAppData{\envelope} and \envPadding{\envelope} will be
  equal to \vertexSize{\envExplFn[\envelope]}.
\end{proof}

\section{Cover Generation Algorithm}
\label{sec:cover_gen_appendix}

\subsection{Algorithm design}
\label{sec:cover_gen:algorithm}

Let $\vertexSet \subseteq \vertices{\dagr}$ be a vertex set of a workflow
\dagr. We define \dagrBefore{\vertexSet} as the set of vertices in \dagr that
can reach any vertex in \vertexSet.
\vertexSet is a source-sink vertex separator if the removal of \vertexSet
disconnects all paths from the source vertex (\source{\dagr}) to sink vertices
(\sinks{\dagr}) in \dagr. \vertexSet is minimal if no strict subset of
\vertexSet is a source-sink vertex separator of \dagr. Note that
$\{\source{\dagr}\}$ and \sinks{\dagr} are trivial minimal separators of \dagr.

If a minimal source-sink vertex separator \vertexSet of \dagr satisfies
this condition:
\begin{align}
\label{eq:predag_condition}
\forall \vertex,\vertexAlt \in \vertexSet: \vertex \neq \vertexAlt \Rightarrow \vertex \notin \dagrBefore{\vertexAlt} \wedge \vertexAlt \notin \dagrBefore{\vertex}
\end{align}
then we call \preDagr = \inducedDagr{\dagr}{\dagrBefore{\vertexSet}}
a \preDag of \dagr.
Different original workflows may have common \preDags. For two original
workflows \dagr and \dagrAlt, and their \preDags \preDagr and \preDagrAlt, if
\preDagr and \preDagrAlt are isomorphic, then we say \dagr and \dagrAlt have
the same \preDag, either \preDagr or \preDagrAlt.

To efficiently find minimal source-sink vertex separators, we adopt the
minimal separator enumeration algorithm proposed in~\cite{conte2020enumeration}
and use it as a subroutine (\ie, \enumerateSeparatorProcedure) in our
algorithm. For example, \enumerateSeparatorProcedure[\dagr][\nmbrSeparators]
returns up to \nmbrSeparators minimal source-sink vertex separators of \dagr.
Details of the enumeration algorithm are described in
\cite{conte2020enumeration} and are not repeated here.

The algorithm generates cover workflows in \coverDagrSet iteratively, and thus
cannot compute the overall overhead following
\cref{eq:bandwidth_overhead_constraint} until all cover workflows are
generated. However, by ensuring that each cluster of original workflows merged
into the same cover workflow satisfies the overhead constraint, we can
guarantee that the overall overhead constraint is also satisfied.

\bandwidthOverheadFn is a function that computes the message overhead of a cluster of original workflows. For instance, \bandwidthOverheadFn[\dagrSetAlt] evaluates the message overhead of merging the original workflows in \dagrSetAlt into a cover workflow:
\begin{align*}
  \bandwidthOverheadFn[\dagrSetAlt] = \sqrt[\setSize{\dagrSetAlt}]{\textstyle\prod_{\dagr \in \dagrSetAlt} \frac{\setSize{\vertices{\coverDagr}}}{\setSize{\vertices{\dagr}}}}
\end{align*}
where \coverDagr is the output of \dmmFunc{\dagrSetAlt}.

{
\SetAlFnt{\small}
\begin{algorithm*}
  \caption{\CoverGenAlgo}
  \label{algo:cover_gen}

  \KwIn{A set $\dagrSet = \{\dagr[\dagrIdx]\}_{\dagrIdx\in\nats[\nmbrDagrs]}$ of original workflows}
  \KwOut{A set $\coverDagrSet = \{\coverDagr[\coverDagrIdx]\}_{\coverDagrIdx\in\nats[\nmbrCoverDagrs]}$ of cover workflows, and a function \coverDagrFn that maps \nats[\nmbrDagrs] to \nats[\nmbrCoverDagrs]}

  \nonl\strut

\begin{multicols}{2}
  \If{$\bandwidthOverheadFn[\dagrSet] \le \bandwidthOverheadBound$}{\label{algo:cg:test-single-cover}%
    return $\{\dmmFunc{\dagrSet}\}, \coverDagrFn \ \left(\forall \dagrIdx \in \nats[\nmbrDagrs]: \coverDagrFn[\dagrIdx] \gets 1\right)$ \label{algo:cg:return-single-cover}
  }

  $\dagrSetProcessed \gets \emptyset$; $\coverDagrSet \gets \emptyset$; $\forall \dagr \in \dagrSet: \coverDagrFnTemp[\dagr] \gets \bot$ \\ \label{algo:cg:init-greedy-states}
  \enumeratePreDagsProcedure \\ \label{algo:cg:call-enum-pre}
  \While{\priorityQueue is not empty} {\label{algo:cg:while-queue}%
    Dequeue a tuple $\priorityQueueElement{\dagrSetAlt}{\preDagr}$ from $\priorityQueue$ \\ \label{algo:cg:dequeue}

    \If{$\dagrSetAlt \cap \dagrSetProcessed = \emptyset \wedge
    \left(
    \begin{array}{@{}l@{}}
    \forall \preDagVertex \in \sinks{\preDagr},\ \dagr \in \dagrSet \setminus \dagrSetAlt: \nexists \vertex \in \\
     \vertices{\dagr}:
    \inducedDagr{\dagr}{\dagrBefore{\vertex}} \dagrIsom
    \inducedDagr{\preDagr}{\dagrBefore{\preDagVertex}}
    \end{array}
    \right)$} {\label{algo:cg:check-queue-tuple}
      \If{$\bandwidthOverheadFn[\dagrSetAlt] \le \bandwidthOverheadBound$}{\label{algo:cg:test-cand-overhead}%
      $\dagrSetProcessed \gets \dagrSetProcessed \cup \dagrSetAlt$; \label{algo:cg:mark-processed}
      $\coverDagrSet \gets \coverDagrSet \cup \{\dmmFunc{\dagrSetAlt}\}$ \\ \label{algo:cg:add-cover}
      \lFor{$\dagr \in \dagrSetAlt$}{\label{algo:cg:update-temp-map-loop}%
        $\coverDagrFnTemp[\dagr] \gets \coverDagr$\label{algo:cg:update-temp-map}
      }\label{algo:cg:continue-overhead}
      }
    }
  }

  \For{$\dagr \in \dagrSet \setminus \dagrSetProcessed$}{\label{algo:cg:add-singletons-loop}%
    $\coverDagr \gets \dmmFunc{\{\dagr\}}$;
    $\coverDagrSet \gets \coverDagrSet \cup \{\coverDagr\}$; \label{algo:cg:add-singleton-cover}
    $\coverDagrFnTemp[\dagr] \gets \coverDagr$ \\ \label{algo:cg:add-singleton-map}
  }

  \mergeEasyClustersProcedure \\ \label{algo:cg:call-post-merge}

  \lFor{$\dagrIdx \in \nats[\nmbrDagrs]$}{\label{algo:cg:build-final-map}
    $\coverDagrFn[\dagrIdx] \gets \coverDagrIdx$ such that $\coverDagrFnTemp[\dagr[\dagrIdx]] = \coverDagr[\coverDagrIdx]$\label{algo:cg:set-final-map}
  }

  \unifyStunSizeProcedure \\ \label{algo:cg:call-unify-stun}
  return $\coverDagrSet, \coverDagrFn$\label{algo:cg:return-final}

  \nonl\strut

\Fn{\label{algo:cover_gen:enum_pre_dag}\enumeratePreDagsProcedure}{
  \For{$\dagr \in \dagrSet$}{\label{algo:cg:pre:for-dag}
    $\allPreDagsVar[\dagr] \gets \csetAuto{\inducedDagr{\dagr}{\dagrBefore{\vertexSet}}}{
    \begin{array}[m]{@{}l@{}}
      \vertexSet \in \enumerateSeparatorProcedure[\dagr][\nmbrSeparatorsInt] \ \wedge \\
      \forall \vertex,\vertexAlt \in \vertexSet:\ \vertex \neq \vertexAlt \Rightarrow \\
      \vertex \notin \dagrBefore{\vertexAlt} \ \wedge\
      \vertexAlt \notin \dagrBefore{\vertex}
    \end{array}
    }$ \label{algo:cg:pre:build-all-pre}
  }

  Initialize $\preDagsVar$ as an empty map \\ \label{algo:cg:pre:init-pre-map}
  \For{$\dagr \in \dagrSet, \preDagr \in \allPreDagsVar[\dagr]$}{\label{algo:cg:pre:group-loop}%
    $\dagrSetAlt \gets \cset{\big}{\dagrAlt}{\dagrAlt \in \dagrSet \wedge \exists \preDagrAlt \in \allPreDagsVar[\dagrAlt]: \preDagrAlt \dagrIsom \preDagr}$ \\ \label{algo:cg:pre:build-group}
    $\preDagsVar[\dagrSetAlt] \gets \preDagsVar[\dagrSetAlt] \cup \{\preDagr\}$\label{algo:cg:pre:add-group}
  }

  Initialize an empty priority queue $\priorityQueue$ \\ \label{algo:cg:pre:init-queue}
  \For{$\dagrSetAlt \in \domain{\preDagsVar}$}{\label{algo:cg:pre:queue-loop}%
    $\preDagr \gets \arg\min_{\preDagrAlt \in \preDagsVar[\dagrSetAlt]} \setSize{\vertices{\preDagrAlt}}$ \\ \label{algo:cg:pre:pick-representative}
    Enqueue $\priorityQueueElement{\dagrSetAlt}{\preDagr}$ into $\priorityQueue$ with priority $\setSize{\dagrSetAlt}$\label{algo:cg:pre:enqueue}
  }
}

\Fn{\label{algo:cover_gen:post_clustering}\mergeEasyClustersProcedure}{%
  \textbf{Define} $\coveredOriginalWorkflows[\coverDagr] = \csetAuto{\dagr}{\dagr \in \dagrSet \wedge \coverDagrFnTemp[\dagr] = \coverDagr}$ \\ \label{algo:cg:post:def-covered}
  \For{$\senderVar \in \{\vertexSender{\source{\dagr}} : \dagr \in \dagrSet\}$}{\label{algo:cg:post:for-sender}%
    $\dagrSetAlt \gets \cset{\big}{\dagr}{\dagr \in \dagrSet \wedge \vertexSender{\source{\dagr}} = \senderVar}$ \\ \label{algo:cg:post:build-sender-group}
    $\easyClustersVar \gets \csetAuto{\coveredOriginalWorkflows[\coverDagr]}{
    \begin{array}[m]{@{}l@{}}
    \coverDagr \in \coverDagrSet ~\wedge
    \exists \dagr \in \dagrSetAlt:\\
      \left(\begin{array}[m]{@{}c@{}}
      \coverDagrFnTemp[\dagr] = \coverDagr \wedge
      \forall \dagrAlt \in \dagrSetAlt: \\
      (\vertexType{\source{\dagrAlt}} = \vertexType{\source{\dagr}}) \Rightarrow \\ \coverDagrFnTemp[\dagrAlt] = \coverDagr
      \end{array}\right)
    \end{array}}$ \\ \label{algo:cg:post:build-easy-cover-set}

    Sort $\easyClustersVar$ in ascending order of $\bandwidthOverheadFn[\easyClustersVar[\loopIndexVar]]$ \label{algo:cg:post:sort-easy}

    $\loopIndexVar[1] \gets 1$ \\ \label{algo:cg:post:init-i}
    \While{$\loopIndexVar[1] < \setSize{\easyClustersVar}$}{\label{algo:cg:post:while-i}%
      $\dagrSet[1] \gets \easyClustersVar[\loopIndexVar[1]]$; \label{algo:cg:post:init-merge}
      $\loopIndexVar[2] \gets \loopIndexVar[1] + 1$ \\ \label{algo:cg:post:init-j}
      \While{$\loopIndexVar[2] \le \setSize{\easyClustersVar} \wedge \bandwidthOverheadFn[\dagrSet[1] \cup \easyClustersVar[\loopIndexVar[2]]] \le \bandwidthOverheadBound$}{\label{algo:cg:post:while-j}%
          $\dagrSet[1] \gets \dagrSet[1] \cup \easyClustersVar[\loopIndexVar[2]]$;
          $\loopIndexVar[2] \gets \loopIndexVar[2] + 1$\label{algo:cg:post:merge-next}
      }
      \If{$\dagrSet[1] \supset \easyClustersVar[\loopIndexVar[1]]$}{\label{algo:cg:post:test-merged}%
        $\coverDagrSet \gets \coverDagrSet \setminus \csetAuto{\coverDagrFnTemp[\dagr]}{\dagr \in \dagrSet[1]}$ \\ \label{algo:cg:post:remove-old-covers}
        $\coverDagr \gets \dmmFunc{\dagrSet[1]}$; \label{algo:cg:post:build-merged-cover}
        $\coverDagrSet \gets \coverDagrSet \cup \{\coverDagr\}$ \\ \label{algo:cg:post:add-merged-cover}
        \lFor{$\dagr \in \dagrSet[1]$}{\label{algo:cg:post:update-map-loop}%
          $\coverDagrFnTemp[\dagr] \gets \coverDagr$\label{algo:cg:post:update-map}
        }
      }
      $\loopIndexVar[1] \gets \loopIndexVar[2]$ \\ \label{algo:cg:post:update-i}
    }
  }
}

  \nonl\strut

\Fn{\label{algo:cover_gen:unify_stun}\unifyStunSizeProcedure}{%
  \For{$\coverDagr \in \coverDagrSet, \coverEdge \in \edges{\coverDagr}$}{\label{algo:cg:stun:for-edge}%
    $\coverEdgeSet \gets \csetAuto{\coverEdgeAlt}{
      \begin{array}[m]{@{}l@{}}
        \exists \coverDagrAlt \in \coverDagrSet : \coverEdgeAlt \in \edges{\coverDagrAlt} \ \wedge \\
        \inducedDagr{\coverDagr}{\dagrBefore{\edgeFrom{\coverEdge}}} \dagrIsom \inducedDagr{\coverDagrAlt}{\dagrBefore{\edgeFrom{\coverEdgeAlt}}} \ \wedge \\
        \inducedDagr{\coverDagr}{\dagrBefore{\edgeTo{\coverEdge}}} \dagrIsom \inducedDagr{\coverDagrAlt}{\dagrBefore{\edgeTo{\coverEdgeAlt}}}
      \end{array}
    }$ \\ \label{algo:cg:stun:build-isomorph-set}
    $\edgeStun{\coverEdge} \gets \max_{\coverEdgeAlt \in \coverEdgeSet} \edgeStun{\coverEdgeAlt}$ \label{algo:cg:stun:update-stun}
  }
  \For{$\coverDagr \in \coverDagrSet, \coverVertex \in \vertices{\coverDagr}$}{\label{algo:cg:size:for-vertex}%
    $\coverVertexSet \gets \csetAuto{\coverVertexAlt}{
    \begin{array}[m]{@{}l@{}}
      \exists \coverDagrAlt \in \coverDagrSet:
      \coverVertexAlt \in \vertices{\coverDagrAlt} \ \wedge \\
      \inducedDagr{\coverDagr}{\dagrBefore{\coverVertex}}
      \dagrIsom
      \inducedDagr{\coverDagrAlt}{\dagrBefore{\coverVertexAlt}}
    \end{array}
    }$ \\ \label{algo:cg:size:build-isomorph-set}
    $\vertexSize{\coverVertex} \gets \max_{\coverVertexAlt \in \coverVertexSet} \vertexSize{\coverVertexAlt}$ \label{algo:cg:size:update-size}
  }
}

\end{multicols}
\end{algorithm*}
}

The \coverGenAlgo is shown in \cref{algo:cover_gen} and has five phases:
a fast check to determine whether all workflows can be merged into a single
cover, a \preDag enumeration procedure to generate candidate mergeable
clusters, a greedy merging phase guided by these clusters, a second-round
merging phase that merges simple cases missed by the greedy phase, and a final
procedure to unify the processing delay of edges across different cover
workflows.

\subsubsection{\PreDag enumeration}
\label{sec:cover_gen:algorithm:enum_pre_dag}

The \enumeratePreDagsProcedure procedure (\ref{algo:cover_gen:enum_pre_dag})
first iterates over each \dagr and initializes \allPreDagsVar[\dagr],
enumerates up to \nmbrSeparatorsInt minimal source-sink separators, and keeps
separators that satisfy \cref{eq:predag_condition}
(\ref{algo:cg:pre:for-dag}--\ref{algo:cg:pre:build-all-pre}).
Each valid separator \vertexSet of \dagr yields one \preDag
$\inducedDagr{\dagr}{\dagrBefore{\vertexSet}}$.

Next, the procedure creates a function from subsets of \dagrSet to sets of
\preDags, which are initialized to $\emptyset$
(\ref{algo:cg:pre:init-pre-map}). For each \preDag found in one workflow,
the procedure builds the set of workflows having an isomorphic \preDag
and records this set as a candidate cluster
(\ref{algo:cg:pre:group-loop}--\ref{algo:cg:pre:add-group}).

Finally, it initializes \priorityQueue (\ref{algo:cg:pre:init-queue}),
chooses one \preDag with the minimum number of vertices for each candidate
cluster (\ref{algo:cg:pre:queue-loop}--\ref{algo:cg:pre:pick-representative}),
and enqueues the tuple $\priorityQueueElement{\dagrSetAlt}{\preDagr}$ using
$\setSize{\dagrSetAlt}$ as the priority (\ref{algo:cg:pre:enqueue}). This
ensures that larger candidate clusters are processed first in the greedy
merging phase.

\subsubsection{\PreDag-guided greedy merging}
\label{sec:cover_gen:algorithm:greedy}

The algorithm first checks whether \dagrSet can be merged into a single cover
while satisfying the message overhead constraint
(\ref{algo:cg:test-single-cover}). If so, it sets \coverDagrFn[\dagrIdx] to
$1$ for all $\dagrIdx \in \nats[\nmbrDagrs]$ and immediately returns the
single cover workflow and \coverDagrFn (\ref{algo:cg:return-single-cover}).

If the check fails, the algorithm proceeds to the greedy merging phase. It
first initializes the greedy states: the set of processed workflows
\dagrSetProcessed, the set of cover workflows \coverDagrSet, and a temporary
function \coverDagrFnTemp from \dagrSet to \coverDagrSet
(\ref{algo:cg:init-greedy-states}). Then it calls
\enumeratePreDagsProcedure to generate the priority queue with candidate
clusters (\ref{algo:cg:call-enum-pre}), and repeatedly processes candidates
until the queue is empty
(\ref{algo:cg:while-queue}--\ref{algo:cg:update-temp-map}).

Every time the algorithm dequeues a tuple
$\priorityQueueElement{\dagrSetAlt}{\preDagr}$, the algorithm accepts this
candidate cluster \dagrSetAlt if it does not overlap with processed workflows,
does not conflict with any workflow outside the cluster, and its merging
overhead is under the bound
(\ref{algo:cg:check-queue-tuple}--\ref{algo:cg:test-cand-overhead}).
For an accepted cluster, the algorithm adds the
cover workflow to \coverDagrSet, marks all original workflows in the cluster
as processed, and updates \coverDagrFnTemp for these workflows
(\ref{algo:cg:mark-processed}--\ref{algo:cg:update-temp-map}).

After traversing \priorityQueue, the algorithm assigns a singleton cluster to
every unprocessed original workflow, and updates the states
(\ref{algo:cg:add-singletons-loop}--\ref{algo:cg:add-singleton-map}).
This ensures that every workflow is covered by exactly one cover workflow.

Finally, the algorithm invokes \mergeEasyClustersProcedure
(\ref{algo:cg:call-post-merge}), constructs the function \coverDagrFn from
\coverDagrFnTemp and \coverDagrSet
(\ref{algo:cg:set-final-map}), runs
\unifyStunSizeProcedure (\ref{algo:cg:call-unify-stun}), and returns the output
(\ref{algo:cg:return-final}).

\subsubsection{Second-round merging}
\label{sec:cover_gen:algorithm:easy_clusters}

The above greedy merging phase can effectively merge workflows with the
same \preDag, but it may miss some opportunities for merging workflows that
never have the same \preDag. For example, two workflows \dagr and \dagrAlt
have different types of source vertices
($\vertexType{\source{\dagr}} \neq \vertexType{\source{\dagrAlt}}$) and thus
never have the same \preDag, but they can still be merged if the senders of
their source vertices are the same
($\vertexSender{\source{\dagr}} = \vertexSender{\source{\dagrAlt}}$).
This procedure (\ref{algo:cover_gen:post_clustering}) identifies and merges
such easy cases if possible.

The procedure iterates over all source vertex senders
(\ref{algo:cg:post:for-sender}) as original workflows with different
source vertex senders cannot be merged
(\propertyRef{property:cover_srcs_same_sender}).
For each such sender, it finds a set \dagrSetAlt of original workflows
with the sender as the source vertex sender
(\ref{algo:cg:post:build-sender-group}). Within \dagrSetAlt, the procedure
further identifies the ``easy clusters'' and tries to merge them. An easy
cluster is a set of workflows that satisfies three conditions: (1) all
workflows in the cluster have the same source vertex type, (2) no workflow
outside the cluster has the same source vertex type, and (3) all workflows
in the cluster are covered by the same cover workflow.
To identify such clusters, the procedure finds the cover workflows of easy
clusters, and extracts the corresponding original workflow clusters
(\ref{algo:cg:post:build-easy-cover-set}).

Easy clusters are sorted in ascending order of their message overhead
(\ref{algo:cg:post:sort-easy}), and then the procedure greedily merges the
sorted clusters (\ref{algo:cg:post:init-i}--\ref{algo:cg:post:update-i}).
It traverses the sorted clusters with an outer pointer \loopIndexVar[1]
and an inner pointer \loopIndexVar[2]. For each cluster pointed by
\loopIndexVar[1], the procedure tries to merge it with the next cluster
pointed by \loopIndexVar[2]. If the merged overhead is under the bound,
the procedure merges them and moves \loopIndexVar[2] forward to try
merging with the next cluster (\ref{algo:cg:post:merge-next}). Otherwise,
it stops at the first violating cluster. If at least one merge happens
(\ref{algo:cg:post:test-merged}), the procedure removes old cover workflows
of merged clusters (\ref{algo:cg:post:remove-old-covers}), builds a new cover
workflow for the merged cluster, adds it to \coverDagrSet
(\ref{algo:cg:post:add-merged-cover}), and updates \coverDagrFnTemp for
workflows in the merged cluster (\ref{algo:cg:post:update-map}).

\subsubsection{Unifying processing delays and sizes}
\label{sec:cover_gen:algorithm:unify_stun}
If there is more than one cover workflow, the \unifyStunSizeProcedure procedure
(\ref{algo:cover_gen:unify_stun}) will unify the processing delays and sizes
across isomorphic subgraphs of these cover workflows because these
isomorphic regions are indistinguishable at runtime and should have the same edge processing delays and vertex sizes.

The procedure performs this unification by iterating over all edges in all
cover workflows (\ref{algo:cg:stun:for-edge}), and for each edge \coverEdge,
it builds the set of edges that are indistinguishable from \coverEdge at
runtime (\ref{algo:cg:stun:build-isomorph-set}).
Then, the procedure updates the processing delay of \coverEdge to
the maximum delay across all edges in this set
(\ref{algo:cg:stun:update-stun}). This ensures that all indistinguishable
edges have consistent processing delays.

The unification of sizes is performed similarly, by iterating over all
vertices (\ref{algo:cg:size:for-vertex}), and then updating the size of each
vertex to the maximum size among runtime-indistinguishable vertices
(\ref{algo:cg:size:build-isomorph-set}--\ref{algo:cg:size:update-size}).

\subsection{Correctness proof}
\label{sec:cover_gen:proof}

The \coverGenAlgo ensures that each output cluster's overhead is under the
bound, so the overall overhead constraint
(\cref{eq:bandwidth_overhead_constraint}) is also satisfied.

We assume that no two original workflows in \dagrSet are isomorphic. We also
assume that all original workflows in \dagrSet are invoked in the same actor
(\eg, a gateway).
Whenever the algorithm calls \dmmAlgo to merge a set \dagrSetAlt of original
workflows, all workflows in \dagrSetAlt are invoked by the same actor
(\ie, $\forall \dagr, \dagrAlt \in \dagrSetAlt: \vertexSender{\source{\dagr}} =
\vertexSender{\source{\dagrAlt}}$), and
thus the \dmmAlgo properties (\propertyRef{property:cover_srcs_same_sender}%
--\propertyRef{property:cover_size_geq_original_size}) hold.
This section then proves that the output of the \coverGenAlgo also satisfies
the properties in \cref{sec:runtime:deciding_vert_properties}
(\ie, \propertyEqnRef{inv:cover_worklfows_sources_have_same_sender}--\propertyEqnRef{inv:identical_edge_delays}),
which ensure that the cover workflows are playable at runtime.

Before proving the properties, we introduce some notations to
facilitate the proof. Let \coverDagr[\coverDagrIdx] be a cover workflow
generated in the greedy merging phase by merging a set of original
workflows sharing a \preDag \preDagr, and let \dagr[\dagrIdx] be any
original workflow covered by \coverDagr[\coverDagrIdx]. Obviously, \preDagr
is also a \preDag of \coverDagr[\coverDagrIdx]. For every vertex
\preDagVertex in \preDagr, there must exist a corresponding vertex in
\dagr[\dagrIdx] and \coverDagr[\coverDagrIdx]. We use
\preDagVertFn{\preDagVertex}[\dagrIdx] and
\preDagVertFn{\preDagVertex}[\coverDagrIdx] to denote these two
corresponding vertices, respectively.

\begin{prop}
\label{cover_gen:prop:pre_dag_sink_are_deciding}
If \coverDagr[\coverDagrIdx] is the result of merging original workflows
sharing a \preDag \preDagr using \dmmAlgo, then the following holds:
\begin{align*}
\forall \preDagVertex \in \sinks{\preDagr}, \dagrIdx \in \nats[\nmbrDagrs]:
\coverDagrFn[\dagrIdx] = \coverDagrIdx \Rightarrow \preDagVertFn{\preDagVertex}[\dagrIdx] \in \afterDecVertices{\dagr[\dagrIdx]}
\end{align*}
\end{prop}
\begin{proof}
Merging original workflows with the same \preDag \preDagr using \dmmAlgo will
result in a cover workflow \coverDagr[\coverDagrIdx] that also has \preDagr as
a \preDag. The greedy merging condition in line~\ref{algo:cg:check-queue-tuple}
ensures that for every \dagr[\dagrIdx] covered by \coverDagr[\coverDagrIdx],
when the execution reaches any vertex \vertex in \dagr[\dagrIdx] that
corresponds to a sink vertex of \preDagr, there is only one viable cover
workflow (\ie, \coverDagr[\coverDagrIdx]) and thus either
$\decidingPred{\vertex}$ or
$\decidingPred{\vertex[1]}$ for some \vertex[1] in \dagrBefore{\vertex}
must hold. That is, the proposition holds.
\end{proof}

\begin{prop}
\label{prop:cover_gen_correctness}
The output of \cref{algo:cover_gen} satisfies \propertyEqnRef{inv:cover_worklfows_sources_have_same_sender}--\propertyEqnRef{inv:identical_edge_delays}.
\end{prop}
\begin{proof}
\propertyEqnRef{inv:cover_worklfows_sources_have_same_sender}.
In the greedy merging phase, only original workflows with common \preDags
are merged and so the resulting cover workflows only have one source vertex,
making \propertyEqnRef{inv:cover_worklfows_sources_have_same_sender} hold in
this phase.
In the second-round merging, only original workflows with the same
source vertex sender are merged.
According to \propertyRef{property:cover_srcs_same_sender},
\propertyEqnRef{inv:cover_worklfows_sources_have_same_sender} also holds
in the second-round merging.
As such, \propertyEqnRef{inv:cover_worklfows_sources_have_same_sender} holds.

\propertyEqnRef{inv:two_ori_srcs_are_deciding}.
If two original workflows' source vertices are deciding vertices and have
the same type, then they must be covered by the same cover workflow per
line~\ref{algo:cg:check-queue-tuple}.
As such, \propertyEqnRef{inv:two_ori_srcs_are_deciding} holds.

\propertyEqnRef{inv:ori_eq_cover_before_dec_vert}.
Consider the case that \dagr[\dagrIdx] is not merged with any other
original workflow and
$\dagr[\dagrIdx] \dagrIsom \coverDagr[\coverDagrFn[\dagrIdx]]$.
\propertyEqnRef{inv:ori_eq_cover_before_dec_vert} holds trivially in this case.

Let \coverDagr[\coverDagrIdx] be the result of merging original workflows
having a \preDag \preDagr. Obviously, \coverDagr[\coverDagrIdx] also has
\preDagr as a \preDag. As such, by \propertyRef{property:cover_verts}--%
\propertyRef{property:isom_verts_have_same_cover_vert}, for every \dagr[\dagrIdx] covered by
\coverDagr[\coverDagrIdx], \dagr[\dagrIdx] and \coverDagr[\coverDagrIdx]
only diverge after the vertices corresponding to \sinks{\preDagr}.
Moreover, \cref{cover_gen:prop:pre_dag_sink_are_deciding} implies that all
deciding vertices of \dagr[\dagrIdx] can reach some vertex \vertex in
\vertices{\dagr[\dagrIdx]} that corresponds to a sink vertex of \preDagr
(\ie, $\exists \preDagVertex \in \sinks{\preDagr}: \preDagVertFn{\preDagVertex}[\dagrIdx] = \vertex$).
In addition, since the vertices corresponding to \sinks{\preDagr} form a
source-sink separator of \coverDagr[\coverDagrIdx], every vertex of
\coverDagr[\coverDagrIdx] outside \preDagr can be reached from one of them,
and is thus in \afterDecVertices{\coverDagr[\coverDagrIdx]} by
\cref{cover_gen:prop:pre_dag_sink_are_deciding} and
\propertyRef{property:cover_edges}. As such, every vertex in
\beforeDecVertices{\coverDagr[\coverDagrIdx]} corresponds to some
$\preDagVertex \in \vertices{\preDagr}$ and covers
\preDagVertFn{\preDagVertex}[\dagrIdx].
Therefore, \propertyEqnRef{inv:ori_eq_cover_before_dec_vert} holds.

Finally, consider that \coverDagr[\coverDagrIdx] is the result of the
second-round merging. In this case, for any \dagr[\dagrIdx] covered by
\coverDagr[\coverDagrIdx], \decidingPred{\source{\dagr[\dagrIdx]}} holds.
As such, \propertyEqnRef{inv:ori_eq_cover_before_dec_vert} also holds in
this case.

\propertyEqnRef{inv:ori_src_dec} and \propertyEqnRef{inv:ori_src_not_dec}.
Let \dagr[\dagrIdx] be any original workflow covered by
\coverDagr[\coverDagrIdx]. We enumerate cases based on how
\coverDagr[\coverDagrIdx] is generated.

If \dagr[\dagrIdx] is in a singleton cluster, then
$\dagr[\dagrIdx] \dagrIsom \coverDagr[\coverDagrIdx]$, so both
\propertyEqnRef{inv:ori_src_dec} and
\propertyEqnRef{inv:ori_src_not_dec} hold trivially.

Consider that \coverDagr[\coverDagrIdx] is the result of merging original
workflows sharing a \preDag \preDagr. We know
$\setSize{\sources{\coverDagr[\coverDagrIdx]}} = 1$ and thus
\propertyEqnRef{inv:ori_src_dec} holds. Moreover,
\cref{cover_gen:prop:pre_dag_sink_are_deciding} ensures that all deciding
vertices of \dagr[\dagrIdx] can reach the vertices in
\vertices{\dagr[\dagrIdx]} that correspond to \sinks{\preDagr}.
Therefore, in \coverDagr[\coverDagrIdx], all its deciding vertices can
reach the vertices in \vertices{\coverDagr[\coverDagrIdx]} that correspond
to \sinks{\preDagr} as well. Since \coverDagr[\coverDagrIdx] and
\dagr[\dagrIdx] have the same \preDag \preDagr,
\propertyEqnRef{inv:ori_src_not_dec} holds.

Consider the case that \coverDagr[\coverDagrIdx] is the result of the
second-round merging. In this case, \decidingPred{\source{\dagr[\dagrIdx]}}
holds. Per the definition of deciding vertices, for all \coverVertex in
\sources{\coverDagr[\coverDagrIdx]}, \decidingPred{\coverVertex} holds. As
such, \propertyEqnRef{inv:ori_src_dec} and \propertyEqnRef{inv:ori_src_not_dec}
are satisfied.

\propertyEqnRef{eqn:covers_no_strict_subset}.
Let $\vertex \in \vertices{\dagr[\dagrIdx]}$ and $\vertexAlt \in
\vertices{\dagr[\dagrIdxAlt]}$ satisfy $\coverDagrFn[\dagrIdx] \neq
\coverDagrFn[\dagrIdxAlt]$ and
$\inducedDagr{\dagr[\dagrIdx]}{\dagrBefore{\vertex}} \dagrIsom
\inducedDagr{\dagr[\dagrIdxAlt]}{\dagrBefore{\vertexAlt}}$.  In particular,
\source{\dagr[\dagrIdx]} and \source{\dagr[\dagrIdxAlt]} have the same type.
If \dagr[\dagrIdx] is in a singleton cluster, then $\dagr[\dagrIdx] \dagrIsom
\coverDagr[\coverDagrFn[\dagrIdx]]$ and the claim is trivial.
\coverDagr[\coverDagrFn[\dagrIdx]] cannot be the result of the second-round
merging, because then all original workflows whose source vertices have the type
of \source{\dagr[\dagrIdx]} would be covered by it.
So consider that \coverDagr[\coverDagrFn[\dagrIdx]] is the result of merging
original workflows sharing a \preDag \preDagr.  By
line~\ref{algo:cg:check-queue-tuple}, \dagr[\dagrIdxAlt] has no vertex that
matches a sink vertex of \preDagr, so no vertex in \dagrBefore{\vertex}
corresponds to a sink vertex of \preDagr either.  Since \dagr[\dagrIdx] and
\coverDagr[\coverDagrFn[\dagrIdx]] only diverge after the vertices
corresponding to \sinks{\preDagr} (see the proof of
\propertyEqnRef{inv:ori_eq_cover_before_dec_vert} above),
$\inducedDagr{\coverDagr[\coverDagrFn[\dagrIdx]]}{\dagrBefore{\vertexCoveredBy{\vertex}}}
\dagrIsom \inducedDagr{\dagr[\dagrIdx]}{\dagrBefore{\vertex}}$ holds.

\propertyEqnRef{inv:identical_vertex_sizes} and
\propertyEqnRef{inv:identical_edge_delays}.
These two properties trivially hold following the \unifyStunSizeProcedure
procedure.

\end{proof}

\section{Additional Evaluation Results}

This section reports three additional experiments that complement
\cref{sec:evaluation}.

\subsection{Processing delays at percentiles}
\label{sec:eval:stun_percentile}

In \cref{sec:evaluation}, we set the processing delay of each edge to
the maximum across its traces. Here we instead set it to the
99$^{\text{th}}$, 97$^{\text{th}}$, or 95$^{\text{th}}$ percentile of
the traces, and measured the invocation latency overhead in the same way
as in \cref{sec:eval:invocation_latency_overhead}.

\begin{figure}[htbp]
  \centering
  \captionsetup[subfloat]{farskip=0pt}
  \scalebox{0.74}{\includegraphics{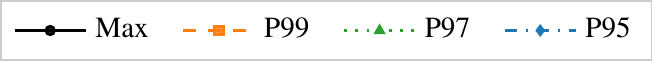}}\\[2pt]
  \subfloat[Hotel]{
      \resizebox{0.28\columnwidth}{!}{\includegraphics{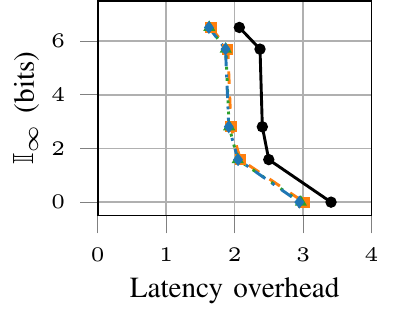}}
      \label{eval:fig:stun_percentile:hotel}
  }\hfill%
  \subfloat[Social]{
      \resizebox{0.28\columnwidth}{!}{\includegraphics{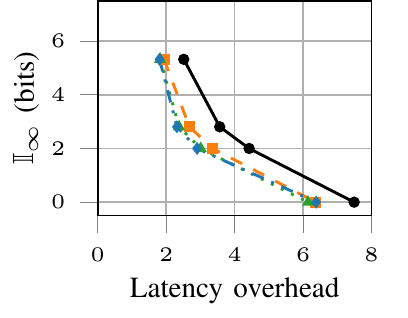}}
      \label{eval:fig:stun_percentile:social}
  }\hfill%
  \subfloat[Movie]{
      \resizebox{0.28\columnwidth}{!}{\includegraphics{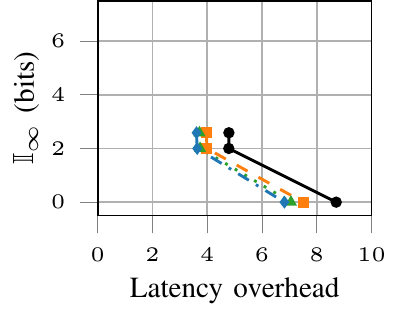}}
      \label{eval:fig:stun_percentile:movie}
  }
  \caption{Privacy metric vs.\ invocation latency overhead when the
  processing delay of each edge is set to the maximum (as in
  \cref{sec:evaluation}) or a percentile of its traces.}
  \label{eval:fig:stun_percentile}
\end{figure}

\cref{eval:fig:stun_percentile} shows that percentiles reduce the
geometric-mean latency overhead under every \bandwidthOverheadBound
value, by $11.6\%$--$24.9\%$ with the 99$^{\text{th}}$ percentile and by
$13.6\%$--$35.1\%$ with the 95$^{\text{th}}$ percentile. Most of the
reduction comes from replacing the maximum by the 99$^{\text{th}}$
percentile, suggesting that a few slow traces dominate the maximum.
The lower overhead comes at a privacy cost. Our design assumes that the
processing delays upper-bound the actual processing times (see \cref{sec:algo:stun}), whereas percentiles exclude the slowest ones.
As such, using percentiles trade some privacy for lower latency overheads.

\subsection{Overhead breakdown}
\label{sec:eval:overhead_breakdown}

\begin{figure}[htbp]
  \centering
  \captionsetup[subfloat]{farskip=0pt}
  \resizebox{0.8\columnwidth}{!}{\includegraphics{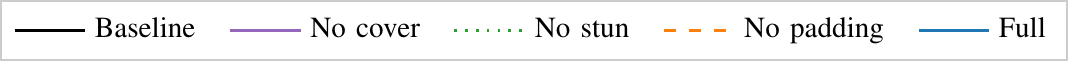}}\\[2pt]
  \subfloat[Hotel reservation]{
      \resizebox{0.5\columnwidth}{!}{\includegraphics{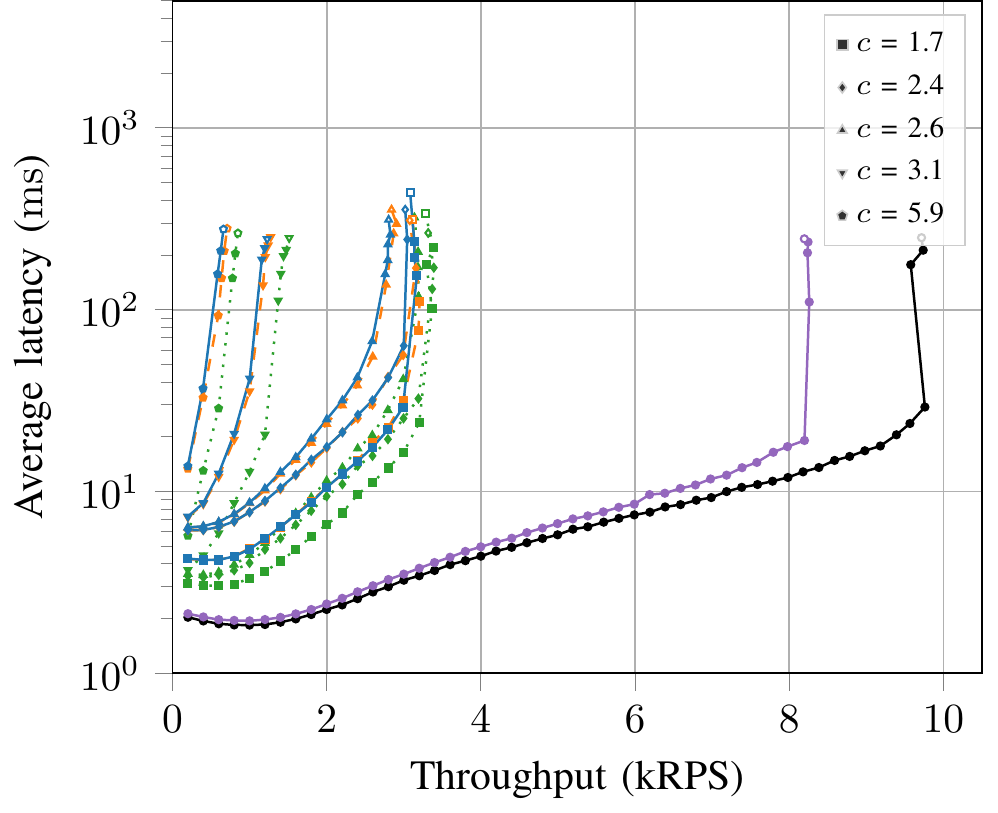}}
      \label{eval:fig:overhead_breakdown_curves:hotel}
  }\\[6pt]
  \subfloat[Social network]{
      \resizebox{0.5\columnwidth}{!}{\includegraphics{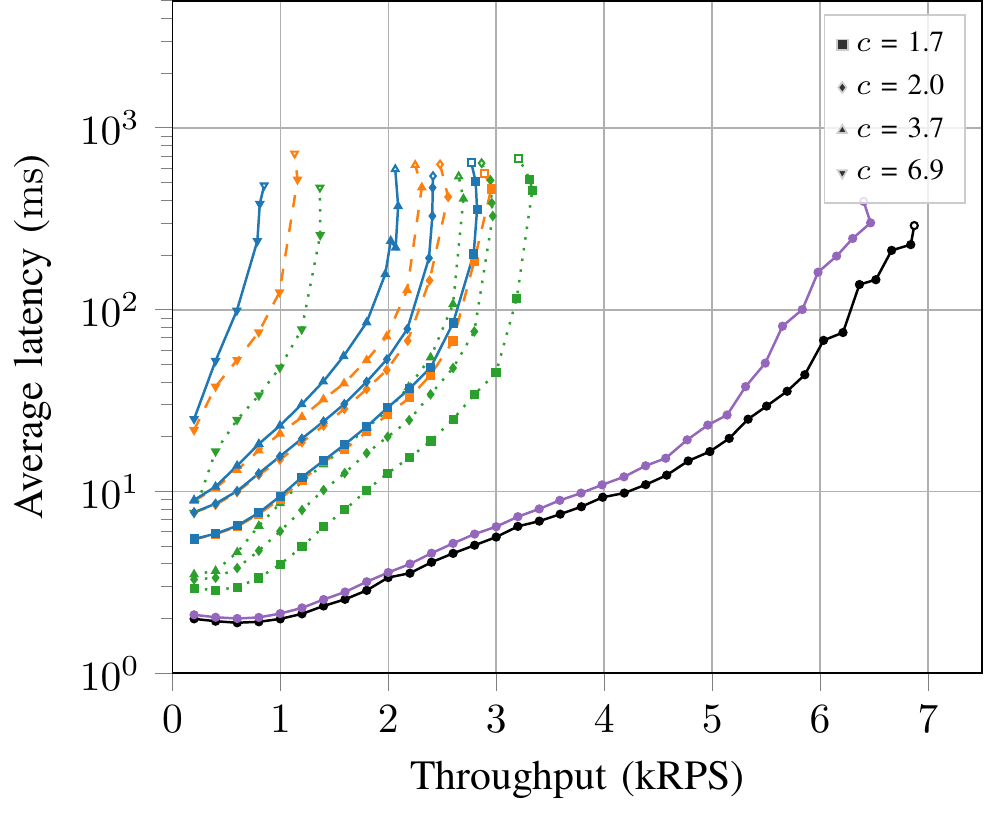}}
      \label{eval:fig:overhead_breakdown_curves:social}
  }\\[6pt]
  \subfloat[Movie review]{
      \resizebox{0.5\columnwidth}{!}{\includegraphics{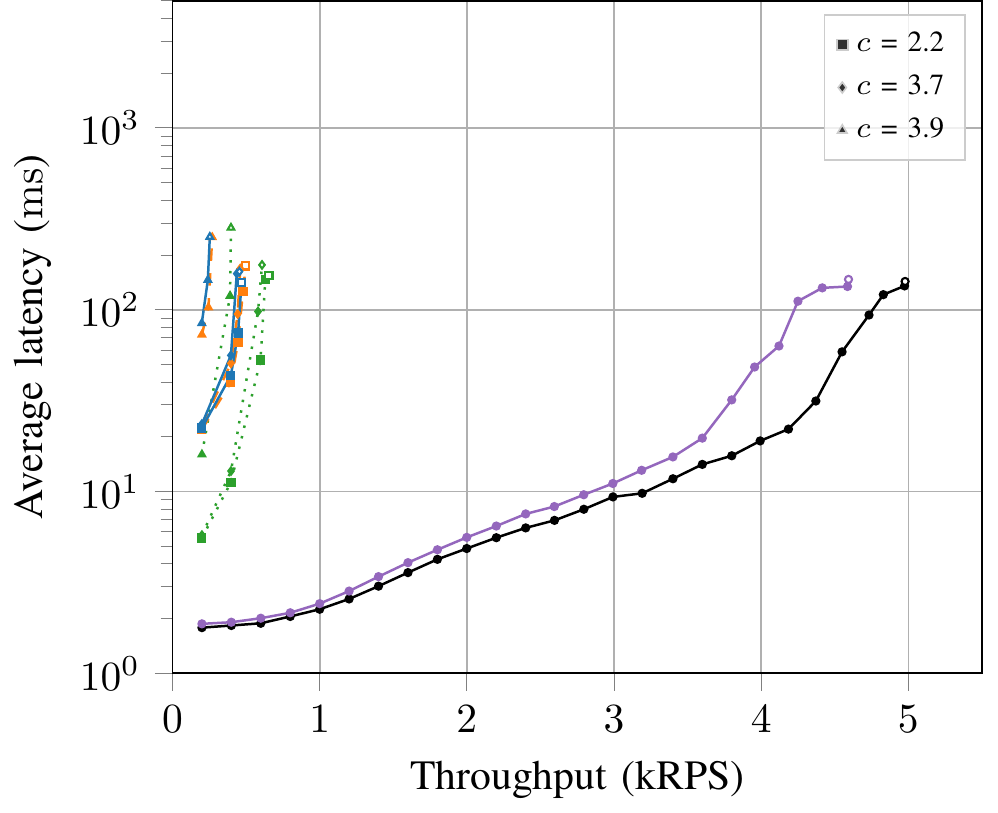}}
      \label{eval:fig:overhead_breakdown_curves:movie}
  }
  \caption{Throughput results of the overhead-breakdown variants. The hollow
  marker on each curve shows the
  measurement at the sending rate where the evaluation stopped.}
  \label{eval:fig:overhead_breakdown_curves}
\end{figure}

\begin{figure}[htbp]
  \centering
  \captionsetup[subfloat]{farskip=0pt}
  \scalebox{0.74}{\includegraphics{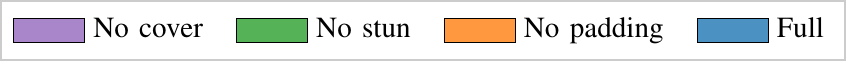}}\\[2pt]
  \subfloat[Hotel]{
      \resizebox{0.28\columnwidth}{!}{\includegraphics{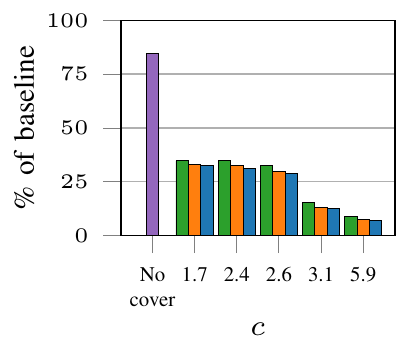}}
      \label{eval:fig:overhead_breakdown_peak:hotel}
  }\hfill%
  \subfloat[Social]{
      \resizebox{0.28\columnwidth}{!}{\includegraphics{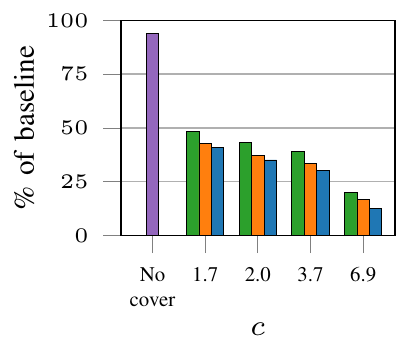}}
      \label{eval:fig:overhead_breakdown_peak:social}
  }\hfill%
  \subfloat[Movie]{
      \resizebox{0.28\columnwidth}{!}{\includegraphics{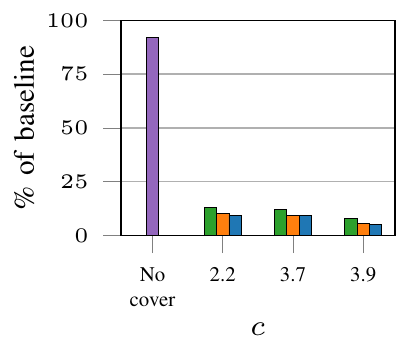}}
      \label{eval:fig:overhead_breakdown_peak:movie}
  }
  \caption{Maximum throughputs of the variants, as
  percentages of the baseline maximum throughput.}
  \label{eval:fig:overhead_breakdown_peak}
\end{figure}

To better understand the overhead of components in \sysName, we measured
the throughput in the same way with variants of \sysName that each enable
one more component of the runtime middleware: \textit{No cover} only encodes
(including encryption) application messages into envelopes and plays no
cover workflows;
\textit{No stun} plays the cover workflows but sends each envelope
without waiting for its processing delay and without message padding;
\textit{No padding} also waits for the processing delays; and
\textit{Full} is the same as the one evaluated in \cref{sec:eval:throughput}.
\cref{eval:fig:overhead_breakdown_curves} shows the throughput curves and
\cref{eval:fig:overhead_breakdown_peak} reports the maximum throughputs.

Playing cover workflows incurs most of the throughput overhead.
As shown in \cref{eval:fig:overhead_breakdown_peak},
No cover retains $84.6\%$, $94.1\%$, and $92.3\%$ of
the baseline maximum throughputs, whereas No stun, which additionally
plays the cover workflows, retains at most $34.7\%$, $48.5\%$, and
$13.2\%$, respectively.
When playing the cover workflow for an invocation, the runtime middleware
needs to bookkeep and coordinate the sending of all envelopes, ensuring
that the envelopes are sent in the correct order.
Such management tasks takes CPU time and compete with the application for CPU
resources, thus dominating the overhead.

In \cref{eval:fig:overhead_breakdown_curves}, the rightmost points of the
curves of No stun, No padding, and Full are close to each other compared
with their gap to No cover (this could also be observed in
\cref{eval:fig:overhead_breakdown_peak}), indicating that waiting for the
processing delays and padding messages have much less impact on the
maximum throughput than playing the cover workflows.
However, not waiting for the processing delays (No stun) substantially
reduces the latency under light and moderate loads. For example, at
$200$~RPS, the average latency of No padding is
$1.36\times$--$4.56\times$ that of No stun across all applications and
\bandwidthOverheadBound values.

\subsection{Scalability with CPU cores}
\label{sec:eval:core_scaling}

\begin{figure}[htbp]
  \centering
  \captionsetup[subfloat]{farskip=0pt}
  \scalebox{0.74}{\includegraphics{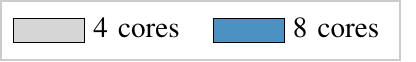}}\\[2pt]
  \subfloat[Hotel]{
      \resizebox{0.28\columnwidth}{!}{\includegraphics{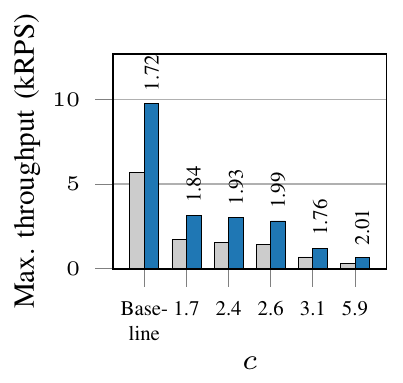}}
      \label{eval:fig:core_scaling:hotel}
  }\hfill%
  \subfloat[Social]{
      \resizebox{0.28\columnwidth}{!}{\includegraphics{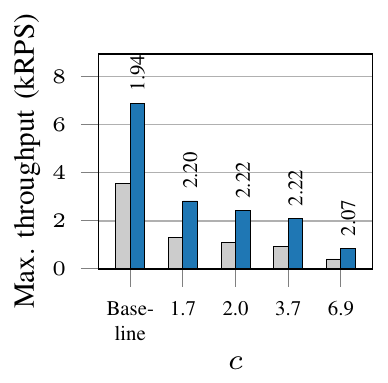}}
      \label{eval:fig:core_scaling:social}
  }\hfill%
  \subfloat[Movie]{
      \resizebox{0.28\columnwidth}{!}{\includegraphics{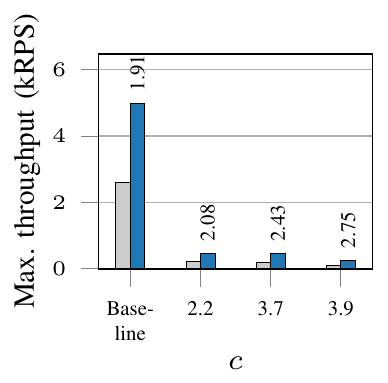}}
      \label{eval:fig:core_scaling:movie}
  }
  \caption{Maximum throughputs with four and eight CPU cores assigned to
  the applications. Labels show the ratios of the eight-core to the
  four-core maximum throughputs.}
  \label{eval:fig:core_scaling}
\end{figure}

We repeated the baseline and \sysName throughput measurements of
\cref{sec:eval:throughput} with four instead of eight CPU cores assigned
to the applications. As \cref{eval:fig:core_scaling} shows, doubling
the cores increases the maximum throughput of the baselines by
$1.72\times$--$1.94\times$, and \sysName preserves this trend with
increases of $1.76\times$--$2.75\times$. This suggests that the
throughput overhead of \sysName can be offset by adding CPU resources.

In 8 of the 12 configurations, doubling the cores increases the maximum
throughput of \sysName by more than $2\times$. As discussed in
\cref{sec:eval:overhead_breakdown}, the runtime middleware spends CPU
time managing the envelopes of the cover workflows. With four cores,
these tasks contend heavily with the application for CPU time, and the
resulting context switching and scheduling overhead further suppresses
the throughput; eight cores relieve this contention.
This is especially the case for movie review at perfect security
($\bandwidthOverheadBound=3.9$), where all 225 original workflows, the
most among the three applications, are merged into a single cover
workflow. This cover workflow is particularly large, so the CPU contention
with four cores is severe, leading to a $2.75\times$ increase in maximum throughput with eight cores.
\end{document}